\pdfoutput=1
\RequirePackage{fix-cm}

\documentclass[onecolumn,epjc3]{svjour3}  
\smartqed  
\RequirePackage{graphicx}
\journalname{Eur. Phys. J. C}

\usepackage{amsmath}
\usepackage[a4paper, total={170mm,257mm}, left=20mm, right=20mm, top=25mm, bottom=25mm]{geometry}

\begin{document}

\title{Electroweak Interaction Effects in Electron-Nucleus Scattering at High Energies%\thanksref{t1}
}
\subtitle{}


\author{Minh Truong Vo\thanksref{e1,addr1,addr2}
        \and
        Tan Phuc Le\thanksref{addr1,addr2}
        \and
        Quoc Thanh Nguyen\thanksref{addr3}
        \and
        Vu Dong Tran\thanksref{addr1,addr2,addr4}
        \and
        Serge Bondarenko\thanksref{addr4} 
         \and
        Quang Hung Nguyen\thanksref{e1,addr1,addr2} %etc.
}

\thankstext{e1}{e-mail: vominhtruong@duytan.edu.vn, nguyenquanghung5@duytan.edu.vn}


\institute{Institute of Fundamental and Applied Sciences, Duy Tan University, Ho Chi Minh City 70000, Vietnam \label{addr1}
           \and 
Faculty of Natural Sciences, Duy Tan University, Danang City 50000, Vietnam \label{addr2}
           \and
Faculty of Heat and Refrigeration Engineering, Can Tho Vocational College, Can Tho City 94000, Vietnam \label{addr3}
           \and
Bogoliubov Laboratory of Theoretical Physics, Joint Institute for Nuclear Research, 141980, Dubna, Moscow region, Russia \label{addr4}
}

\date{Received: date / Accepted: date}

\maketitle

\begin{abstract}
We study electroweak interaction effects in high-energy neutral-current electron scattering from unoriented light nuclei. In addition to parity-violating asymmetries, we investigate ratios characterizing the weak-to-electromagnetic contribution for both unpolarized and polarized electrons. A multipole expansion formalism for these observables in terms of nuclear form factors within the unified electroweak theory is first provided. Using the one-particle fractional parentage coefficient method, we then perform calculations without approximations beyond the Born approximation. Our results show that both electromagnetic and weak interactions contain parity-conserving and parity-violating terms. Except for the pure electromagnetic term, the former are independent of electron polarization, whereas the latter arise from electron polarization. Numerical calculations within the Weinberg–Salam model show that electroweak effects become appreciable even in unpolarized electron scattering at energies of tens of GeV. At these energy scales and above, the pure weak interaction contribution should also be included in the asymmetries, rather than being restricted to the electromagnetic-weak interference term, as in previous studies. The present formalism can be applied to neutral-current neutrino scattering from light nuclei when only the weak interaction is considered and the coupling constants are appropriately adjusted.
\end{abstract}

\section{Introduction}
\label{intro}
Due to the limitations of the Standard Model in explaining dark matter, dark energy or antimatter-matter asymmetry, physicists have sought new physics by directly creating additional particles at high-energy accelerators. In parallel, there are also indirect searches for physics beyond the Standard Model through quantities that are well predicted by this model because they allow us to theoretically access mass and energy scales that present accelerators cannot reach \cite{1}. In this aspect, polarized electron scattering is a suitable choice, especially when the weak interaction that results in parity violation only manifests at high energies. A comparison between experimental results and theoretical predictions of the Standard Model could reveal signals of new physics \cite{2,3}.

The asymmetry between left- and right-polarized electron scattering from unoriented nuclei provides a measure of parity violation induced by the weak interaction and can be evaluated within the Standard Model. Moreover, measurements of scattering cross sections and asymmetries allow the extraction of nucleon and nuclear form factors, provide information on the distribution of nucleons within the nucleus, and serve to test nuclear structure models as well as the unified electroweak theory \cite{4,5,6}. Advances in polarized beams and detector technologies \cite{7,8} enable precise measurements of asymmetries in electron scattering from few-body nuclei, such as the deuteron and $p$-shell nuclei. Recent experiments have demonstrated the potential of this method for probing neutron skins and fundamental symmetries in low-momentum-transfer processes \cite{9,10}.

A major limitation of electron-nucleus scattering experiments is the restricted momentum-transfer range and the rapid decrease of the scattering cross section with increasing incident electron energy. In some cases, such as electron scattering from the $^7$Li and $^{10}$B nuclei, the measured cross sections contain contributions from two distinct scattering processes. More specifically, the first is elastic scattering, in which the nucleus remains in its ground state, while the second is inelastic scattering, involving a nuclear transition from the ground state to an excited state \cite{11,12}. This makes it experimentally almost impossible to disentangle the individual contributions of the elastic and inelastic scattering channels described above.

These experimental limitations can be addressed using various theoretical approaches. However, calculations of scattering cross sections and asymmetries require reliable knowledge of the relevant nuclear response functions. This problem is highly challenging and generally requires additional approximations to make the calculations tractable \cite{13}. Thus, the impulse approximation is often employed, as in Refs. \cite{13,14,15,16}, because it substantially reduces the computational complexity, especially for electron scattering from medium and heavy nuclei. Accordingly, the nucleons within the nucleus are assumed to move freely and independently of each other, while the incident electron interacts with only one nucleon at a time during the scattering process. In addition, the nuclear transition currents are taken to be the sum of the individual nucleon transition currents. Multiparticle matrix elements of the nucleus are usually reduced to combinations of single-particle matrix elements of individual nucleons through the one-body density matrix or spectral function for further calculations \cite{17,18,19,20,21,22}.

Although the transformation described above reduces the effort required for analytical calculations, it complicates the numerical evaluation of the scattering cross section and asymmetry, since multiple parameters must be fitted simultaneously when comparing the results with experimental data \cite{19}. To achieve further simplification, one may seek to eliminate certain electromagnetic, vector and axial contributions, or alternatively, the isoscalar and isovector components of the transition currents. The analysis of experimental data is often based on formulas derived from this approach in conjunction with the impulse approximation. Moreover, previous studies of the asymmetry usually retain the pure electromagnetic and electromagnetic-weak interference terms while neglecting the convection current and, in particular, the pure weak interaction contribution \cite{14,15,19}.

An alternative approach, introduced by Willey for electromagnetic scattering \cite{23} and subsequently extended to electroweak scattering in recent works \cite{24,25,26}, is to transform multiparticle matrix elements into single-particle matrix elements using one-particle fractional parentage coefficients. The nuclear currents are also expressed as the sum of the individual nucleon currents, as in the impulse approximation and in the treatment of classical currents. In this way, although the incident electron interacts with each nucleon in turn, the scattered nucleon remains coupled to the remaining nucleons. Indeed, each nucleon is assumed to move in a mean-field potential generated by the other nucleons. In addition, the initial- and final-state wavefunctions in the nuclear matrix elements are those of the $n$-particle system. The correlations among nucleons are encoded in the fractional parentage coefficients and the possible parent states \cite{27,28,29,30}. The  parent states can be the ($n$ - 1) or ($n$ - 2) particle system states, which are coupled to the one- or two-nucleon wavefunctions through the corresponding one- or two-particle fractional parentage coefficients, with the total $n$-particle system wavefunctions described in the $LS$ coupling scheme. Although this approach is computationally more complex than the conventional method, its main advantage is that it requires no additional approximations. In particular, when numerical calculations are performed using harmonic oscillator wavefunctions, only a single oscillator parameter remains to be fitted \cite{23,25}.

In this paper, we expand the asymmetry and scattering cross section ratios in terms of nuclear form factors within the unified electroweak theory. This represents an extension of the standard electron-nucleus scattering formalisms presented previously in Refs. \cite{23,24,25,26,31,32}. More specifically, the nuclear transition currents are expanded into components with definite angular momenta. These are the reduced matrix elements of the multipole operators, which are classified into ($C$) Coulomb, ($\parallel$) longitudinal, ($E$) electric, and ($M$) magnetic types. Current conservation allows the longitudinal components of the electromagnetic and vector currents to be expressed in terms of the corresponding Coulomb components. In contrast, the longitudinal components of the axial current do not satisfy a similar relation \cite{19}. At high energies, the longitudinal components are small compared with the other components and can be neglected. As a result, the quantities under consideration are expressed in terms of nuclear form factors associated with the Coulomb, electric, and magnetic components. These form factors are then evaluated using the one-particle fractional parentage coefficient method without introducing any approximations beyond the Born approximation, which is generally sufficient for describing electron scattering from light nuclei. Moreover, unlike many previous studies, the present formalism fully accounts for both the convection current contribution and the pure weak interaction contribution. We restrict our investigation to inclusive electron scattering from unoriented light nuclei. The general formulas given below are applicable to both elastic and inelastic scattering at incident electron energies of tens of MeV and above, where the electron has only longitudinal polarization along its momentum direction and the contribution from the weak interaction gradually becomes significant. Although the neutral weak current is taken into account, the nucleon-knockout reaction channel is omitted. Throughout this work, we use natural units $\hbar = c = 1$ to simplify the analytical calculations. Their explicit values are restored in the numerical calculations to ensure that all physical quantities have the correct dimensions. We also employ bold vertical symbols to denote vectors in the Cartesian coordinate system, while regular italic symbols denote their magnitudes.

Following the Introduction, the remainder of this paper is organized as follows. Section 2 presents the general formalism for the multipole expansion of the asymmetry. In addition, the effects of the weak interaction in the unified electroweak interaction can be evaluated through scattering cross section ratios in both unpolarized and polarized electron scattering processes. The multipole operators and explicit expressions for their matrix elements are also presented in detail. They allow the nuclear form factors entering the expressions for the asymmetry and the ratios under consideration to be calculated. In Section 3, we apply the formalism presented in Section 2 to several specific processes and discuss the results. Finally, we summarize the main conclusions and outline directions for future research.

\section{Formalism}
\subsection{Multipole expansion for the asymmetry and scattering cross section ratios}

Parity-violating asymmetry arises in neutral-current electron scattering from unoriented nuclei and is determined from the scattering cross sections for left- and right-polarized electrons. So, we first consider the scattering cross section for this process, and then examine the corresponding ratios for both unpolarized and polarized electrons. The formalism for the asymmetry and scattering cross section ratios presented in this section follows from the multipole expansion of the nuclear transition currents, as in Refs. \cite{24,25,26,33}.

As is well known, the first order Born approximation provides an adequate description of electron scattering from nuclei satisfying the condition $Z\alpha < 1$ ($Z$ is the number of protons, $\alpha$ is the fine structure constant). Thus, this approximation is naturally employed in studies of electron scattering from light nuclei. Accordingly, the electromagnetic interaction between the electron and the nucleus is mediated by the exchange of a virtual photon. Following Refs. \cite{26,32}, the differential scattering cross section of the process in the laboratory reference frame has the general form
\begin{align}
      \sigma &= \frac{m_e^2}{\varepsilon\varepsilon'\beta} \frac{M_{\text{target}}} {E_f} \sum_{if}^\text{---} \left|M_{fi} \right|^2 \frac{d^3\textbf{k}'}{(2\pi)^3} \frac{d^3\textbf{p}_f}{(2\pi)^3} (2\pi)^4\delta^{(4)} (K+P_i - K'-P_f). \tag{2.1}
\label{eq1}      
\end{align}
The quantities $m_e$ and $ M_{\text{target}} \equiv E_i $ are the corresponding masses of the electron and the target nucleus. The notations $ K = (\varepsilon, \textbf{k}) $ and $ K'=(\varepsilon', \textbf{k}') $ denote the four-momenta of the electrons before and after scattering, while $P_i = (E_i, \textbf{p}_i) $ and $P_f = (E_f, \textbf{p}_f) $ denote the respective momenta of the nucleus. The indices $i$ and $f$ stand for initial and final states, respectively. The quantity $\beta = \lvert\textbf{k}\rvert/ \varepsilon = \lvert\textbf{v}_e\rvert$, where $\textbf{v}_e$ is the velocity of the incident electron. The symbol  $ \sum\limits_{if}^\text{---} $ represents an appropriate average over the initial spin states and a summation over the final spin states for both the electron and nucleus. The notation $ M_{fi} $ denotes the scattering amplitude which is an invariant matrix element. The quantity $\delta^{(4)}$ is the four-dimensional Dirac delta function, representing the four-momentum conservation in the scattering process.

Since we consider inclusive electron scattering, only the momentum of the scattered electron is measured, and the integration is performed over $\textbf{p}_f$. As a result, Eq. \eqref{eq1} becomes \cite{26}
\begin{equation} 
	  \sigma = \frac{m_e^2\varepsilon'}{(2\pi)^2f\varepsilon } \sum_{if}^\text{---} \left|M_{fi} \right|^2, \tag{2.2}
\label{eq2}
\end{equation}
where $f = 1+ (\varepsilon k' - \varepsilon' k \cos\theta)/(k'M_{\text{target}})$ is the nuclear recoil factor, $\theta$ is the scattering angle. Equation \eqref{eq2} for electromagnetic scattering can be directly extended to electroweak scattering by adding the neutral-current weak interaction term to the scattering amplitude. Within the first order Born approximation, the neutral weak interaction between the electron and the nucleus is mediated by the exchange of a $Z^0$ boson. Thus, within the unified electroweak theory, the scattering amplitude for the transition of the nucleus from the initial to the final state is written as follows
\begin{equation} 
    M_{fi} =-\frac{4\pi}{Q^2} [\alpha\overline{u}'\gamma_\mu u J_F^\mu (Q)+ \lambda \overline{u}'\gamma_\mu (g_V + g_A\gamma_5)uJ_Z^\mu (Q)]. \tag{2.3}
\label{eq3}
\end{equation}
Each interaction term in Eq. \eqref{eq3} is a product of the electron and nuclear transition currents, where $J_F^\mu(Q)$ denotes the electromagnetic current and $J_Z^\mu(Q)$ denotes the neutral weak current of the nucleus in momentum space, with $\mu = 0,1,2,3$. The quantity $ Q = K - K' =(\omega, \textbf{q}) $ is the four-momentum transfer. The quantity $\lambda = - G_{F} m_{Z}^2 Q^2 / [2 \sqrt{2} \pi (m_{Z}^2 - Q^2)]$ can be interpreted as an effective weak coupling coefficient, where $G_{F} = g^2/(4\sqrt{2}\\ m_{Z}^2\cos^2\theta_{W})$ is the Fermi coupling constant, $g$ is the weak coupling constant associated with the ${SU}$(2) group, and $m_{Z}$ is the $Z^0$ boson mass \cite{34,35,36}. The notations $\gamma_\mu$ and $\gamma^5 \equiv \gamma_5 = i\gamma^0\gamma^1\gamma^2\gamma^3$  are the Dirac matrices in the standard representation \cite{32}, with $i$ ($i^2 = -1$) being the imaginary unit. The quantities $ u = u(K, S) $ and $ u' = u (K', S') $ represent the electron spinor state amplitudes, where $S$ and $S'$ denote the 4-spin polarization vectors of the electrons before and after scattering. The quantities $g_{V} = -1/2 + 2 x_{W},  g_{A} = -1/2$ and $x_{W} \equiv  \sin^2 \theta_{W}$ are the electron weak interaction parameters in the Weinberg--Salam model, where $\theta_{W}$ is the weak mixing angle or Weinberg angle \cite{34,35}.

Note that both the scattering amplitude in Eq. \eqref{eq3} and the nuclear recoil factor depend on the electron energy and scattering angle. In addition, for elastic scattering or high-energy scattering, we can set $\varepsilon = \varepsilon'$ in calculations because the electron energy is much greater than the excitation energy of the nucleus. Moreover, at high energies, the electron mass can be neglected, allowing us to use the relations $\varepsilon = k$ and $\varepsilon' = k'$. As a result, the scattering cross section in Eq. \eqref{eq2} can be studied in more detail as a function of the incident electron energy and scattering angle, rather than the momentum transfer. 

By substituting Eq. \eqref{eq3} into Eq. \eqref{eq2} and expanding the square of the scattering amplitude, the differential scattering cross section can now be rewritten as the sum of three terms, including the pure electromagnetic interaction term, the electromagnetic-weak interference term and the pure weak interaction term as follows
\begin{equation} 
	  \sigma = \sigma_{F} + \sigma_{FZ} + \sigma_{Z}. \tag{2.4}
\label{eq4}
\end{equation}
Each term in Eq. \eqref{eq4} is given by the contraction product of an electron tensor with a nuclear tensor of the form
\begin{align}
	\sigma_{F} &= \frac{\alpha^{2} \varepsilon'}{4f \varepsilon Q^{4}} L_{\mu \nu}H_{F}^{\mu \nu}, 
    \sigma_{FZ} = \frac{\alpha \lambda \varepsilon'}{2f \varepsilon Q^{4}} L^1_{\mu \nu}H_{FZ}^{\mu \nu},  
     \sigma_{Z} = \frac{ \lambda^{2} \varepsilon'}{4f \varepsilon Q^{4}} L^2_{\mu \nu}H_{Z}^{\mu \nu} \tag{2.5a-c}.	
\label{eq5}
\end{align}
The electron tensors have the following expressions
\begin{align}
	L_{\mu \nu}&= 16m_e^2 \sum\limits_{if(e)}^\text{---} (\overline u' \gamma_\mu u)^*(\overline u' \gamma_\nu u), \tag{2.6a} \label{eq6a} \\
    L^1_{\mu \nu}&= 16m_e^2 \sum\limits_{if(e)}^\text{---} (\overline u' \gamma_\mu u)^*(\overline u' \gamma_\nu (g_V +g_A\gamma_5) u), \tag{2.6b} \label{eq6b} \\
   L^2_{\mu \nu}&=  16m_e^2 \sum\limits_{if(e)}^\text{---} (\overline u' \gamma_\mu(g_V +g_A\gamma_5) u)^*(\overline u' \gamma_\nu (g_V +g_A\gamma_5) u) \tag{2.6c} \label{eq6c},	
\end{align} 
and the nuclear tensors are constructed from products of two transition currents of the form
\begin{align}
	H_{F}^{\mu \nu} &= \sum\limits_{if(N)}^\text{---} J^{\mu*}_FJ^{\nu}_F, H_{FZ}^{\mu \nu} = \frac{1}{2}\sum\limits_{if(N)}^\text{---} (J^{\mu*}_FJ^{\nu}_Z + J^{\mu*}_ZJ^{\nu}_F), H_{Z}^{\mu \nu} = \sum\limits_{if(N)}^\text{---} J^{\mu*}_ZJ^{\nu}_Z \tag{2.7a-c}.	
\label{eq7}
\end{align}
The asterisk (*) denotes complex conjugation, while the subscripts ($e$) and ($N$) on the summation symbols indicate that the summations are performed separately over the electron and nuclear states, respectively. All nuclear currents are understood to be operators.

When the incident electron scatters from the nucleus, the electron and the nucleus are treated as two interacting subsystems. Thus, the polarization states of the incident and scattered electrons should be described by the density matrices as follows \cite{37}
\begin{equation}
	\rho = \frac{1}{4m_e}(\tilde{K}+m_e)(1+\gamma_5\tilde{S}), \rho' = \frac{1}{4m_e}(\tilde{K}'+m_e)(1+\gamma_5\tilde{S}') \tag{2.8a,b}.	
\label{eq8}
\end{equation}
To simplify the notation, we define here $ \tilde{K} \equiv \gamma K = \gamma_\mu K^\mu, \tilde{K}' \equiv \gamma K', \tilde{S} \equiv \gamma S $ and $ \tilde{S}' \equiv \gamma S'$. At high energies, the electrons are nearly longitudinally polarized along their respective momentum directions. Therefore, the electron polarization vectors can be approximated as $ S^\mu \approx \xi K^\mu/m_e $ and $ S'^\mu \approx \xi' K'^\mu/m_e $ \cite{24,32}, where the helicities $\xi (\xi')$ = +1 or -1 correspond to left- or right-handed polarizations.

Next, using the relations $(\overline u'A u)^* =\overline u \overline A u' $,  $\overline \gamma_\mu =\gamma_\mu $, $\overline {\gamma_5 \gamma_\mu} =\gamma_5 \gamma_\mu $, with the convention $\overline A \equiv \gamma^0 A^+ \gamma^0 $, and the cyclic permutation property of the matrix trace, we express the electron spinor state amplitudes in terms of the polarization density matrices as $u\overline u \to \rho $  and $u'\overline u' \to \rho' $. In addition, the relativistic invariance relation $K^2 =K'^2 = m^2_e $  will also be used together with $-KK' \approx Q^2/2 $, that is, the electron mass will be neglected at some stages of the calculation. Consequently, by applying the trace technique to the Dirac matrices, the electron tensors defined in Eqs. \eqref{eq6a}-\eqref{eq6c} become
\begin{align}
	L_{\mu \nu}&= 4[(1+\xi\xi')X_{\mu \nu} + (\xi+\xi')Y_{\mu \nu}] , \tag{2.9a} \label{eq9a} \\
    L^1_{\mu \nu}&= 4[g_V(1+\xi\xi') + g_A(\xi+\xi')]X_{\mu \nu} + 4[g_V(\xi+\xi')+g_A(1+\xi\xi')]Y_{\mu \nu}, \tag{2.9b} \label{eq9b}	\\
   L^2_{\mu \nu}&= 4[(g_V^2+g_A^2)(1+\xi\xi') + 2g_Vg_A(\xi+\xi')]X_{\mu \nu} + 4[(g_V^2+g_A^2)(\xi+\xi') + 2g_Vg_A(1+\xi\xi')]Y_{\mu \nu}. \tag{2.9c} \label{eq9c}
\end{align} 
All the electron tensors can now be expressed in terms of a symmetric tensor $X_{\mu \nu}$ and an antisymmetric tensor $Y_{\mu \nu}$. Their explicit expressions are given by
\begin{align}
	X_{\mu \nu} &= K_\mu K_\nu'+ K_\mu' K_\nu + g_{\mu\nu}Q^2/2, Y_{\mu \nu} = - i\varepsilon_{\mu\nu\alpha\beta}K^\alpha K'^\beta \tag{2.10a,b}.	
\label{eq10}
\end{align}

Thus, the scattering cross section terms in Eqs. \eqref{eq5} can be written in the form presented in Refs. \cite{24,25} as follows
\begin{align}
	\sigma_{F} &=  \frac{\varepsilon' \alpha^{2}}{f \varepsilon Q^{4}} [(1+\xi \xi') A_{1} +(\xi + \xi') A_{2} ],	\tag{2.11a} \label{eq11a}\\
	\sigma_{FZ} &= \frac{2\varepsilon' \alpha \lambda }{f \varepsilon Q^{4}} \big\{ [g_{V}(1+\xi \xi') + g_{A} (\xi + \xi')] B_{1} + [g_{V}(\xi + \xi') + g_{A}(1+\xi \xi')] B_{2}  \big\},	\tag{2.11b}	\label{eq11b}\\
	\sigma_{Z} &= \frac{\varepsilon' \lambda^{2}}{f \varepsilon Q^{4}} \big\{ [(g_{V}^2 + g_{A}^2)(1+ \xi \xi') + 2 g_{V} g_{A} (\xi + \xi')] C_{1} + [(g_{V}^2 + g_{A}^2)(\xi + \xi') + 2 g_{V} g_{A}(1+\xi \xi')] C_{2} \big\}. \tag{2.11c} \label{eq11c}
\end{align} 
The coefficients in Eqs. \eqref{eq11a}-\eqref{eq11c} are determined by $A_1 = X_{\mu \nu}H_{F}^{\mu \nu}$,  $A_2 = Y_{\mu \nu}H_{F}^{\mu \nu}$, $B_1 = X_{\mu \nu}H_{FZ}^{\mu \nu}$, $B_2 = Y_{\mu \nu}H_{FZ}^{\mu \nu}$, $C_1 = X_{\mu \nu}H_{Z}^{\mu \nu}$ and $C_2 = Y_{\mu \nu}H_{Z}^{\mu \nu}$. After carrying out the expansion over the indices $\mu$ and $\nu$ (with $g_{00} = +1, g_{11} = g_{22} = g_{33} = -1$ and $\varepsilon_{0123} = +1$), the coefficients containing the tensor $X_{\mu \nu}$ involve only the symmetric part of the nuclear tensors, whereas those containing the tensor $Y_{\mu \nu}$ involve only the antisymmetric part. Their specific expressions are given by
\begin{align}
	A_1&= \sum\limits_{if(N)}^\text{---} [(2\varepsilon \varepsilon'+ \frac{Q^2}{2})\rho^*_F\rho_F -\frac{Q^2}{2}\textbf{J}^*_F.\textbf{J}_F + 2 \text{Re}(\textbf{k}.\textbf{J}^*_F)(\textbf{k}'.\textbf{J}_F) -2\varepsilon \text{Re}\rho^*_F(\textbf{k}'.\textbf{J}_F)-2\varepsilon'\text{Re}\rho^*_F(\textbf{k}.\textbf{J}_F) ], \tag{2.12a} \label{eq12a} \\
    A_2&= (\varepsilon\textbf{k}' -\varepsilon'\textbf{k}).\sum\limits_{if(N)}^\text{---} \text{Im}(\textbf{J}^*_F \times \textbf{J}_F) +(\textbf{k} \times \textbf{k}').\sum\limits_{if(N)}^\text{---} \text{Im}(\rho^*_F \textbf{J}_F-\rho_F \textbf{J}^*_F), \tag{2.12b} \label{eq12b} \\
    B_1&= \sum\limits_{if(N)}^\text{---} [(2\varepsilon \varepsilon'+ \frac{Q^2}{2})\text{Re}(\rho^*_F\rho_Z) -\frac{Q^2}{2}\text{Re}(\textbf{J}^*_F.\textbf{J}_Z) + 2 \text{Re}(\textbf{k}.\textbf{J}^*_F)(\textbf{k}'.\textbf{J}_Z) - 2\varepsilon \text{Re}\rho^*_F(\textbf{k}'.\textbf{J}_Z)-2\varepsilon'\text{Re}\rho^*_Z(\textbf{k}.\textbf{J}_F)], \tag{2.12c} \label{eq12c} \\
   B_2&= (\varepsilon\textbf{k}' -\varepsilon'\textbf{k}).\sum\limits_{if(N)}^\text{---} \text{Im}(\textbf{J}^*_F \times \textbf{J}_Z) +(\textbf{k} \times \textbf{k}').\sum\limits_{if(N)}^\text{---} \text{Im}(\rho^*_F \textbf{J}_Z-\rho_Z \textbf{J}^*_F), \tag{2.12d} \label{eq12d} \\
   C_1&= \sum\limits_{if(N)}^\text{---} [(2\varepsilon \varepsilon'+ \frac{Q^2}{2})\rho^*_Z\rho_Z -\frac{Q^2}{2}\textbf{J}^*_Z.\textbf{J}_Z + 2 \text{Re}(\textbf{k}.\textbf{J}^*_Z)(\textbf{k}'.\textbf{J}_Z) - 2\varepsilon \text{Re}\rho^*_Z(\textbf{k}'.\textbf{J}_Z)-2\varepsilon'\text{Re}\rho^*_Z(\textbf{k}.\textbf{J}_Z)], \tag{2.12e} \label{eq12e} \\
    C_2&= (\varepsilon\textbf{k}' -\varepsilon'\textbf{k}).\sum\limits_{if(N)}^\text{---} \text{Im}(\textbf{J}^*_Z \times \textbf{J}_Z) +(\textbf{k} \times \textbf{k}').\sum\limits_{if(N)}^\text{---} \text{Im}(\rho^*_Z \textbf{J}_Z-\rho_Z \textbf{J}^*_Z), \tag{2.12f} \label{eq12f}
\end{align} 
The symbols Re and Im in the above equations denote the real and imaginary parts, respectively, of the quantities that follow them. The evaluation of the scattering cross section in Eqs. \eqref{eq11a}-\eqref{eq11c} requires the calculation of the coefficients defined in Eqs. \eqref{eq12a}-\eqref{eq12f}. We carry out this procedure using the multipole expansion of the nuclear transition currents in the cyclic coordinate system.

For the description of the scattering process, we introduce a Cartesian coordinate system defined by the unit vectors $\textbf{e}_z = \underline{\textbf{q}} $, $\textbf{e}_y = \underline{\textbf{k}\times \textbf{k}'} $, $\textbf{e}_x = \underline{(\textbf{k}\times\textbf{k}')\times\textbf{q}} $, with the convention $\underline{\textbf{a}} \equiv \textbf{a}/ \lvert\textbf{a} \rvert $. The underline beneath a vector denotes that the vector has been normalized to unit magnitude. We choose the $OZ$ axis along the direction of the momentum transfer $\textbf{q}$, the $OX$ axis in the scattering plane, and the $OY$ axis perpendicular to this plane. The cyclic coordinate system is then defined through the above unit vectors as $\boldsymbol{\zeta}_0 = \textbf{e}_z$, $\boldsymbol{\zeta}_{\pm1} = - (\pm\textbf{e}_x +i\textbf{e}_y)/\sqrt{2}$. It can be seen that any vector in the Cartesian coordinate system can be expressed in the cyclic basis, where $\boldsymbol{\zeta}_0$ is referred to as the longitudinal component and $\boldsymbol{\zeta}_{\pm1}$ are referred to as the transverse components \cite{36,38}.

Now, we write the nuclear current densities in Eqs. \eqref{eq12a}-\eqref{eq12f} in momentum space as follows
\begin{equation}
	\rho(\mathbf{q}) = \int \rho(\mathbf{r}) e^{i\mathbf{q}.\mathbf{r}}\, d^3\mathbf{r}, \mathbf{J}(\mathbf{q}) = \int \mathbf{J}(\mathbf{r}) e^{i\mathbf{q}.\mathbf{r}}\, d^3\mathbf{r}  \tag{2.13}	
\label{eq13}
\end{equation}
and express them in terms of the three unit vectors of the cyclic coordinate system. We then use the plane wave expansion in spherical harmonics \cite{36,38}
\begin{equation}
	e^{i\mathbf{q}\cdot\mathbf{r}} = 4\pi\sum_{Lm} i^L j_L(qr)
Y_{Lm}^{*}(\underline{\mathbf{q}})
Y_{Lm}(\underline{\mathbf{r}})  \tag{2.14},	
\label{eq14}
\end{equation}
where $j_L(qr)$ denotes the spherical Bessel function, $Y_{Lm}(\underline{\mathbf{r}})$ denotes the spherical harmonic and the subscript $Lm$ is the angular momentum together with its projection. As a result, we arrive at the multipole expansion for the nuclear current densities in the form \cite{24,39}
\begin{align}
	\rho_S(\mathbf{q})_{fi}&=\sum_{Lm}\sqrt{4\pi(2L+1)}
     D^{L*}_{0m}(\gamma,\beta,0)\hat{S}^{C}_{Lm}(q)_{fi}, \tag{2.15a} \label{eq15a}	\\     \mathbf{J}_S(\mathbf{q})_{fi}&=\sum_{Lm}\sqrt{4\pi(2L+1)}D^{L*}_{pm}(\gamma,\beta,0)\hat{S}^{p}_{Lm}(q)_{fi}\boldsymbol{\zeta}^*_p \tag{2.15b} \label{eq15b},  \hspace{1cm} (\text{with} \hspace{0.1cm}p = 0,\pm1). 
\end{align}
The Wigner function $D^{L}_{pm}(\gamma,\beta,\alpha)$, which depends on the Euler angles, is introduced to extend the description to an arbitrarily oriented coordinate system. The Euler angle $\alpha = 0$ because we have chosen $\textbf{k}$ and $\textbf{k}'$ in the plane $(\textbf{e}_x,\textbf{e}_z)$. Equations \eqref{eq15a}-\eqref{eq15b} are written in a general form applicable to both the electromagnetic and neutral weak currents of the nucleus. For clarity, in the calculations for the electromagnetic interaction, we will denote $S = F$, while for the neutral weak interaction, we express it as $S = V + A$. In addition, we denote the matrix elements of the multipole operators as $\hat{S}^{C}_{Lm}(q)_{fi} \equiv \langle f|\hat{S}^{C}_{Lm}(q)|i\rangle =\langle J'M'|\hat{S}^{C}_{Lm}(q)|JM\rangle$, $\hat{S}^{0}_{Lm}(q)_{fi} \equiv \langle f|\hat{S}^{\parallel}_{Lm}(q)|i\rangle =\langle J'M'|\hat{S}^{\parallel}_{Lm}(q)|JM \rangle $ and $\hat{S}^{\pm1}_{Lm}(q)_{fi} = -[\hat{S}^{E}_{Lm}(q)_{fi} \pm \hat{S}^{M}_{Lm}(q)_{fi}]/\sqrt{2}$. The quantities $\hat{S}^{C}_{Lm}(q)$, $\hat{S}^{\parallel}_{Lm}(q)$, $\hat{S}^{E}_{Lm}(q)$ and $\hat{S}^{M}_{Lm}(q)$, respectively, are the Coulomb, longitudinal, electric and magnetic multipoles. The quantum numbers $JM$ and $J'M'$ are the total spins of the nucleus in the initial and final states together with their respective projections.

The inverse expressions of the multipoles are
\begin{align}
	\hat{S}^{C}_{Lm}(q)&= i^{L}\int \rho_S(\textbf{r}) A^{C}_{Lm}(q,\textbf{r})\,d^3\textbf{r}, \tag{2.16a} \label{eq16a}	\\     
    \hat{S}^{\parallel}_{Lm}(q)&= i^{L-1}\int \textbf{J}_S(\textbf{r}).\textbf{A}^{\parallel}_{Lm}(q,\textbf{r})\,d^3\textbf{r}, \tag{2.16b} \label{eq16b} \\
    \hat{S}^{E}_{Lm}(q)&= i^{L+1}\int \textbf{J}_S(\textbf{r}).\textbf{A}^{E}_{Lm}(q,\textbf{r})\,d^3\textbf{r}, \tag{2.16c} \label{eq16c} \\
    \hat{S}^{M}_{Lm}(q)&= i^{L}\int \textbf{J}_S(\textbf{r}).\textbf{A}^{M}_{Lm}(q,\textbf{r})\,d^3\textbf{r} \tag{2.16d} \label{eq16d},
\end{align}
where $A^{C}_{Lm}(q,\textbf{r})=j_L(qr)Y_{Lm}(\underline{\mathbf{r}})$, $\textbf{A}^{\parallel}_{Lm}(q,\textbf{r})=[\boldsymbol\nabla A^{C}_{Lm}(q,\textbf{r})]/q$, $\textbf{A}^{E}_{Lm}(q,\textbf{r})=-i[\boldsymbol\nabla \times \textbf{A}^{M}_{Lm}(q,\textbf{r})]/q$ and $\textbf{A}^{M}_{Lm}(q,\textbf{r}) = j_L(qr)\textbf{Y}^L_{Lm}(\underline{\mathbf{r}})$ are the basis multipole fields of a vector field \cite{36,38,39}. The quantity $\textbf{Y}^L_{Lm}(\underline{\mathbf{r}})$ is the vector spherical harmonic, which satisfies the following relations $\textbf{Y}^{L'}_{Lm}(\underline{\mathbf{r}})=\sum\limits_{m'p}C^{Lm}_{L'm'1p}Y_{L'm'}(\underline{\mathbf{r}})\boldsymbol{\zeta}_p$ and $\textbf{L}Y_{Lm} (\underline{\mathbf{r}})=\sqrt{L(L+1)}\textbf{Y}^L_{Lm}(\underline{\mathbf{r}})$, where $C^{Lm}_{L'm'1p}$ is the Clebsch--Gordan coefficient \cite{23}. In the above expressions, $\textbf{L}$ is the angular momentum operator, while its eigenvalue $L$ specifies the order of the multipoles.

We now recall that the general structure of the electromagnetic current and the neutral weak current, according to the unified electroweak theory, has the form \cite{19,34,35,36}
\begin{align}
	J^F_\mu &= V^{00}_\mu + V^{10}_\mu, \tag{2.17a} \label{eq17a}	\\     
    J^Z_\mu &= V_\mu + A_\mu : V_\mu = \beta^{(0)}_V V^{00}_\mu + \beta^{(1)}_V V^{10}_\mu, A_\mu = \beta^{(0)}_A A^{00}_\mu + \beta^{(1)}_A A^{10}_\mu \tag{2.17b} \label{eq17b}.
\end{align}
The quantity $V_\mu$ is the vector weak current and $A_\mu$ is the pseudovector weak current or the axial current. The superscripts (00) and (10) specify the isospin and its projection associated with the current. The symbols $\beta^{(0)}_V, \beta^{(1)}_V, \beta^{(0)}_A$ and $\beta^{(1)}_A$ denote the parameters in the unified electroweak interaction model. In the Weinberg–-Salam model, they
are given by $\beta^{(0)}_V = -2x_\text{W}, \beta^{(1)}_V = 1 - 2 x_\text{W}, \beta^{(0)}_A = 0$ and $\beta^{(1)}_A = 1$ \cite{34,35}. The components of the vector current in Eq. \eqref{eq17b} are proportional to the corresponding components of the electromagnetic current in Eq. \eqref{eq17a} and they differ from each other only by the parameters $\beta^{(0)}_V$ and $\beta^{(1)}_V$. With the current structure given in Eqs. \eqref{eq17a}-\eqref{eq17b}, the multipole expansions of Eqs. \eqref{eq15a}-\eqref{eq15b} and \eqref{eq16a}-\eqref{eq16d} are separately performed for three currents, that is, when $J_\mu = J^F_\mu$ then $S^X_{Lm} = F^X_{Lm}$  and when $J_\mu = J^Z_\mu$  then $S^X_{Lm} = V^X_{Lm} + A^X_{Lm} $ \cite{24}.

According to the Wigner--Eckart theorem, the dependence of the matrix elements in Eqs. \eqref{eq15a}-\eqref{eq15b} on the projection quantum numbers of the initial and final states can be expressed in terms of the Clebsch--Gordan coefficient, while the remaining factor is the reduced matrix element of the corresponding multipole operator. The explicit form of this theorem is written as follows \cite{40}
\begin{equation}
	\langle J'M'|\hat{S}^{X}_{Lm}(q)|JM\rangle = \frac{(-1)^{2L}}{\sqrt{2J'+1}} C^{J'M'}_{JM Lm}\langle J'||\hat{S}^{X}_{Lm}(q)||J\rangle  \tag{2.18},
\label{eq18}
\end{equation}
where the quantity $\langle J'||\hat{S}^{X}_{Lm}(q)||J\rangle \equiv S^X_L$ is called the nuclear form factor with $X \equiv C,\parallel, E$ and $M$. Then, using Eq. \eqref{eq18}, we can calculate the terms in Eqs. \eqref{eq12a}-\eqref{eq12f} one by one, where the longitudinal components can be neglected compared with the other components. As a result, all the coefficients in Eqs. \eqref{eq12a}-\eqref{eq12f} can now be expressed in terms of the nuclear form factors as follows
\begin{align}
	A_1 &= H \sum_L \Big\{u_C (F_L^C)^2 
    + u_T \left[ (F_L^E)^2 + (F_L^M)^2 \right] 
    \Big \},	\tag{2.19a} \label{eq19a}\\
	A_2 &= 0,	\tag{2.19b}	\label{eq19b}\\
	B_1 &= H \sum_L \left[u_C F_L^C V_L^C 
    + u_T ( F_L^E V_L^E + F_L^M V_L^M) \right], \tag{2.19c} \label{eq19c} \\
    B_2 &= H \sum_L u_T'\left( F_L^E A_L^M + F_L^M A_L^E \right), \tag{2.19d} \label{eq19d} \\
    C_1 &= H \sum_L \Big\{u_C \left[ (V_L^C)^2 + (A_L^C)^2 \right] + u_T \left[ (V_L^E)^2 + (V_L^M)^2 + (A_L^E)^2 + (A_L^M)^2 \right] \Big\}, \tag{2.19e} \label{eq19e}  \\
    C_2 &= 2 H \sum_L u'_T \left( V_L^E A_L^M + V_L^M A_L^E \right). \tag{2.19f} \label{eq19f}
\end{align}

In Eqs. \eqref{eq19a}-\eqref{eq19f}, $ |J-J'| \leq L \leq J + J'$ according to the selection rule, $H \equiv 4\pi/(2J+1)$, with $J$ and $J'$ denoting the nuclear spins in the initial and final states, respectively. The kinematic coefficients that arise in the intermediate steps of the calculation are given by
\begin{align}
	u_C &= 2\varepsilon \varepsilon' + \frac{Q^2}{2} = 2\varepsilon^2(1-x^2),	\tag{2.20a} \label{eq20a}\\
	u_T &=k^2_t - \frac{Q^2}{2} = \varepsilon^2(1+x^2),	\tag{2.20b}	\label{eq20b}\\
	u'_T &=\varepsilon'k_\parallel - \varepsilon k'_\parallel = 2\varepsilon^2x, \tag{2.20c} \label{eq20c}
\end{align}
with $x\equiv \sin(\theta/2)$. Equations \eqref{eq20a}-\eqref{eq20c} are obtained by using the formulas $q^2 = \varepsilon^2+ \varepsilon'^2 - 2\varepsilon\varepsilon'\cos\theta = 4\varepsilon^2x^2, \varepsilon^2 = k^2_\parallel+ k^2_t, \varepsilon'^2 = k'^2_\parallel+ k'^2_t, k^2_t = k^2 - k^2_\parallel, k_\parallel = \varepsilon(\varepsilon-\varepsilon'\cos\theta)/q$ and $k'_\parallel = \varepsilon'(\varepsilon\cos\theta-\varepsilon')/q$.

Equations \eqref{eq11a}-\eqref{eq11c}, together with Eqs. \eqref{eq19a}-\eqref{eq19f} and \eqref{eq20a}-\eqref{eq20c}, provide the general formula for the polarized electron scattering cross section from unoriented light nuclei within the framework of the unified electroweak theory \cite{24,25,26}. The calculations of the nuclear form factors in Eqs. \eqref{eq19a}-\eqref{eq19f}, or more generally, of the scattering cross section \eqref{eq11a}-\eqref{eq11c}, require the use of a specific nuclear structure model. It can be seen that Eq. \eqref{eq11a} represents the multipole expansion of the pure electromagnetic scattering cross section, in which all the nuclear form factors appear only in Eq. \eqref{eq19a}, while the kinematic coefficients are determined by Eqs. \eqref{eq20a} and \eqref{eq20b}. In this case, the calculations could be carried out using the explicit expressions for the electromagnetic multipole operators and their matrix element formulas given in Refs. \cite{23,24}. When the weak interaction is present, in addition to the electromagnetic and weak scattering cross sections, an additional cross section term, given by Eq. \eqref{eq11b}, also arises from the interference between the two interactions. Although the possible values of $L$ in Eqs. \eqref{eq19a}-\eqref{eq19f} are restricted by the selection rule, the electroweak scattering problem is much more complex than in the case of the pure electromagnetic interaction.

As is well known, two different scattering cross sections are obtained for left- and right-polarized electrons scattering from the same target nucleus at the same incident electron energy and scattering angle. This asymmetry can be observed experimentally and is theoretically defined in terms of the corresponding scattering cross sections as follows \cite{14,19}
\begin{equation}
	A_{RL}= \frac{\tilde{\sigma}(1)-\tilde{\sigma}(-1)}{\tilde{\sigma}(1)+\tilde{\sigma}(-1)} \tag{2.21},
\label{eq21}
\end{equation}
where the subscripts $RL$ stand for right- and left-handed polarizations, respectively. In Eq. \eqref{eq21}, we denote $\tilde{\sigma}(\xi) \equiv [\sigma(\xi,\xi'= 1) + \sigma(\xi,\xi'= -1)]/2$ as the scattering cross section averaged over the polarization states of the scattered electron. Recall that the asymmetry arising from the nuclear spin orientation has already been eliminated, since we are considering unoriented nuclei. This means that the asymmetry under consideration arises entirely from the weak interaction. As a consequence of the multipole expansion of the scattering cross section, the asymmetry can now be written as
\begin{equation}
	A_{RL}= \frac{2\alpha\lambda(g_A B_1 + g_V B_2) + \lambda^2[2g_V g_A C_1 + (g^2_V + g^2_A)C_2]}{\alpha^2 A_1 + 2\alpha\lambda(g_V B_1 + g_A B_2) + \lambda^2[(g^2_V + g^2_A)C_1 + 2g_V g_AC_2]} \tag{2.22},
\label{eq22}
\end{equation}
where the coefficient $A_2$ is absent because it is equal to zero, as shown in Eq. \eqref{eq19b}. This is the general formula for the asymmetry in neutral-current electron scattering from light nuclei, expressed in terms of the nuclear form factors within the framework of the unified electroweak theory.

In Eq. \eqref{eq22}, the numerator originates from the difference between the two scattering cross sections corresponding to the initially left- and right-polarized electrons. Its magnitude includes both the electromagnetic-weak interference term and the pure weak interaction term. If we neglect the term associated with $\lambda^2$ in Eq. \eqref{eq22}, the given expression will reduce to the conventional asymmetry presented in previous studies \cite{13,14}. In addition, it also shows that the asymmetry arises ($A_{RL} \ne 0$) only in the presence of the weak interaction and parity violation. Indeed, when $\lambda \to 0$, the asymmetry vanishes, and the scattering cross sections for left- and right-polarized electrons coincide. This result reflects the well-established parity conservation of the electromagnetic interaction. In parallel, the denominator comes from the sum of the two scattering cross sections and its magnitude is mainly governed by the pure electromagnetic interaction term $\alpha^2 A_1$.

To further clarify the meaning and role of each interaction in contributing to the asymmetry, we divide the terms in the scattering cross section of Eqs. \eqref{eq11a}-\eqref{eq11c} into two groups, as in Ref. \cite{26}. The first group consists of terms that do not involve electron polarization, including $\sigma^0_F, \sigma^0_{FZ}$ and $\sigma^0_Z$, while the second group consists of terms that arise from electron polarization, including $\sigma^{\xi\xi'}_F, \sigma^{\xi\xi'}_{FZ}$ and $\sigma^{\xi\xi'}_Z$, respectively. Accordingly, substituting these terms into the numerator of Eq. \eqref{eq21}, the contributions from the first group vanish completely. Furthermore, due to $\sigma^{\xi1}_F + \sigma^{\xi-1}_F = 0$, only the contributions from $\sigma^{\xi\xi'}_{FZ}$ and $\sigma^{\xi\xi'}_Z$ are nonzero, as indicated in Eq. \eqref{eq22}. This shows that the terms $\sigma^0_F, \sigma^0_{FZ},\sigma^0_Z$ and $\sigma^{\xi\xi'}_F$ belong to the parity-preserving part of the unified electroweak interaction, while the two terms $\sigma^{\xi\xi'}_{FZ}$ and $\sigma^{\xi\xi'}_Z$ belong to its parity-violating part. Similarly, in the denominator of Eq. \eqref{eq22}, the sum $\sigma^0_F + \sigma^0_{FZ} + \sigma^0_Z$ (without $\sigma^{\xi\xi'}_F$) is the pure parity-preserving part, since all parity-violating terms vanish completely. Thus, Eq. \eqref{eq22} illustrates the relative contributions of the parity-violating and parity-preserving parts of the unified electroweak interaction. In addition, we can see that the electromagnetic interaction contributes via the term $\sigma^{\xi\xi'}_{FZ}$ to parity violation, unlike in pure electromagnetic scattering, where parity is conserved. Meanwhile, the weak interaction also gives rise to both parity-violating ($\sigma^{\xi\xi'}_{FZ}$ and $\sigma^{\xi\xi'}_{Z}$) and parity-conserving ($\sigma^0_{FZ}$ and $\sigma^0_Z$) contributions. As a result, the parity-preserving and parity-violating parts of the unified electroweak interaction are now distinguished through the multipole expansion for the scattering cross section, together with the asymmetry, defined by Eqs. \eqref{eq11a}-\eqref{eq11c} and \eqref{eq22}. In principle, these two parts can be determined separately from the nuclear form factors given in Eqs. \eqref{eq19a}-\eqref{eq19f}.

Another noteworthy feature is that the weak interaction is present even for unpolarized electron beams. Although the weak interaction contributes to the scattering process via the terms $\sigma^0_{FZ}$ and $\sigma^0_Z$, it does not lead to any observable effect such as the asymmetry that arises in polarized electron scattering. However, its role and impact can be theoretically evaluated through the scattering cross section given by Eqs. \eqref{eq11a}-\eqref{eq11c} for the case $\xi =\xi' = 0$. More specifically, we can consider the following ratio $R^0 = (\sigma^0_{FZ} + \sigma^0_Z)/\sigma^0_F$ in unpolarized electron-nucleus scattering. It will be calculated directly in terms of the nuclear form factors as follows
\begin{equation}
	R^{0}= \frac{2\alpha\lambda(g_V B_1 + g_A B_2) + \lambda^2[(g^2_V + g^2_A)C_1 + 2g_V g_A C_2]}{\alpha^2 A_1} \tag{2.23}.
\label{eq23}
\end{equation}
In contrast, for polarized electrons ($\xi$ and/or $\xi' \ne 0$), in addition to $\sigma^0_{FZ}$ and $\sigma^0_Z$, the weak interaction also contributes through the terms $\sigma^{\xi\xi'}_{FZ}$ and $\sigma^{\xi\xi'}_{Z}$. Thus, the impact of the weak interaction will depend on the specific scattering processes associated with the electron polarization states before and after scattering. Accordingly, a similar ratio can be defined as follows
\begin{equation}
	R = \frac{\sigma_{FZ}(\xi,\xi')+\sigma_{Z}(\xi,\xi')}{\sigma_{F}(\xi,\xi')} \tag{2.24},
\label{eq24}
\end{equation}
where the quantities appearing in the numerator and denominator are given by the following sums $\sigma_{F/FZ/Z}(\xi,\xi') = \sigma^0_{F/FZ/Z} + \sigma^{\xi\xi'}_{F/FZ/Z}$. In addition, Eqs. \eqref{eq11a}-\eqref{eq11c} and \eqref{eq24} show that the two scattering processes corresponding to the polarization states ($\xi = 1,\xi'=0$) and ($\xi=1,\xi'=1$) yield the same ratio, given by
\begin{equation}
	R= \frac{2\alpha\lambda(g_V + g_A)(B_1 + B_2) + \lambda^2 (g_V + g_A)^2(C_1 + C_2)}{\alpha^2 A_1} \tag{2.25}.
\label{eq25}
\end{equation}
This result also demonstrates that the contribution of the weak interaction to the scattering cross section is identical for the two processes under consideration, regardless of whether the scattered electron retains its initial polarization or becomes unpolarized.

Overall, we have obtained three general formulas that allow us to investigate electroweak effects in unpolarized electron scattering [Eq. \eqref{eq23}] and polarized electron scattering [Eqs. \eqref{eq22} and \eqref{eq25}] from light nuclei, expressed in terms of the nuclear form factors [Eqs. \eqref{eq19a}-\eqref{eq19f}]. Accordingly, these formulas allow us not only to distinguish between the parity-preserving and parity-violating contributions, but also to quantify the relative contributions of the different terms to the unified electroweak interaction. In addition, Eqs. \eqref{eq19a}-\eqref{eq19f}, together with the selection rule, clarify the number and types of multipoles that contribute to electron scattering from a given nucleus for each specific state transition. This, in turn, provides a clear picture of the dynamical structure of the electroweak interaction in the scattering processes under consideration. Furthermore, in addition to their dependence on the nuclear form factors, the quantities $A_{RL}, R^0$ and $R$ also depend on the parameters of the unified electroweak theory. While a variety of methods may be used to evaluate the nuclear form factors, as outlined in paragraphs 4 and 5 of the Introduction, different models can also be employed to calculate three aforementioned quantities. Regardless of the method or model adopted, the first step is to derive the expressions for the nuclear multipole operators and subsequently calculate their matrix elements. This requires the use of a phenomenological model of nuclear structure. In the next section, we present the one-particle fractional parentage coefficient method, based on the many-particle shell model, for calculating the multiparticle matrix elements and nuclear form factors. This approach has been demonstrated to yield consistent results for light nuclei \cite{23,24,25}.
\subsection{Multipole operators and their reduced matrix elements}
Now we derive the specific expressions of the nucleon currents according to the structure described by Eqs. \eqref{eq17a}-\eqref{eq17b}, from which the nuclear currents are determined as the sum of the individual nucleon currents. The calculation is first carried out for free nucleon currents, with components given by $V^{00}_\mu = \overline{\psi}\gamma_\mu\psi/2, V^{10}_\mu = \overline{\psi}\gamma_\mu\tau_3\psi/2, A^{00}_\mu = -\overline{\psi}\gamma_\mu\gamma_5\psi/2$ and $A^{10}_\mu =- \overline{\psi}\gamma_\mu\gamma_5\tau_3\psi/2$, after which the magnetic current arising from the motion of the charge is added. The nucleon wavefunction is defined by the Dirac spinor $\psi = \begin{bmatrix} \phi \\ \chi \end{bmatrix}$ with two components $\phi = \boldsymbol\sigma.\mathbf p\chi/(\varepsilon_N - m_N)$ and $\chi = \boldsymbol\sigma.\mathbf p \phi/(\varepsilon_N + m_N)$ \cite{24}. The notation $\boldsymbol{\sigma}$ denotes a three-dimensional vector whose components are the Pauli matrices and $\tau_3 \equiv \sigma_3$ is the third Pauli matrix. The quantities $\varepsilon_N, m_N$ and  $\textbf{p} =-i\boldsymbol\nabla$ denote the energy, mass and momentum of the nucleon, respectively. The approximation $\varepsilon_N \simeq m_N$ is used in several computational steps since the nucleon momentum is small compared with its energy and mass. As a result, we obtain the following expressions
\begin{align}
	\rho_F(\mathbf{r})& = (\varepsilon^s + \varepsilon^v\tau_3) \delta(\mathbf{r}), \textbf{J}_F(\mathbf{r}) =\textbf{J}_e(\mathbf{r})+\textbf{J}_m(\mathbf{r}),	\tag{2.26a} \label{eq26a}\\
	\textbf{J}_e(\mathbf{r}) &= \frac{1}{m_N}(\varepsilon^s + \varepsilon^v\tau_3)\delta(\mathbf{r})\textbf{p}, \textbf{J}_m(\mathbf{r}) =\boldsymbol\nabla \times \boldsymbol{\mu}(\mathbf{r}),\boldsymbol{\mu}(\mathbf{r})=   \frac{1}{2m_N}(\gamma^s + \gamma^v\tau_3) \delta(\mathbf{r})\boldsymbol{\sigma},	\tag{2.26b}	\label{eq26b}\\
	\rho_A(\mathbf{r})&=  - \frac{1}{{m_N}}(\beta_A^{(0)}\eta^s + \beta_A^{(1)}\eta ^v\tau _3)\delta (\mathbf{r})\boldsymbol{\sigma }.\mathbf{p}, \mathbf{J}_A(\mathbf{r}) =  -(\beta_A^{(0)}\eta^s + \beta _A^{(1)}\eta^v \tau _3)\delta (\mathbf{r})\boldsymbol{\sigma }. \tag{2.26c} \label{eq26c}
\end{align}

Note that the axial current in Eq. \eqref{eq26c} has a negative sign, corresponding to the V-A structure, whereas a similar expression in Ref. \cite{24} has a positive sign, corresponding to the V+A structure. The electromagnetic current is also expressed as the sum of the electric current $\mathbf{J}_e(\mathbf{r})$ and the magnetic current $\mathbf{J}_m(\mathbf{r})$, where $\boldsymbol{\mu}(\mathbf{r})$ denotes the magnetization density. Recall that the vector current is proportional to the electromagnetic current, as described in Eqs. \eqref{eq17a}-\eqref{eq17b}; therefore, it is not necessary to write it explicitly here. The above calculations are performed based on the assumption that the nucleon is a point-like particle. In this case, the Dirac delta function $\delta(\mathbf{r})$ appears in order to represent the current density. The isoscalar and isovector components of the current are determined through the formal parameters describing the electromagnetic properties of protons and neutrons, namely, $\varepsilon^s = (\varepsilon_p + \varepsilon_n)/2, \varepsilon^v = (\varepsilon_p -\varepsilon_n)/2, \gamma^s = (\gamma_p + \gamma_n)/2, \gamma^v  = (\gamma_p  - \gamma_n)/2, \eta ^s = (\eta _p + \eta _n)/2 $ and $ \eta^v = (\eta_p - \eta_n)/2 $. When the finite size of the nucleon is taken into account, these parameters are replaced by the nucleon form factors. The resulting isoscalar and isovector components can then  be expressed in terms of the nucleon form factors as $G_E^s = (G_E^p + G_E^n)/ 2, G_E^v = (G_E^p - G_E^n)/ 2, G_M^s = (G_M^p + G_M^n)/ 2, G_M^v = (G_M^p - G_M^n)/2, G_A^s = (G_A^p + G_A^n)/2 = {G_P}$ and $G_A^v = (G_A^p - G_A^n)/2 = {G_A}$. In addition, at high energies, the nucleon form factors are usually parameterized in terms of dipole forms as $G_E^s = (1 - 1.91\eta ){G_D} /2, G_E^v = (1 + 1.91\eta ){G_D}/2, G_M^s = 0.44{G_D}, G_M^v = 2.35{G_D}, {G_D} = 1/{(1 + {q^2}/m_V^2)^2}, G_A^v = {G_A}(0)/{(1 + {q^2}/m_A^2)^2}$, where $ G_E^p = - G_E^n/1.91\eta = G_M^p/2.79 = - G_M^n/1.91 = {G_D}, \eta = - {Q^2}/(4m_N^2), {G_A}(0) = 1.27, m_V = 0.84 \, \rm{GeV} $ and $ m_A = 1.03 \, \rm{GeV}$ \cite{24,34,41,42,43,44,45}. The indices $p$ and $n$ denote the proton and neutron, respectively. Using dipole-based nucleon form factors allows us to account for the composite nature of the nucleon in electron-nucleus scattering. This dependency causes the nuclear form factors — which are built from these nucleon components — to decrease gradually as $Q^2$ increases. Consequently, rather than interacting with whole, rigid nucleons, high-energy electrons probe progressively smaller regions of charge and magnetization density distributions, mirroring the behavior seen in electron-nucleon scattering.

As a result, the nuclear currents that take into account the finite size of the nucleon can be written as
\begin{align} 
	\rho_F(\mathbf{r})& = \sum\limits_a X_a^F\delta (\mathbf{r} - \mathbf{r}_a), \mathbf{J}_e(\mathbf{r}) = \frac{1}{2m_N}\sum\limits_a X_a^F \big\{\delta(\mathbf{r} -\mathbf{r}_a)\mathbf{p}_a\big\}_{sym}, \nonumber \\ 
    & \hspace{3.35cm}\textbf{J}_m(\mathbf{r}) =\frac{1}{2m_N}\sum\limits_aY_a^F\delta (\mathbf{r} - \mathbf{r}_a)\boldsymbol\nabla \times \boldsymbol\sigma_a, \tag{2.27a}	\label{eq27a} \\
	\rho_A(\mathbf{r}) &= - \frac{1}{m_N}\sum\limits_a Y_a^A\delta (\mathbf{r} - \mathbf{r}_a)\boldsymbol\sigma_a.\mathbf{p}_a, \mathbf{J}_A(\mathbf{r}) = - \sum\limits_a Y_a^A\delta (\mathbf{r} - \mathbf{r}_a)\boldsymbol\sigma_a. \tag{2.27b} \label{eq27b}
\end{align}
Here the new quantities $X_a^F = G_E^s + G_E^v\tau_{a3}, Y_a^F = G_M^s + G_M^v\tau_{a3}$ and $Y_a^A = \beta _A^{(0)}G_A^s + \beta_A^{(1)}G_A^v\tau_{a3}$ are introduced. The summation is taken over $a$ = 1, 2, 3, …, where $a$ is the index associated with selected nucleons when carrying out the calculations. In addition, the convection current is written in a symmetrized form to ensure the conservation of the electromagnetic current, as in Refs. \cite{23,24}. The induced pseudoscalar form factor $G_P$ can be neglected because it is very small compared with the other form factors. Moreover, in the Weinberg--Salam model, this term vanishes because $G_P$ is associated with the coefficient $\beta_A^{(0)} = 0$.

Now, substituting the expression for $\rho_F(\mathbf{r})$ and the basis multipole field $A_{Lm}^C(q,\mathbf{r})$ into Eq. \eqref{eq16a} and performing the integration, where the Dirac delta function is nonzero only when $\mathbf{r} = \mathbf{r}_a$, we obtain the multipole operator
\begin{equation}
	\hat{F}_{Lm}^C(q) = {i^L}\sum\limits_a X_a^F{j_L}(qr_a)Y_{Lm}(\underline {\mathbf{r}}_a) \tag{2.28}.
\label{eq28}
\end{equation}
Next, we substitute the electromagnetic current density $\mathbf{J}_F(\mathbf{r}) = \mathbf{J}_e(\mathbf{r}) + \mathbf{J}_m(\mathbf{r})$, as given in Eq. \eqref{eq27a}, together with the basis multipole field $\mathbf{A}_{Lm}^E(q,\mathbf{r})$ into Eq. \eqref{eq16c} and perform the calculations following a procedure similar to that described in Refs. \cite{23,36,38}. The current conservation law and integration by parts, together with several identities given below, are used in the intermediate steps, namely \cite{36,46}, 
\begin{align} 
  \boldsymbol\nabla \times (\mathbf{r} \times \boldsymbol\nabla) &= \mathbf{r}\boldsymbol\nabla^2 - 2\boldsymbol\nabla - (\mathbf{r}.\boldsymbol\nabla)\boldsymbol\nabla,(\mathbf{r}.\boldsymbol\nabla)\boldsymbol\nabla = \boldsymbol\nabla (\mathbf{r}.\boldsymbol\nabla)-\boldsymbol\nabla,\tag{2.29a} \label{eq29a} \\
 \mathbf{B}.(\boldsymbol\nabla \times \mathbf{A})&=\boldsymbol\nabla .(\mathbf{A} \times \mathbf{B}) + \mathbf{A}.(\boldsymbol\nabla \times \mathbf{B}), \boldsymbol\nabla \times (\boldsymbol\nabla \times \mathbf{A}) = \boldsymbol\nabla(\boldsymbol\nabla.\mathbf{A}) - \boldsymbol\nabla^2\mathbf{A}.\tag{2.29b} \label{eq29b}
\end{align}
In addition, it should be noted that $\boldsymbol\nabla^2A_{Lm}^C(q,\mathbf{r}) = - q^2 A_{Lm}^C(q,\mathbf{r}), \boldsymbol\nabla .\mathbf{A}_{Lm}^M(q,\mathbf{r}) = 0$, $\boldsymbol\nabla^2\mathbf{A}_{Lm}^M(q,\mathbf{r}) = -q^2\mathbf{A}_{Lm}^M(q,\mathbf{r})$ and the integral of the term $\boldsymbol\nabla .[\boldsymbol{\mu}(\mathbf{r}) \times (\boldsymbol\nabla \times \mathbf{A}_{Lm}^M(q,\mathbf{r}))]$ vanishes when Gauss’s theorem is applied to a closed surface sufficiently far from the nucleus \cite{23,36,39}. As a result, we obtain the expression for the next electromagnetic multipole as follows
\begin{align}
	&\hat F_{Lm}^E(q) = \frac{i^Lq}{2m_N}\sum\limits_a \Big \{ \frac{X_a^F}{\sqrt{L(L + 1)}}[{r_a}{j_L}(qr_a){d_a} + {d_a}{r_a}{j_L}(qr_a)]Y_{Lm}(\underline {\mathbf{r}}_a) \nonumber \\ 
    & \hspace{8cm} + Y_a^F {j_L}(qr_a)\mathbf{Y}_{Lm}^L(\underline {\mathbf{r}} _a).\boldsymbol{\sigma}_a \Big\} \tag{2.30},
\label{eq30}
\end{align}
where $d_a\equiv d/dr_a$. Similarly, we substitute $\mathbf{J}_F(\mathbf{r})$, together with the basis multipole field $\mathbf{A}_{Lm}^M(q,\mathbf{r})$, into Eq. \eqref{eq16d} and carry out several computational steps using the formulas \cite{36,39} 
\begin{align}
    \boldsymbol{\nabla} [{j_L}(qr)Y_{Lm}(\underline {\mathbf{r}})] &= \frac{q}{[L]}[\sqrt L {j_{L - 1}}(qr)\mathbf{Y}_{Lm}^{L - 1}(\underline {\mathbf{r}}) + \sqrt {L+1} {j_{L + 1}}(qr)\mathbf{Y}_{Lm}^{L + 1}(\underline {\mathbf{r}})], \tag{2.31a}	\label{eq31a} \\
    \boldsymbol\nabla \times [{j_L}(qr)\mathbf{Y}_{Lm}^L(\underline {\mathbf{r}})] &= \frac{iq}{[L]}[\sqrt {L+1} {j_{L - 1}}(qr)\mathbf{Y}_{Lm}^{L - 1}(\underline {\mathbf{r}}) - \sqrt L {j_{L + 1}}(qr)\mathbf{Y}_{Lm}^{L + 1}(\underline {\mathbf{r}})].	\tag{2.31b}	\label{eq31b}
\end{align}
Note that the integral of the term $\boldsymbol\nabla .[\boldsymbol{\mu}(\mathbf r) \times \mathbf{A}_{Lm}^M(q,\mathbf{r})]$ also vanishes when Gauss’s theorem is applied, as in the previous case for the term $\boldsymbol\nabla .[\boldsymbol{\mu }(\mathbf{r}) \times (\boldsymbol\nabla \times \mathbf{A}_{Lm}^M(q,\mathbf{r}))]$. As a result, we obtain the following expression
\begin{equation}
    \hat F_{Lm}^M(q) = \frac{i^{L + 1}q}{2m_N[L]}\sum\limits_a \big[2X_a^F\mathbf{A}_a^L.\mathbf{l}_a +Y_a^F\mathbf{B}_a^L.\boldsymbol{\sigma}_a\big], \tag{2.32}
\label{eq32}
\end{equation}
where $\mathbf{l} = - i\mathbf{r} \times \boldsymbol\nabla $ denotes the angular momentum of the nucleon. The symbols $[L] \equiv \sqrt {2L + 1}, \mathbf{A}_a^L \equiv \mathbf{A}^L(\mathbf{r}_a)$ and $\mathbf{B}_a^L \equiv \mathbf{B}^L(\mathbf{r}_a)$ are introduced for brevity, with their explicit forms given as follows
\begin{align}
   \mathbf{A}^L(\mathbf{r}) &= \frac{1}{\sqrt {L+1}}j_{L - 1}(qr)\mathbf{Y}_{Lm}^{L-1}(\underline {\mathbf{r}}) +  \frac{1}{\sqrt L}j_{L + 1}(qr)\mathbf{Y}_{Lm}^{L+1}(\underline {\mathbf{r}}),	\tag{2.33a} \label{eq33a} \\
   \mathbf{B}^L(\mathbf{r}) &= \sqrt {L+1} j_{L-1}(qr)\mathbf{Y}_{Lm}^{L-1}(\underline {\mathbf{r}}) - \sqrt L j_{L+1}(qr)\mathbf{Y}_{Lm}^{L+1}(\underline {\mathbf{r}}). \tag{2.33b} \label{eq33b}
\end{align}

In general, all electromagnetic multipole operators have been derived, with the specific expressions for $\hat F_{Lm}^C(q),\\ \hat F_{Lm}^E(q)$ and $\hat F_{Lm}^M(q)$ given in Eqs. \eqref{eq28}, \eqref{eq30} and \eqref{eq32}, respectively. Since the vector multipoles are proportional to the corresponding electromagnetic multipoles, the expressions for $\hat V_{Lm}^C(q), \hat V_{Lm}^E(q) $ and $\hat V_{Lm}^M(q) $ can be obtained directly from the above formulas by replacing $X_a^F \to X_a^V = \beta _V^{(0)}G_E^s + \beta _V^{(1)}G_E^v\tau _{a3} $ and $Y_a^F \to Y_a^V = \beta _V^{(0)}G_M^s + \beta _V^{(1)}G_M^v\tau _{a3}$. 

Now, substituting $\rho_A(\mathbf{r})$ from Eq. \eqref{eq27b} into Eq. \eqref{eq16a} and performing the integration, we obtain the explicit expression for the Coulomb axial operator
\begin{equation}
    \hat A_{Lm}^C(q) = \frac{i^{L+1}}{m_N} \sum\limits_a Y_a^A{j_L}(q{r_a})Y_{Lm}(\underline {\mathbf{r}}_a)\boldsymbol{\nabla}_a.\boldsymbol{\sigma}_a \tag{2.34} \label{eq34}.
\end{equation}
The matrix element of operator \eqref{eq34} can be transformed by performing integration by parts and then using Eq. \eqref{eq31a}, thereby bringing it into a familiar form similar to the second term in Eq. \eqref{eq32} for further calculations. Accordingly, the matrix elements of the two terms in the expression for $\hat A_{Lm}^C$ are evaluated with the initial and final states interchanged. In practice, integration by parts does not affect the operator $Y_a^A$ or its matrix element. Finally, substituting $\mathbf{J}_A(\mathbf{r})$ from Eq. \eqref{eq27b} into Eqs. \eqref{eq16c} and \eqref{eq16d} and performing the integration, we obtain the two remaining axial multipoles, whose explicit expressions are given as follows 
\begin{align}
    \hat A_{Lm}^E(q) &= - \frac{i^{L+1}}{[L]}\sum\limits_a Y_a^A\mathbf{B}_a^L.\boldsymbol{\sigma}_a,	\tag{2.35a} \label{eq35a} \\
    \hat A_{Lm}^M(q) &=  - {i^L}\sum\limits_a Y_a^A{j_L}(qr_a)\mathbf{Y}_{Lm}^L(\underline {\mathbf{r}}_a).\boldsymbol{\sigma}_a,	\tag{2.35b} \label{eq35b}
\end{align}
where Eq. \eqref{eq31b} is used to calculate $\hat A_{Lm}^E(q)$.

Overall, we have obtained the explicit forms of all the multipole operators corresponding to the nuclear form factors appearing in the coefficients of Eqs. \eqref{eq19a}-\eqref{eq19f}. We now proceed to determine the nuclear form factors by calculating all the matrix elements of the terms appearing in Eqs. \eqref{eq28}, \eqref{eq30}, \eqref{eq32}, \eqref{eq34} and \eqref{eq35a}-\eqref{eq35b}.

For light nuclei, the total antisymmetric wavefunctions associated with the initial and final states are well described by the shell model in the $LS$ coupling scheme. Under the assumption that the nucleons move in a spherically symmetric field, the wavefunctions can be factorized into orbital, spin, and isospin parts. To represent the reduced matrix elements, we use the notations $|i\rangle \equiv |{n_i}{L_i}{S_i}{T_i}{M_{{T_i}}}{J_i}\rangle $ and $|f\rangle \equiv |{n_f}{L_f}{S_f}{T_f}{M_{{T_f}}}{J_f}\rangle $ for the initial and final states, respectively, while the curly bracket $\{\cdots\}$ denotes the 6$j$ or 9$j$ symbols. Recall that multipole operators are defined in terms of either one tensor operator or a product of several tensor operators. These tensor operators either act on one part of the wavefunction and commute with the remaining parts, or act independently on different parts of the wavefunction. For example, the spherical Bessel function acts on the radial wavefunction, while the (vector) spherical harmonic and the angular momentum act on the orbital part. The operator $\boldsymbol{\sigma}$ acts on the spin part, while the operators $X^F$ and $Y^{F,A}$ act only on the isospin part. Therefore, we use the notation ${\Im_L}$ to represent all tensor operators that act only on the orbital coordinates. The isospin matrix elements are also separated with all projection quantum numbers explicitly included for subsequent calculations.

In the shell model description, the nucleons in the filled shells form an inert spin-zero core, while the valence nucleons occupy the outer shells. Numerous studies have shown that many properties of nuclei described within this model can be understood by considering only the valence nucleons. Accordingly, in the present calculations, the nuclear wavefunctions are constructed solely from the valence nucleons in the outer shells. Furthermore, protons and neutrons are treated as two isospin projection states of the nucleon, with the conventional projection values ($+1/2$) and ($-1/2$), respectively. Within this framework, all nucleons are regarded as identical particles. In the simplest model, only a single nucleon in the outer shell is considered, and the single-particle matrix elements of the multipole operators can be calculated using the formulas given in Refs. \cite{19,23}. When two valence nucleons are considered, the two-particle matrix elements can be directly reduced to single-particle matrix elements using the well-known formulas $\langle J'_1{J_2}J'||T_k(1)||{J_1}{J_2}J \rangle, \langle {J_1}{J'_2}J'||U_k(2)||{J_1}{J_2}J \rangle, \langle J'|| {[T_{{k_1}} \times T_{{k_2}}]_k||J} \rangle$ and $\langle {J'_1}{J'_2}J'|| [T_{{k_1}}(1) \times U_{{k_2}}(2)]_k||{J_1}{J_2}J \rangle $ from angular momentum theory \cite{47,48,49}. The label (1) indicates that the operator acts only on the first part of the wavefunction and commutes with the remaining part. Likewise, the label (2) indicates that the operator acts only on the second part of the wavefunction and commutes with the first part. The notation $\langle J'||...||J\rangle$ denotes the reduced matrix elements, while the above symbol ($\times$) denotes the tensor product of two operators.

For a system of two identical nucleons in the outer shell $n{l^2},$ the matrix elements of the multipole operators can be expressed in the following general form
\begin{equation}
    \langle f||\sum\limits_a {X_a^F{\Im _L}(a)}|| i\rangle  = \sum\limits_a{\langle {n_f}{L_f}{S_f}{J_f}||\Im _L(a)||{n_i}{L_i}{S_i}{J_i}\rangle \langle {T_f}{M_{{T_f}}}|X_a^F|{T_i}{M_{{T_i}}}\rangle}, \tag{2.36} \label{eq36}
\end{equation}
where the operator associated with the isospin wavefunction is separately written, with $a$ = 1, 2. Combining this result with the Wigner--Eckart theorem \eqref{eq18} for the matrix element $\langle {T_f}{M_{{T_f}}}|X_a^F|{T_i}{M_{{T_i}}}\rangle$, we express the two-particle matrix elements in terms of one-particle matrix elements as follows \cite{25}
\begin{align}
    &\langle f||\sum_a {X_a^F{\Im_L}(a)}||i\rangle = 2\delta_{S_iS_f}\delta_{M_{T_i} M_{T_f}}(-1)^{L_i + S_i + J_i + L_f + l_i + l_f}[L_i][L_f][J_i][J_f] \left\{ \begin{array}{*{20}{c}} {L_i}&{S_i}&{J_i}\\
    {J_f}&L&{L_f} \end{array} \right\} \nonumber \\   & \hspace{5cm}\times \left\{\begin{array}{*{20}{c}} {l_i}&{l_i}&{L_i}\\ {L_f}&L&{l_f} \end{array} \right\} \langle {n_f}{l_f}||{\Im_L}||{n_i}{l_i}\rangle Q^F, \tag{2.37a} \label{eq37a} 
\end{align}
\begin{align}
 &\langle f||\sum_a {Y_a^Fj_{L'}(qr_a)\mathbf{Y}_L^{L'}(\underline {\mathbf{r}}_a).\boldsymbol{\sigma}_a}||i\rangle  = 2\sqrt 6 \delta _{M_{T_i}M_{T_f}}(-1)^{L_i + S_i + L' + l_i + l_f}[L_i][L_f][L][S_i][S_f][J_i] \nonumber \\  & \hspace{0.5cm}\times [J_f]\left\{\begin{array}{*{20} {c}} L_i&S_i&J_i\\L'&1&L\\L_f&S_f&J_f \end{array} \right\} \left\{ \begin{array}{*{20}{c}}l_i&l_i&L_i\\L_f&L'&l_f\end{array} \right\}\left\{\begin{array}{*{20}{c}}1/2&1/2&S_i\\S_f&1&1/2 \end{array} \right\} \langle {n_f}{l_f}||j_{L'}(qr)\mathbf{Y}^{L'}(\underline {\mathbf{r}})||{n_i}{l_i}\rangle Q^F, \tag{2.37b} \label{eq37b} \\ \nonumber
 \end{align}
 \begin{align}
    &\langle f || \sum_a X_a^F j_{L'}(qr_a) \mathbf{Y}_L^{L'}(\underline{\mathbf{r}}_a).\mathbf{l}_a || i \rangle = 2\delta_{S_i S_f} \delta_{M_{T_i} M_{T_f}} (-1)^{L_i + S_i + J_i + L_f + L} [L][L_i][L_f][J_i][J_f] \nonumber \\  & \hspace{0.6cm}\times \left\{ \begin{array}{*{20} {c}} L_i & S_i & J_i \\ J_f & L & L_f \end{array} \right\} \left\{ \begin{array}{*{20} {c}} l_i & l_i & L_i \\ L_f & L & l_f \end{array} \right\} \left\{ \begin{array}{*{20} {c}} L' & L & 1 \\ l_i & l_i & l_f \end{array} \right\} \langle l_i || \mathbf{l} || l_i \rangle \langle n_f l_f || j_{L'}(qr) \mathbf{Y}^{L'}(\underline{\mathbf{r}}) || n_i l_i \rangle Q^F, \tag{2.37c} \label{eq37c}\\ \nonumber
\end{align}
\begin{align}
    &\langle i || \sum_a Y_a^A j_{L'}(qr_a)\mathbf{Y}_L^{L'}(\underline{\mathbf{r}}_a)\cdot\boldsymbol{\sigma}_a ||f\rangle = 2\sqrt{6} \delta_{M_{T_i}M_{T_f}}(-1)^{L_f + S_f + L' + l_i + l_f}[L][L_i][L_f][S_i][S_f][J_i]\nonumber \\  & \hspace{0.6cm}\times [J_f]\left\{ \begin{array}{*{20} {c}} L_f&S_f&J_f\\ L'&1&L\\ L_i&S_i&J_i \end{array} \right\} \left\{ \begin{array}{*{20} {c}} l_f&l_f&L_f\\ L_i&L'&l_i \end{array} \right\} \left\{ \begin{array}{*{20} {c}} 1/2&1/2&S_f\\ S_i&1&1/2 \end{array} \right\} \langle n_i l_i || j_{L'}(qr)\mathbf{Y}^{L'}(\underline{\mathbf{r}}) || n_f l_f\rangle Q^A \tag{2.37d} \label{eq37d}.
\end{align}
The factor of 2 on the right-hand side of the formulas above arises from performing the summation over the nucleons. Formula \eqref{eq37d}, with the initial and final state indices interchanged, will be used to calculate the matrix elements of the operator $\hat A_{Lm}^C(q)$ after performing integration by parts. The symbols ${Q^F}$ and ${Q^A}$ denote the isospin matrix elements, whose explicit expressions are given as follows
\begin{align}
    Q^F &= \delta_{T_i T_f} G_{E,M}^s + (-1)^{T_i} \sqrt{6} [T_f] C_{T_i M_{T_i} 10}^{T_f M_{T_f}} G_{E,M}^v, \tag{2.38a} \label{eq38a}\\
Q^A &= \delta_{T_i T_f} \beta_A^{(0)} G_A^s + (-1)^{T_i} \sqrt{6} [T_f] C_{T_i M_{T_i} 10}^{T_f M_{T_f}} \beta_A^{(1)} G_A^v. \tag{2.38b} \label{eq38b}
\end{align}

Now we consider the matrix elements of the multipole operators for nuclei with three or more valence nucleons. In Ref. \cite{24}, we derived their formulas in detail for subsequent calculations. These formulas were then modified to cover a wider range of light nuclei and to obtain more symmetric forms, as given in Ref. \cite{25}. To derive these expressions, we first represent the matrix elements of the multipole operators in the form of Eq. \eqref{eq36} and then apply the formulas for the matrix elements of the relevant tensor operators from angular momentum theory, following a procedure similar to that used for the two-particle system. However, the wavefunctions of the $A'$ valence nucleons are expressed as \cite{30}
\begin{align}
    \Psi(l^n \tilde{n} LST) = \sum_{\tilde{n}_P Pm} \langle \psi \{ | \psi_P \rangle C_{L_P M_{L_P} l m_l}^{LM} C_{S_P M_{S_P} s m_s}^{S M_S} C_{T_P M_{T_P} t m_t}^{T M_T} \Psi(l^{n-1} \tilde{n}_P P) \varphi_{lst}(n),\tag{2.39} \label{eq39}
\end{align}
where $P \equiv L_P, S_P, T_P$ represents the quantum numbers characterizing the parent states, i.e., the possible states of the $(n-1)$ particle system. The symbol $\langle \psi \{| \psi_P \rangle$ denotes the one-particle fractional parentage coefficient. The notations $\tilde{n}$ and $n$ are additional quantum numbers, and the subscripts $lst$ together with $m \equiv m_l, m_s, m_t$ characterize the state of the remaining particle. However, the Clebsch--Gordan coefficients in Eq. \eqref{eq39} need not be considered again because the dependence on projection quantum numbers has been previously separated through the Wigner--Eckart theorem when performing the multipole expansion of the nuclear transition currents in Eqs. \eqref{eq15a}-\eqref{eq15b}. In addition, since the valence nucleons are identical, they have the same orbital, spin, and isospin quantum numbers, i.e., $l_1 = l_2 = \dots = l_{A'}$, $s_1 = s_2 = \dots = s_{A'}$ and $t_1 = t_2 = \dots = t_{A'}$. Therefore, summing over $a$ gives rise to the factor corresponding to the number of particles, $A'$, similar to the case of the two-particle system considered previously.

As a result, we obtain the reduced matrix elements for an identical particle system $nl^{A'}$, expressed in terms of the corresponding one-particle matrix elements as follows
\begin{align}
    &\langle f || \sum_a X_a^F \Im_L(a) || i \rangle = \delta_{S_i S_f} \delta_{M_{T_i} M_{T_f}} A' [L_i][L_f][J_i][J_f] \sum_P (-1)^{L_P + S_i + J_i + l_i} \nonumber \\ & \hspace{2cm} \times \langle \psi_i \{ | \psi_P \rangle \langle \psi_f \{ | \psi_P \rangle \left\{ \begin{array}{ccc} l_i & L_P & L_i \\ L_f & L & l_f \end{array} \right\} \left\{ \begin{array}{ccc} L_i & S_i & J_i \\ J_f & L & L_f \end{array} \right\} \langle n_f l_f || \Im_L || n_i l_i \rangle Q_P^F, \tag{2.40a} \label{eq40a}
\end{align}
\begin{align}
     &\langle f || \sum_a Y_a^F j_{L'}(q r_a) \mathbf{Y}_L^{L'}(\underline{\mathbf{r}}_a) \cdot \boldsymbol{\sigma}_a || i \rangle = \delta_{M_{T_i} M_{T_f}} \sqrt{6} A' [L] [L_i][L_f][S_i][S_f][J_i][J_f] \nonumber \\ & \hspace{1cm}\times \sum_P (-1)^{L_P + S_P + L' + L_f + S_f + l_i + 3/2} \langle \psi_i \{ | \psi_P \rangle \langle \psi_f \{ | \psi_P \rangle \left\{ \begin{array}{ccc} L_i & S_i & J_i \\ L' & 1 & L \\ L_f & S_f & J_f \end{array} \right\} \left\{ \begin{array}{ccc} l_i & L_P & L_i \\ L_f & L' & l_f \end{array} \right\} \nonumber \\ & \hspace{1cm} \times \left\{ \begin{array}{ccc} 1/2 & S_P & S_i \\ S_f & 1 & 1/2 \end{array} \right\} \langle n_f l_f || j_{L'}(qr) \mathbf{Y}^{L'}(\underline{\mathbf{r}}) || n_i l_i \rangle Q_P^F , \tag{2.40b} \label{eq40b}
\end{align}
\begin{align}
    &\langle f || \sum_a X_a^F j_{L'}(q r_a) \mathbf{Y}_L^{L'}(\underline{\mathbf{r}}_a) \cdot \mathbf{l}_a || i \rangle = \delta_{S_i S_f} \delta_{M_{T_i} M_{T_f}} A' [L][L_i][L_f][J_i][J_f] \nonumber \\ & \hspace{0.8cm} \times \sum_P (-1)^{L_P + L + S_i + J_i + l_f} \langle \psi_i \{ | \psi_P \rangle \langle \psi_f \{ | \psi_P \rangle \left\{ \begin{array}{ccc} L_i & S_i & J_i \\ J_f & L & L_f \end{array} \right\} \left\{ \begin{array}{ccc} l_i & L_P & L_i \\ L_f & L & l_f \end{array} \right\} \left\{ \begin{array}{ccc} L' & L & 1 \\ l_i & l_i & l_f \end{array} \right\} \nonumber \\ & \hspace{1cm} \times \langle l_i || \mathbf{l} || l_i \rangle \langle n_f l_f || j_{L'}(qr) \mathbf{Y}^{L'}(\underline{\mathbf{r}}) || n_i l_i \rangle Q_P^F , \tag{2.40c} \label{eq40c}
 \end{align}
 \begin{align}
    &\langle i || \sum_a Y_a^A j_{L'}(q r_a) \mathbf{Y}_L^{L'}(\underline{\mathbf{r}}_a) \cdot \boldsymbol{\sigma}_a || f \rangle = \delta_{M_{T_i} M_{T_f}} \sqrt{6} A' [L][L_i][L_f][S_i][S_f][J_i][J_f] \nonumber \\ & \hspace{1cm} \times \sum_P (-1)^{L_P + S_P + L' + L_i + S_i + l_f + 3/2} \langle \psi_i \{ | \psi_P \rangle \langle \psi_f \{ | \psi_P \rangle \left\{ \begin{array}{ccc} L_f & S_f & J_f \\ L' & 1 & L \\ L_i & S_i & J_i \end{array} \right\} \left\{ \begin{array}{ccc} l_f & L_P & L_f \\ L_i & L' & l_i \end{array} \right\} \nonumber \\ & \hspace{1cm} \times  \left\{ \begin{array}{ccc} 1/2 & S_P & S_f \\ S_i & 1 & 1/2 \end{array} \right\} \langle n_i l_i || j_{L'}(qr) \mathbf{Y}^{L'}(\underline{\mathbf{r}}) || n_f l_f \rangle Q_P^A . \tag{2.40d} \label{eq40d}
\end{align}
In the formulas above, the isospin matrix elements are given by
\begin{equation}
Q_P^F = \delta_{T_i T_f} G_{E,M}^s + (-1)^{T_P + T_f + 3/2} \sqrt{6} [T_i] C_{T_i M_{T_i} 10}^{T_f M_{T_f}} \left\{ \begin{array}{ccc} 1/2 & 1 & 1/2 \\ T_f & T_P & T_i \end{array} \right\} G_{E,M}^v, \tag{2.41a} \label{eq41a}
\end{equation}
\begin{equation}
Q_P^A = \delta_{T_i T_f} \beta_A^{(0)} G_A^s + (-1)^{T_P + T_f + 3/2} \sqrt{6} [T_i] C_{T_i M_{T_i} 10}^{T_f M_{T_f}} \left\{ \begin{array}{ccc} 1/2 & 1 & 1/2 \\ T_f & T_P & T_i \end{array} \right\} \beta_A^{(1)} G_A^v, \tag{2.41b} \label{eq41b}
\end{equation}
where $Q_P^{F,A} \equiv Q_0^{F,A}$, $Q_{1/2}^{F,A}$ and $Q_1^{F,A}$ correspond to $T_P = 0$, $1/2$ or $1$, depending on the number of nucleons in the parent states. Formula \eqref{eq40d}, with the initial and final state indices interchanged, is also used to calculate the matrix elements appearing in the expression of the operator in Eq. \eqref{eq34} after performing integration by parts.

By combining the one-particle matrix elements given in Ref. \cite{23}, the two-particle matrix elements given in Eqs. \eqref{eq37a}-\eqref{eq37d} and the multiparticle matrix elements given in Eqs. \eqref{eq40a}-\eqref{eq40d}, we can calculate the nuclear form factors [Eqs. \eqref{eq19a}-\eqref{eq19f}], the asymmetry [Eq. \eqref{eq22}] and the scattering cross section ratios [Eqs. \eqref{eq23} and \eqref{eq25}] for a wide range of light nuclei. This approach is particularly advantageous because the one-particle fractional parentage coefficients have been given in detail for many cases involving different numbers of nucleons \cite{27}. In performing the calculations, it should be noted that all the matrix elements of the multipole operators are real \cite{39}. Consequently, $\hat F_{Lm}^C$, $\hat F_{Lm}^E$, 
$\hat V_{Lm}^C$, $\hat V_{Lm}^E$ and $\hat A_{Lm}^M$ are all even multipoles, while all 
the remaining multipoles are odd.

In the next section, Eqs. \eqref{eq37a}-\eqref{eq37d} will be used to calculate the nuclear form factors for 
electron scattering from the $^{6}\text{Li}$ nucleus, while Eqs. \eqref{eq40a}-\eqref{eq40d} will be used for 
the $^{7}\text{Li}$ and $^{7}\text{Be}$ nuclei. In addition, both the inelastic and elastic electron scattering processes involving the $^{7}\text{Li}$ nucleus will be investigated 
simultaneously. This allows us to distinguish between the contributions of the two individual processes using the experimental data, provided that data for the corresponding 
quantities are available. A comparative analysis of the cases under consideration is also conducted to further elucidate the weak interaction in complex systems such as atomic nuclei.

\section{Results and Discussion}
\subsection{Elastic scattering on $^6$Li}

We now consider elastic electron scattering from $^6$Li when the nucleus is in its ground state. In this state, the nucleus has spin 1 and $J_i = J_f = 1$, so the 
multipoles must satisfy the condition $0 \le L \le 2$ according to the selection rule. 
We also recall that the multipoles $\hat F_{Lm}^E$, $\hat V_{Lm}^E$ and $\hat A_{Lm}^M$ 
are forbidden in elastic scattering processes. Consequently, the allowed 
multipoles are $\hat F_{0m}^C$, $\hat F_{2m}^C$, $\hat F_{1m}^M$, $\hat V_{0m}^C$, 
$\hat V_{2m}^C$, $\hat V_{1m}^M$, $\hat A_{1m}^C$ and $\hat A_{1m}^E$. Their explicit 
expressions, derived from Eqs. \eqref{eq28}, \eqref{eq32}, \eqref{eq34} and \eqref{eq35a}, are given as follows
\begin{align}
\hat F_{0m}^C(q) &= \sum_a X_a^F j_0(qr_a) Y_{0m}(\underline{\mathbf{r}}_a), \tag{3.1a} \label{eq42a} \\
\hat F_{2m}^C(q) &= - \sum_a X_a^F j_2(qr_a) Y_{2m}(\underline{\mathbf{r}}_a), \tag{3.1b} \label{eq42b} \\
\hat F_{1m}^M(q) &= - \frac{q}{2\sqrt{3} m_N} \sum_a \Big\{ X_a^F [ \sqrt{2} j_0(qr_a) \mathbf{Y}_{1m}^0(\underline{\mathbf{r}}_a) + 2j_2(qr_a) \mathbf{Y}_{1m}^2(\underline{\mathbf{r}}_a) ] \cdot \mathbf{l}_a \nonumber \\
    &\hspace{2.7cm} + Y_a^F [ \sqrt{2} j_0(qr_a) \mathbf{Y}_{1m}^0(\underline{\mathbf{r}}_a) - j_2(qr_a)\mathbf{Y}_{1m}^2(\underline{\mathbf{r}}_a) ] \cdot \boldsymbol{\sigma}_a \Big\}, \tag{3.1c} \label{eq42c}
\end{align}

\begin{align}
\hat A_{1m}^C(q) &= - \frac{1}{m_N} \sum_a Y_a^A j_1(qr_a) Y_{1m}(\underline{\mathbf{r}}_a) \boldsymbol{\nabla}_a \cdot \boldsymbol{\sigma}_a, \tag{3.1d} \label{eq42d} \\
\hat A_{1m}^E(q) &= \frac{1}{\sqrt{3}} \sum_a Y_a^A \big[ \sqrt{2} j_0(qr_a) \mathbf{Y}_{1m}^0(\underline{\mathbf{r}}_a) - j_2(qr_a) \mathbf{Y}_{1m}^2(\underline{\mathbf{r}}_a)\big] \cdot \boldsymbol{\sigma}_a. \tag{3.1e} \label{eq42e}
\end{align}
The operators $\hat V_{0m}^C$, $\hat V_{2m}^C$ and $\hat V_{1m}^M$ have the same 
expressions as those in Eqs. \eqref{eq42a}-\eqref{eq42c}, except that $X_a^F$ and $Y_a^F$ are 
replaced by $X_a^V$ and $Y_a^V$, respectively.

The matrix elements of the above multipole operators are calculated for two valence nucleons in the outer shell using Eqs. \eqref{eq37a}-\eqref{eq37d}, where the wavefunctions in the initial 
and final states correspond to the quantum numbers $n_i = n_f = 1$, $L_i = L_f = 0$, $l_i = l_f = 1$, $S_i = S_f = 1$, $J_i = J_f = 1$, $T_i = T_f = 0$ and $M_{T_i} = M_{T_f} = 0$. The two valence nucleons in the $1p$ shell consist of one proton and one neutron. The two-nucleon system is in the $^{13}S$ state, with the state notation conventionally defined as $^{2T+1,2S+1}L$ according to the $LS$ coupling scheme. The Clebsch--Gordan coefficients in $Q^F$ and $Q^A$ are both zero, so the isovector component of the form factors also vanishes. In addition, the $6j$ and $9j$ coefficients, together with the reduced matrix elements of the spherical harmonics, can be evaluated using the formulas given in Refs. \cite{47,48,49}. After carrying out the calculations, we obtain all the nuclear form factors from the matrix elements of the operators in Eqs. \eqref{eq42a}-\eqref{eq42e}, as follows \cite{25}
\begin{align}
F_0^C(q) &= \frac{\sqrt{3}}{\sqrt{\pi}} G_E^s J_0, \tag{3.2a} \label{eq43a} \\
F_2^C(q) &= 0, \tag{3.2b} \label{eq43b} \\
F_1^M(q) &= - \frac{q}{\sqrt{\pi} m_N} G_M^s J_0, \tag{3.2c} \label{eq43c} \\
A_1^C(q) &= \frac{\sqrt{2} q}{\sqrt{\pi} m_N} \beta_A^{(0)} G_A^s J_0, \tag{3.2d} \label{eq43d} \\
A_1^E(q) &= \frac{2}{\sqrt{\pi}} \beta_A^{(0)} G_A^s J_0. \tag{3.2e} \label{eq43e}
\end{align}

The notation $J_0 \equiv \langle 1p | j_0(qr) | 1p \rangle = (1 - \frac{2z}{3}) e^{-z}$, 
with $z = \frac{q^2}{4\beta}$, where $\beta$ is the harmonic oscillator parameter, is introduced. The expression $J_0(q)$ is calculated using the harmonic oscillator radial wavefunction together with the Watson formula, as given in Ref. \cite{23}. The vector form factors have expressions similar to those in Eqs. \eqref{eq43a}-\eqref{eq43c} and can be obtained 
directly by replacing $G_E^s \to \beta_V^{(0)} G_E^s$ and $G_M^s \to \beta_V^{(0)} G_M^s$. 
The form factors above are then used to evaluate the asymmetry in Eq. \eqref{eq22} and the 
scattering cross section ratios in Eqs. \eqref{eq23} and \eqref{eq25}. It can be seen that the isovector 
component is absent from all the expressions in Eqs. \eqref{eq43a}-\eqref{eq43e}. Therefore, when the 
Weinberg--Salam model is applied, all axial form factors vanish because of the parameter 
$\beta_A^{(0)} = 0$. As a result, $B_2 = C_2 = 0$, and the asymmetry and the ratios 
under consideration depend not on the structure of the nucleus but only on the parameters 
of the unified interaction model. In models with $\beta_A^{(0)} \neq 0$, the asymmetry in Eq. \eqref{eq22}
has a similar property to that for nuclei with equal numbers of protons and neutrons ($Z = N$); that is, it is almost independent of the nuclear form factors. The dependence on the nuclear structure is reflected exclusively in the initial and final state indices 
corresponding to the transitions under consideration. In the Weinberg--Salam model, the 
asymmetry can be reduced to the following simpler form
\begin{equation}
A_{RL} = \frac{2\lambda g_A [\alpha \beta_V^{(0)} + \lambda g_V (\beta_V^{(0)})^2]}{\alpha^2 + 2\alpha \lambda g_V \beta_V^{(0)} + \lambda^2 (g_V^2 + g_A^2) (\beta_V^{(0)})^2}.
\tag{3.3} \label{eq44}
\end{equation}

Here, we reiterate an important point concerning light nuclei described within the shell model, as pointed out in Refs. \cite{23,50}, namely that the effect of the center-of-mass motion must be taken into account. This effect can be factored out as a Gaussian function, and accordingly, all matrix elements of the multipole operators must be multiplied by a correction factor of the form $e^{z/A}$, where $A$ is the nuclear mass number. 
This modification is equivalent to multiplying the scattering cross section expressions in Eqs. \eqref{eq11a}-\eqref{eq11c} by the additional factor $e^{q^2 / (2\beta A)}$. Including this correction brings the unpolarized electron scattering cross section into agreement with experimental data, as analyzed in Ref. \cite{25}, where the harmonic oscillator parameter is taken to be $\beta = 1.1526$ fm$^{-2}$ for $^6$Li. However, whether or not the center-of-mass motion is taken into account does not affect the asymmetry or the scattering cross section ratios considered here, because the correction factors in the numerator and denominator cancel each other, giving a factor of 1. In particular, when the pure weak interaction term associated with $\lambda^2$ in Eq.\eqref{eq44} is neglected, the result becomes equivalent to the case considered in Refs. \cite{13,14,19}.

In the numerical calculations, we use the fine structure constant $\alpha = 1/137$ and the electroweak parameters recommended by the Particle Data Group~\cite{51}, namely, $m_Z = 91.1879(20)~\text{GeV}$, $m_W = 80.3625(77)~\text{GeV}$ and $G_F = 1.1663785 \times 10^{-5}~\text{GeV}^{-2}$, where $m_W$ is the $W^\pm$ boson mass. These values yield $\cos^2 \theta_W = (m_W/m_Z)^2 = 0.7767$, $\sin^2 \theta_W = 1 - \cos^2 \theta_W = 0.2233$ and $g^2 = 4\sqrt{2} G_F m_Z^2 \cos^2 \theta_W = 0.4261$. Accordingly, the coupling parameters of the Weinberg--Salam model are $g_V = -0.0533$, $g_A = -1/2$, $\beta_V^{(0)} = -0.4467$, $\beta_V^{(1)} = 0.5533$, $\beta_A^{(0)} = 0$ and $\beta_A^{(1)} = 1$.

\begin{figure}[htbp]
    \centering
        % --- CỘT 1 (Bên trái) ---
    \begin{minipage}{0.48\textwidth}
        \centering
        \includegraphics[width=\textwidth]{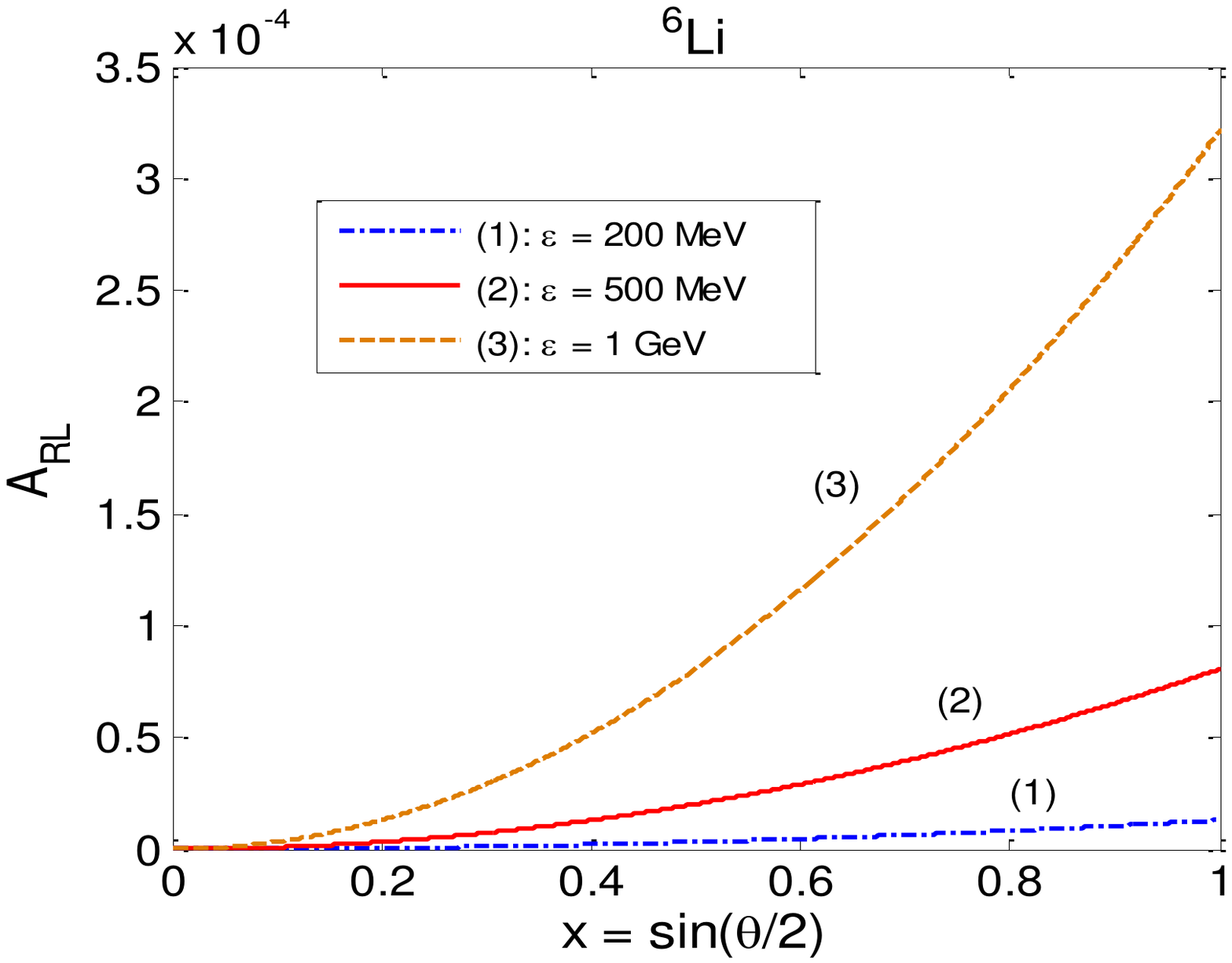} % Thay 'ten_hinh_1.png' bằng file của bạn
        \caption{The asymmetry in elastic electron scattering from $^6$Li at incident electron energies of 200 MeV, 500 MeV and 1 GeV.}
        \label{fig1}
    \end{minipage}
    \hfill % Lệnh này giúp đẩy 2 cột ra xa nhau và căn đều sang 2 bên lề
    % --- CỘT 2 (Bên phải) ---
    \begin{minipage}{0.48\textwidth}
        \centering
        \includegraphics[width=\textwidth]{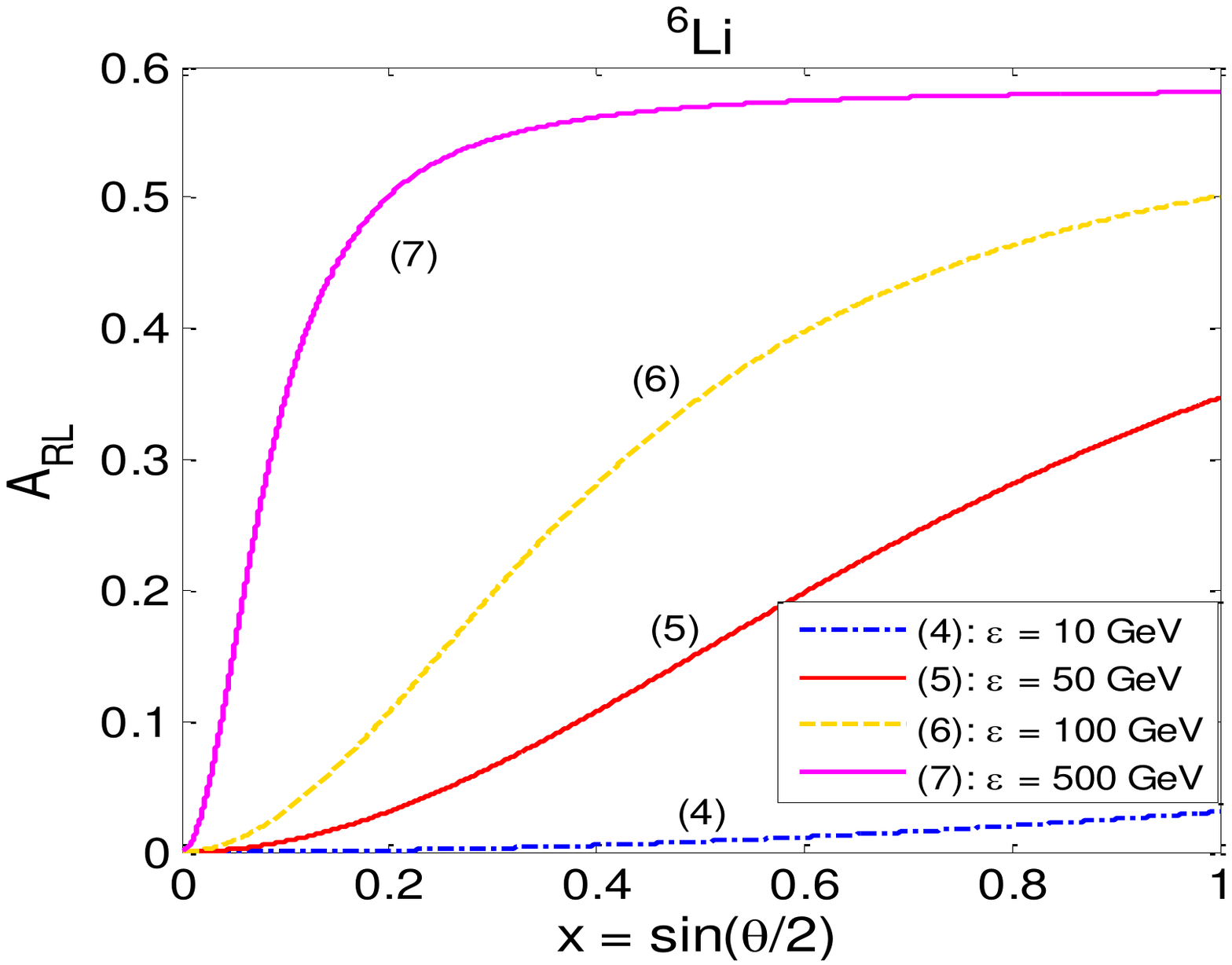} % Thay 'ten_hinh_2.png' bằng file của bạn
        \caption{The asymmetry in elastic electron scattering from $^6$Li at incident electron energies of 10 GeV, 50 GeV, 100 GeV and 500 GeV.}
        \label{fig2}
    \end{minipage}
\end{figure}

Numerical calculations of the asymmetry reveal significant differences in its order of magnitude between the incident electron energy regions below and above 10 GeV. Figure \ref{fig1} shows the asymmetry at incident electron energies of 200 MeV, 500 MeV and 1 GeV, while Figure \ref{fig2} presents the corresponding results at higher energies of 10 GeV, 50 GeV, 100 GeV and 500 GeV. The results shown in both figures fully include the contribution from the pure weak interaction term and the convection current. It can be seen that the asymmetry increases with both the incident electron energy and the scattering angle. For electron energies below 1 GeV, the asymmetry is of the order of $10^{-6}$ to $10^{-5}$, as shown by curves (1) and (2). This result is consistent with the order of magnitude obtained for the $^{12}$C, $^{16}$O or $^{40}$Ca nuclei reported in Refs. \cite{5,14}. For example, for an incident electron energy of 500 MeV, the calculated asymmetries at scattering angles of $30^\circ$ and $60^\circ$ are $0.5381 \times 10^{-5}$ and $2.0081 \times 10^{-5}$, respectively, as given in Table \ref{tab1}. When the electron energy reaches 1 GeV, curve (3) shows that the asymmetry increases very rapidly with the scattering angle. At the given angles, its magnitude has increased by a factor of about 4 compared with that at 500 MeV, reaching values of $2.1523 \times 10^{-5}$ and $8.0316 \times 10^{-5}$, respectively. In addition, at comparable energy scales, the asymmetry arising from the neutral weak interaction is almost negligible compared with that caused by the orientation of the nuclear spin polarization, as illustrated in Figure 7 on page 281 of Ref. \cite{32} for $^6$Li.
\begin{table}[htbp]
\centering 
\caption{Asymmetries including the pure weak interaction term $\sigma_Z$ and scattering cross section ratios with and without electron polarization for $^6$Li, $^7$Li and $^7$Be, calculated at incident electron energies of 500 MeV, 1 GeV and 10 GeV. At these energies, the asymmetries with and without the term $\sigma_Z$ are nearly identical (relative differences below $0.3\%$), and only the values including $\sigma_Z$ are listed. The ratio of the weak interaction contribution to the electromagnetic contribution for unpolarized electrons $R^0$ is given in the upper row, while that for polarized electrons $R$ is given in the lower row. The asterisk (*) denotes the inelastic scattering process.}

\label{tab1}
\footnotesize % Hạ cỡ chữ xuống 9pt để vừa vặn lề dọc trang giấy
\setlength{\tabcolsep}{5.2pt} % Khoảng cách đệm giữa các cột
\renewcommand{\arraystretch}{1.3} 
\begin{tabular}{cccccccccc}
\hline\hline
\raisebox{-3 ex}{\large$\varepsilon$}
 & \raisebox{-3 ex}{\large$\theta$} & \multicolumn{4}{c}{\raisebox{-1 ex}{\large $A_{RL}$}} & \multicolumn{4}{c}{\raisebox{-1 ex}{\large $R^0$ \& $R$}} \\
\cline{3-6} \cline{7-10}
 & & $^{6}\text{Li}$ & $^{7}\text{Li}$ & $^{7}\text{Be}$ & $^{7}\text{Li}^*$ & $^{6}\text{Li}$ & $^{7}\text{Li}$ & $^{7}\text{Be}$ & $^{7}\text{Li}^*$ \\
 & & $(\times 10^{-5})$ & $(\times 10^{-5})$ & $(\times 10^{-6})$ & $(\times 10^{-5})$ & $(\times 10^{-6})$ & $(\times 10^{-4})$ & $(\times 10^{-4})$ & $(\times 10^{-4})$ \\
\hline

% --- 500 MeV ---
500 MeV & $30^\circ$ & 0.5381 & 1.0557 & 2.1489 & 0.02814 & 0.5739 & 0.0326 & 0.0042 & 0.1631 \\
 & &  &  &  &  & 5.9547 & 0.1382 & 0.0257 & 0.1659 \\
\cline{2-10}
 & $60^\circ$ & 2.0081 & 1.3415 & 3.0780 & 1.5006 & 2.1417 & 0.4806 & 0.1201 & 0.4645 \\
 & &  &  &  &  & 22.223 & 0.6148 & 0.1509 & 0.6146 \\
\cline{2-10}
 & $90^\circ$ & 4.0161 & -1.3477 & -13.819 & -0.6638 & 4.2836 & 1.2899 & 0.7251 & 1.2471 \\
 & &  &  &  &  & 44.444 & 1.1551 & 0.5869 & 1.1807 \\
\cline{2-10}
 & $120^\circ$ & 6.0239 & -3.4157 & -50.128 & -2.9645 & 6.4255 & 1.8565 & 1.7779 & 1.8471 \\
 & &  &  &  &  & 66.665 & 1.5149 & 1.2765 & 1.5506 \\
\hline
% --- 1 GeV ---
1 GeV & $30^\circ$ & 2.1523 & 1.5703 & 3.2048 & 2.0647 & 2.2955 & 0.2936 & 0.0659 & 0.2682 \\
 & &  &  &  &  & 23.818 & 0.4506 & 0.0980 & 0.4747 \\
\cline{2-10}
 & $60^\circ$ & 8.0316 & -5.6632 & -56.974 & -5.2171 & 8.5674 & 1.8001 & 1.1305 & 1.8103 \\
 & &  &  &  &  & 88.884 & 1.2337 & 0.5607 & 1.2885 \\
\cline{2-10}
 & $90^\circ$ & 16.061 & -11.039 & -229.03 & -10.771 & 17.136 & 3.0252 & 4.1966 & 3.1963 \\
 & &  &  &  &  & 177.75 & 1.9210 & 1.9054 & 2.1188 \\
\cline{2-10}
 & $120^\circ$ & 24.089 & -15.031 & -360.54 & -15.549 & 25.706 & 4.0926 & 6.6195 & 4.3750 \\
 & &  &  &  &  & 266.60 & 2.5889 & 3.0117 & 2.8194 \\
\hline
% --- 10 GeV ---
10 GeV & $30^\circ$ & 214.52 & 63.708 & 3870.5 & 49.826 & 229.97 & 1.2572 & 5.9722 & 1.5672 \\
 & &  &  &  &  & 2375.6 & 7.6288 & 44.700 & 6.5506 \\
\cline{2-10}
 & $60^\circ$ & 793.37 & 310.38 & 15798 & 287.57 & 862.43 & 4.0864 & 19.706 & 4.5276 \\
 & &  &  &  &  & 8802.9 & 35.137 & 178.00 & 33.297 \\
\cline{2-10}
 & $90^\circ$ & 1567.4 & 630.75 & 31081 & 589.61 & 1735.4 & 7.9737 & 39.152 & 8.5983 \\
 & &  &  &  &  & 17436 & 71.099 & 351.18 & 67.610 \\
\cline{2-10}
 & $120^\circ$ & 2322.7 & 902.92 & 43860 & 810.80 & 2617.3 & 12.059 & 58.813 & 13.041 \\
 & &  &  &  &  & 25905 & 102.46 & 499.99 & 94.227 \\
\hline\hline
\end{tabular}
\end{table}

When the incident electron energy reaches tens of GeV or more, curve (4) in Figure \ref{fig2} shows that the asymmetry increases by about one hundred times, while curves (5)-(7) show increases of roughly three to four orders of magnitude compared with the asymmetry at 1 GeV. This indicates that, at this energy scale, the parity-violating contribution of the electroweak interaction increases more rapidly than its parity-conserving contribution. At 10 GeV and scattering angles of $30^\circ$ and $60^\circ$, the calculated asymmetries are $2.1452 \times 10^{-3}$ and $7.9337 \times 10^{-3}$, respectively, and become even larger at angles greater than $90^\circ$, corresponding to backward scattering processes. Nevertheless, at the energy scale under consideration, scattering processes occur predominantly in the 
forward direction, corresponding to small scattering angles, because the cross section decreases rapidly with increasing scattering angle. Therefore, Table \ref{tab2} below lists several representative values of the calculated asymmetry at small scattering angles for incident electron energies of 50 GeV and above. Tables \ref{tab1} and \ref{tab2} show that when the incident electron energy does not exceed 10 GeV, the asymmetries with and without $\sigma_Z$ are nearly identical, with relative differences below $1\%$. However, at energies of tens of GeV or more, the difference between the two cases becomes noticeable, reaching about $2\%$ for $^6$Li and $13\%$ for $^7$Be at 500 GeV and $15^\circ$, and the pure weak interaction term must be taken into account. In Table \ref{tab2}, the result including $\sigma_Z$ is given in the upper row, while that without $\sigma_Z$ is given in the lower row. For example, for $^6$Li at $5^\circ$ and 500 GeV, the respective values are 0.1231 and 0.1227. The contribution of $\sigma_Z$ can either reduce or increase the asymmetry compared with the case in which it is neglected, particularly at larger scattering angles of $10^\circ$ or $15^\circ$, as shown in Table \ref{tab2}. This behavior can be explained by the fact that the 
additional parity-preserving part of the weak interaction, $\lambda^2 (g_V^2 + g_A^2)(\beta_V^{(0)})^2$, 
increases either more rapidly or more slowly than its additional parity-violating part, $2\lambda^2 g_A g_V(\beta_V^{(0)})^2$, depending on the specific electron energies and scattering angles.

\begin{table}[htbp]
\centering
\caption{Asymmetries with and without the pure weak interaction term $\sigma_Z$, together with scattering cross section ratios with and without electron polarization for $^{6}$Li, $^{7}$Li and $^{7}$Be, calculated at incident electron energies of 50 GeV, 100 GeV and 500 GeV. The asymmetries obtained with and without $\sigma_Z$ are given in the upper and lower rows, respectively. The ratio of the weak interaction contribution to the electromagnetic contribution for unpolarized electrons $R^0$ is given in the upper row, whereas that for polarized electrons $R$ is given in the lower row. The asterisk has the same meaning as in Table \ref{tab1}.} 
\label{tab2}
\footnotesize                     
\setlength{\tabcolsep}{5.2pt}     % Điều chỉnh khoảng cách đệm cột tối ưu
\renewcommand{\arraystretch}{1.3} 
\begin{tabular}{cccccccccc}
\hline\hline
\raisebox{-3 ex}{\large$\varepsilon$}
 & \raisebox{-3 ex}{\large$\theta$} & \multicolumn{4}{c}{\raisebox{-1 ex}\large{$A_{RL}$ with and without $\sigma_Z$}} & \multicolumn{4}{c}{\raisebox{-1 ex}\large{$R^0$ \& $R$}} \\
\cline{3-6} \cline{7-10}
 & & $^{6}\text{Li}$ & $^{7}\text{Li}$ & $^{7}\text{Be}$ & $^{7}\text{Li}^*$ & $^{6}\text{Li}$ & $^{7}\text{Li}$ & $^{7}\text{Be}$ & $^{7}\text{Li}^*$ \\
 & & $(\times 10^{-4})$ & $(\times 10^{-4})$ & $(\times 10^{-4})$ & $(\times 10^{-4})$ & $(\times 10^{-4})$ & $(\times 10^{-4})$ & $(\times 10^{-4})$ & $(\times 10^{-4})$ \\
\hline

% --- 50 GeV ---
50 GeV & $3^\circ$ & 5.4995 & -0.4039 & 0.8820 & -1.1163 & 0.5873 & 0.0613 & 0.5349 & 0.0409 \\
 & & 5.4993 & -0.4045 & 0.8770 & -1.1178 & 6.0871 & -0.3426 & 1.4170 & -1.0755 \\
\cline{2-10}
 & $5^\circ$ & 15.247 & 3.8078 & 26.035 & 2.6212 & 1.6321 & 0.5212 & 3.1988 & 0.4868 \\
 & & 15.246 & 3.8058 & 26.019 & 2.6164 & 16.882 & 4.3292 & 29.242 & 3.1081 \\
\cline{2-10}
 & $10^\circ$ & 60.444 & 23.700 & 123.52 & 22.261 & 6.5410 & 2.6856 & 14.064 & 2.6867 \\
 & & 60.425 & 23.690 & 123.40 & 22.238 & 67.025 & 26.392 & 137.76 & 24.954 \\
\cline{2-10}
 & $15^\circ$ & 134.00 & 56.116 & 279.41 & 54.631 & 14.757 & 6.2533 & 32.539 & 6.3292 \\
 & & 133.91 & 56.084 & 278.97 & 54.570 & 148.96 & 62.405 & 312.85 & 60.994 \\
\hline
% --- 100 GeV ---
100 GeV & $3^\circ$ & 21.942 & 6.7484 & 41.004 & 5.4625 & 2.3526 & 0.7871 & 4.6587 & 0.7127 \\
 & & 21.939 & 6.7455 & 40.979 & 5.4551 & 24.300 & 7.5361 & 45.682 & 6.1756 \\
\cline{2-10}
 & $5^\circ$ & 60.558 & 23.764 & 123.85 & 22.335 & 6.5535 & 2.6385 & 13.951 & 2.5942 \\
 & & 60.539 & 23.753 & 123.74 & 22.312 & 67.152 & 26.408 & 137.98 & 24.935 \\
\cline{2-10}
 & $10^\circ$ & 235.13 & 100.79 & 493.45 & 99.351 & 26.514 & 11.202 & 59.847 & 11.338 \\
 & & 234.87 & 100.71 & 492.34 & 99.222 & 262.27 & 112.10 & 556.25 & 110.80 \\
\cline{2-10}
 & $15^\circ$ & 504.26 & 219.77 & 1059.4 & 218.41 & 60.432 & 25.027 & 144.41 & 25.430 \\
 & & 503.23 & 219.49 & 1056.2 & 218.02 & 567.74 & 245.35 & 1219.1 & 244.39 \\
\hline
% --- 500 GeV ---
500 GeV & $3^\circ$ & 506.81 & 220.95 & 1065.0 & 219.63 & 60.772 & 25.126 & 145.22 & 25.499 \\
 & & 505.77 & 220.66 & 1061.8 & 219.25 & 570.67 & 246.63 & 1225.7 & 245.69 \\
\cline{2-10}
 & $5^\circ$ & 1230.8 & 543.34 & 2553.1 & 542.27 & 171.76 & 66.299 & 459.23 & 67.288 \\
 & & 1227.5 & 542.08 & 2560.8 & 540.83 & 1423.7 & 613.24 & 3129.5 & 613.21 \\
\cline{2-10}
 & $10^\circ$ & 3060.2 & 1385.4 & 5892.7 & 1384.8 & 597.17 & 200.34 & 1879.9 & 202.10 \\
 & & 3083.8 & 1381.8 & 6301.9 & 1381.0 & 3840.1 & 1613.5 & 8880.3 & 1614.8 \\
\cline{2-10}
 & $15^\circ$ & 4182.7 & 1936.3 & 7511.3 & 1935.8 & 988.12 & 310.25 & 3306.6 & 311.83 \\
 & & 4283.5 & 1934.6 & 8635.6 & 1934.1 & 5584.1 & 2306.6 & 13302 & 2308.0 \\
\hline\hline
\end{tabular}
\end{table}

We now analyze the ratios $R^0$ and $R$ to further clarify the role of the weak interaction in scattering processes under consideration for unpolarized and polarized electrons. For the $^{6}$Li nucleus within the Weinberg--Salam model, these ratios can also be reduced to simplified forms that are independent of the nuclear 
form factors, analogous to the asymmetry in Eq. \eqref{eq44}, after carrying out the necessary calculations. However, it is not necessary to present their explicit expressions here, since these quantities can generally be evaluated straightforwardly for light nuclei using computer programs that implement Eqs. \eqref{eq23} and \eqref{eq25}, provided that the nuclear form factors are available.
\begin{figure}[htbp]
    \centering
        % --- CỘT 1 (Bên trái) ---
    \begin{minipage}{0.48\textwidth}
        \centering
        \includegraphics[width=\textwidth]{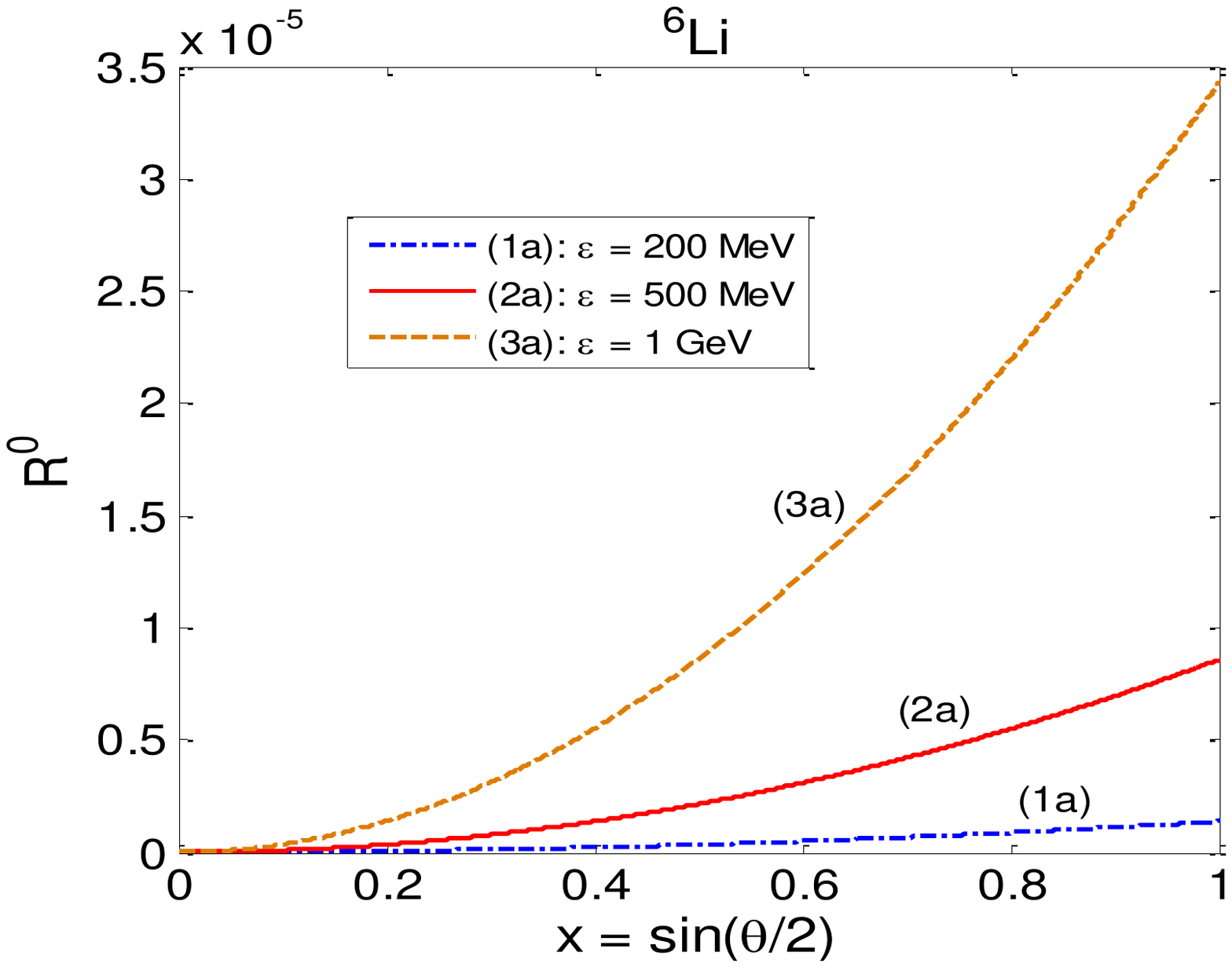} % Thay 'ten_hinh_1.png' bằng file của bạn
        \caption{The contribution of the weak interaction without electron polarization in elastic electron scattering from $^6$Li at incident electron energies of 200 MeV, 500 MeV and 1 GeV.}
        \label{fig3}
    \end{minipage}
    \hfill % Lệnh này giúp đẩy 2 cột ra xa nhau và căn đều sang 2 bên lề
    % --- CỘT 2 (Bên phải) ---
    \begin{minipage}{0.48\textwidth}
        \centering
        \includegraphics[width=\textwidth]{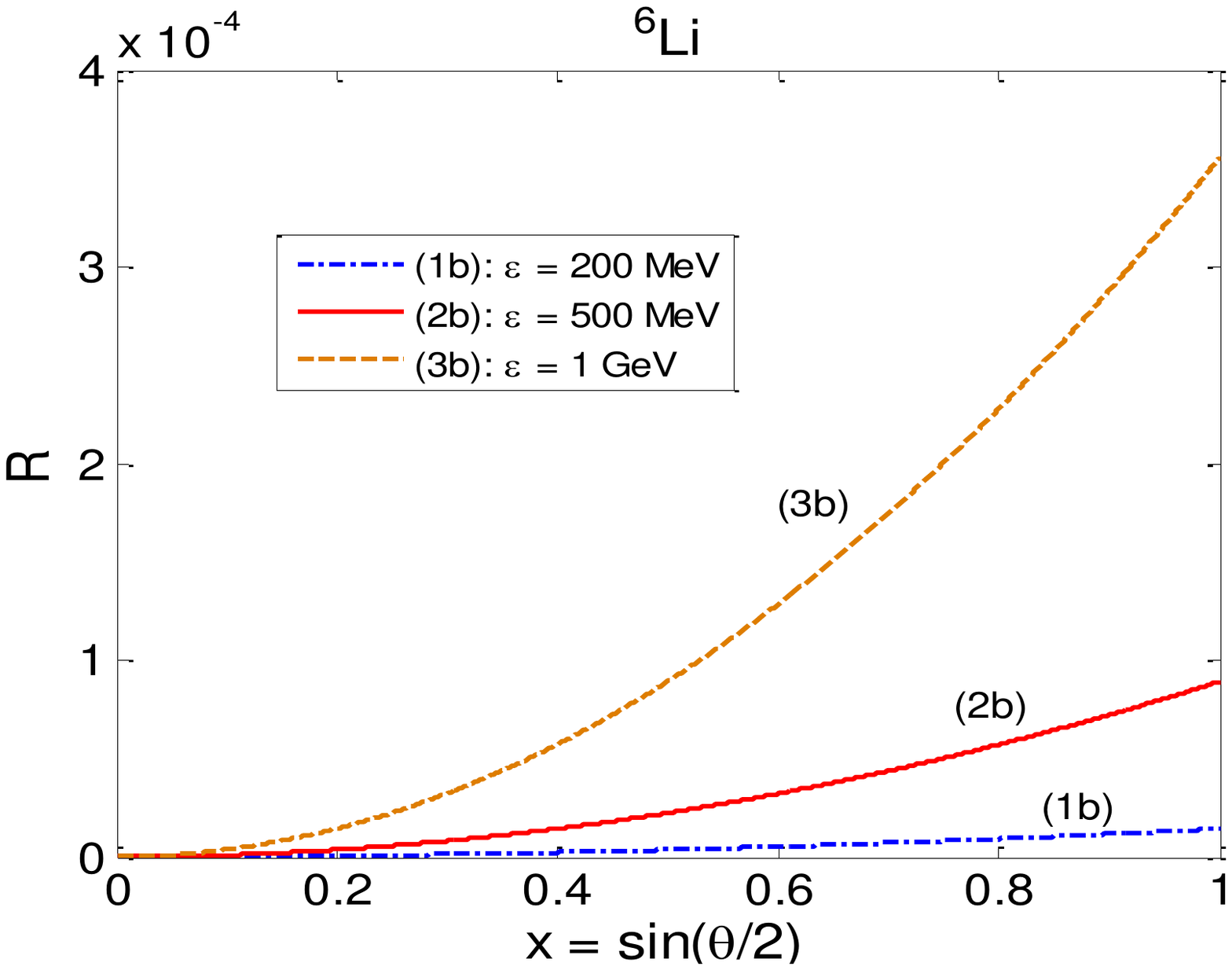} % Thay 'ten_hinh_2.png' bằng file của bạn
        \caption{The contribution of the weak interaction with electron polarization in elastic electron scattering from $^6$Li at incident electron energies of 200 MeV, 500 MeV and 1 GeV.}
        \label{fig4}
    \end{minipage}
\end{figure}

\begin{figure}[htbp]
    \centering
        % --- CỘT 1 (Bên trái) ---
    \begin{minipage}{0.48\textwidth}
        \centering
        \includegraphics[width=\textwidth]{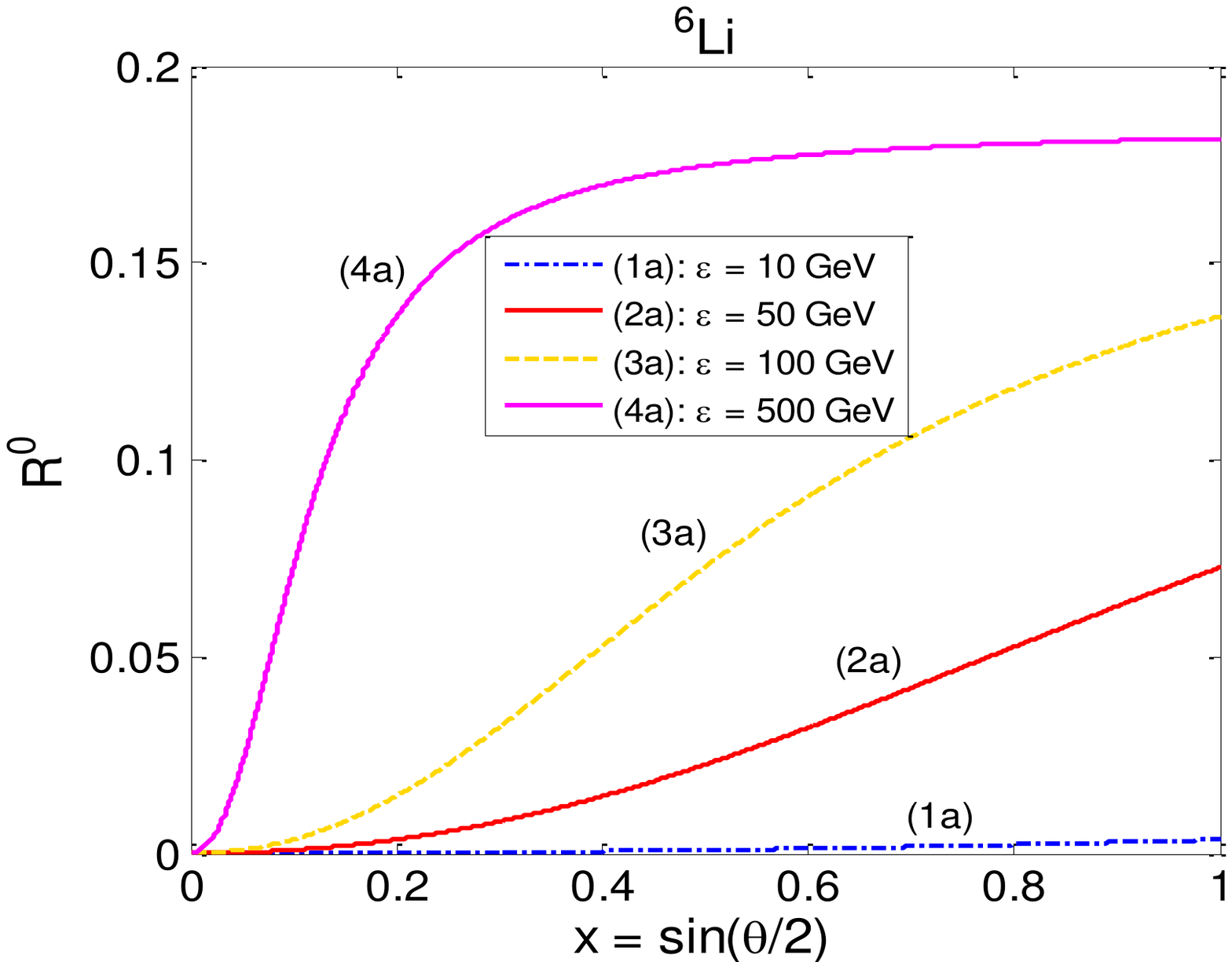} % Thay 'ten_hinh_1.png' bằng file của bạn
        \caption{The contribution of the weak interaction without electron polarization in elastic electron scattering from $^6$Li at incident electron energies of 10 GeV, 50 GeV, 100 GeV and 500 GeV.}
        \label{fig5}
    \end{minipage}
    \hfill % Lệnh này giúp đẩy 2 cột ra xa nhau và căn đều sang 2 bên lề
    % --- CỘT 2 (Bên phải) ---
    \begin{minipage}{0.48\textwidth}
        \centering
        \includegraphics[width=\textwidth]{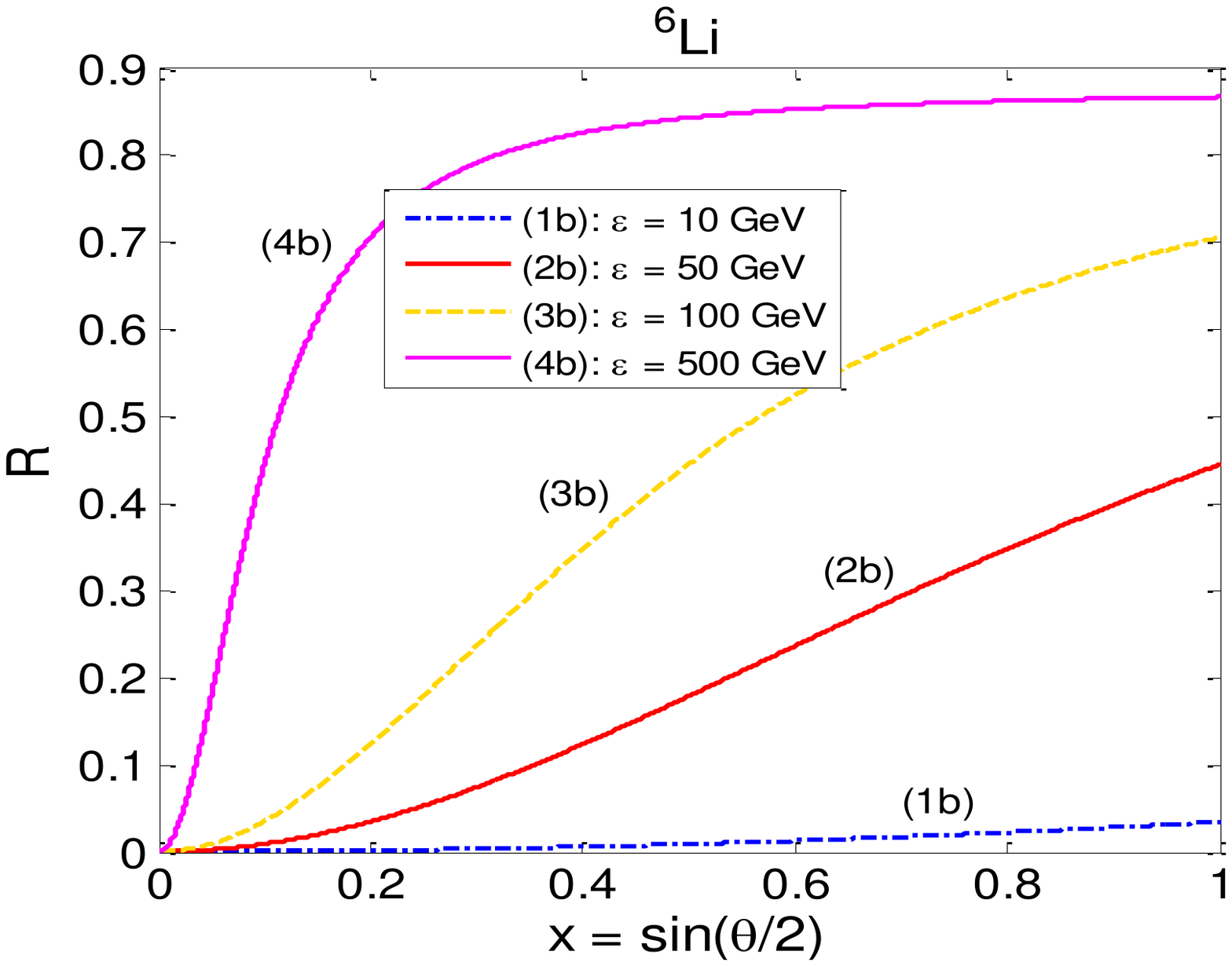} % Thay 'ten_hinh_2.png' bằng file của bạn
        \caption{The contribution of the weak interaction with electron polarization in elastic electron scattering from $^6$Li at incident electron energies of 10 GeV, 50 GeV, 100 GeV and 500 GeV.}
        \label{fig6}
    \end{minipage}
\end{figure}
In the case of unpolarized electron scattering, curves (1a)-(3a) in Figure \ref{fig3}, corresponding to incident electron energies of 200 MeV, 500 MeV and 1 GeV, respectively, show that the largest contribution of the weak interaction terms is only about $10^{-6}$ to $10^{-5}$ relative to the pure electromagnetic interaction term. At these energies, Figure \ref{fig4} shows that the corresponding contribution in polarized electron scattering is about ten times larger than that in unpolarized electron scattering, with the largest values being of the order of $10^{-5}$ to $10^{-4}$, as shown by curves (1b)-(3b). Although the effect of the weak interaction can be detected experimentally through the asymmetry, curves (1a) and (1b) in Figures \ref{fig5} and \ref{fig6} indicate that its contribution to the scattering cross section is negligible when the incident electron energy does not exceed 10 GeV. However, curves (2a)-(4a) in Figure \ref{fig5} show that at energies of several tens of GeV or higher, the weak interaction has a significant impact on the unpolarized electron scattering, as the ratio $R^0$ 
reaches values of up to about $18\%$. Therefore, when calculating the relevant quantities at this energy scale, the contribution of the weak interaction should be fully taken into account even for unpolarized electrons. Furthermore, the data from Tables \ref{tab1} and \ref{tab2}, together with curves (2b)-(4b) in Figure \ref{fig6}, confirm that in unpolarized electron scattering, the contribution of the weak interaction is generally almost an order of magnitude smaller than that in polarized electron scattering. The ratios under consideration also increase with the scattering angle, exhibiting behavior very similar to that of the asymmetry.

\subsection{Elastic scattering on $^7$Li and $^7$Be}

We now investigate the asymmetries and the scattering cross section ratios for elastic scattering from $^{7}$Li and $^{7}$Be nuclei, following the same procedure as for $^{6}\text{Li}$. First, we calculate the nuclear form factors corresponding to the ground state and three valence nucleons. In addition 
to the multipoles given in Eqs. \eqref{eq42a}-\eqref{eq42e}, the scattering processes under consideration also involve multipoles of order $L = 3$ according to the selection rule, with the corresponding expressions given as follows
\begin{align}
\hat F_{3m}^M(q) &= \frac{q}{2\sqrt{21} m_N} \sum_a \Big\{ X_a^F [ \sqrt{3} j_2(qr_a) \mathbf{Y}_{3m}^2(\underline{\mathbf{r}}_a) + 2j_4(qr_a) \mathbf{Y}_{3m}^4(\underline{\mathbf{r}}_a) ] \cdot \mathbf{l}_a \nonumber \\
    &\hspace{3cm} + Y_a^F [ 2\sqrt{3} j_2(qr_a) \mathbf{Y}_{3m}^2(\underline{\mathbf{r}}_a) - 3j_4(qr_a)\mathbf{Y}_{3m}^4(\underline{\mathbf{r}}_a) ] \cdot \boldsymbol{\sigma}_a \Big\}, \tag{3.4a}\label{eq45a} \\
\hat A_{3m}^C(q) &= \frac{1}{m_N} \sum_a Y_a^A j_3(qr_a) Y_{3m}(\underline{\mathbf{r}}_a) \boldsymbol{\nabla}_a \cdot \boldsymbol{\sigma}_a, \tag{3.4b}\label{eq45b} \\
\hat A_{3m}^E(q) &= - \frac{1}{\sqrt{7}} \sum_a Y_a^A \big[ 2j_2(qr_a) \mathbf{Y}_{3m}^2(\underline{\mathbf{r}}_a) - \sqrt{3} j_4(qr_a) \mathbf{Y}_{3m}^4(\underline{\mathbf{r}}_a)\big] \cdot \boldsymbol{\sigma}_a. \tag{3.4c} \label{eq45c}
\end{align}

We use Eqs. \eqref{eq40a}-\eqref{eq40d} to calculate the matrix elements for the three valence nucleons, with 
the initial and final state quantum numbers given by $n_i = n_f = 1$, $L_i = L_f = 1$, $l_i = l_f = 1$, $S_i = S_f = \frac{1}{2}$, $J_i = J_f = \frac{3}{2}$, $T_i = T_f = \frac{1}{2}$ and $M_{T_i} = M_{T_f} = \mp \frac{1}{2}$, where the minus and plus signs in $M_T$ correspond to $^{7}$Li and $^{7}$Be, respectively. The parent states are denoted by $^{2T+1,2S+1}L_P$ and include $^{13}{S}, ^{31}{S}, ^{13}{D}$ and $^{31}{D}$ two-nucleon states. Since the nucleon-knockout channel is not considered here, all possible parent states listed above are taken into account. Therefore, the one-particle fractional parentage coefficients are given by 
$\langle p^3 \, ^{22}{P} \{ | \, p^2 \, ^{13}{S} \rangle = \sqrt{5/18}$, 
$\langle p^3 \, ^{22}{P} \{ | \, p^2 \, ^{31}{S} \rangle = -\sqrt{5/18}$, 
$\langle p^3 \, ^{22}{P} \{ | \, p^2 \, ^{13}{D} \rangle = \sqrt{2/9}$, and 
$\langle p^3 \, ^{22}{P} \{ | \, p^2 \, ^{31}{D} \rangle = -\sqrt{2/9}$, respectively \cite{23,27}. The products of the two fractional parentage coefficients are equal 
to the squares of the individual coefficients because the initial and final states belong to the same doublet $^{22}{P}$. The calculations for the two nuclei follow the same procedure, although they are considerably more lengthy and complex than those for $^6$Li. Because the two nuclei differ only in their isospin projection 
components, their form factor expressions are identical and can therefore be written in a common form as follows \cite{25,26}
\begin{align}
F_0^C(q) &= \frac{1}{\sqrt{\pi}} \tilde{X}^F J_0, \tag{3.5a}\label{eq46a} \\
F_2^C(q) &= \frac{3}{5\sqrt{\pi}} \tilde{X}^F J_2, \tag{3.5b} \label{eq46b} \\
F_1^M(q) &= - \frac{\sqrt{5} q}{9\sqrt{2\pi} m_N} \big[ \tilde{X}^F (J_0 + J_2) + 3\tilde{Y}^F ( J_0 - \frac{3}{25} J_2)\big], \tag{3.5c}\label{eq46c} \\
F_3^M(q) &= - \frac{3\sqrt{3} q}{5\sqrt{5\pi} m_N} \tilde{Y}^F J_2, \tag{3.5d}\label{eq46d} \\
A_1^C(q) &= \frac{\sqrt{5} q}{3\sqrt{\pi} m_N} \tilde{Y}^A ( J_0 + \frac{6}{25} J_2), \tag{3.5e}\label{eq46e} \\
A_3^C(q) &= \frac{9q}{5\sqrt{5\pi} m_N} \tilde{Y}^A J_2, \tag{3.5f}\label{eq46f} \\
A_1^E(q) &= \frac{\sqrt{10}}{3\sqrt{\pi}} \tilde{Y}^A ( J_0 - \frac{3}{25} J_2 ), \tag{3.5g}\label{eq46g} \\
A_3^E(q) &= \frac{6\sqrt{3}}{5\sqrt{5\pi}} \tilde{Y}^A J_2. \tag{3.5h}\label{eq46h}
\end{align}

In Eqs. \eqref{eq46a}-\eqref{eq46h}, $J_0 \equiv J_0(q)$ denotes the radial integral introduced in the previous 
case, while $J_2 \equiv \langle 1p | j_2(qr) | 1p \rangle = \frac{2z}{3}e^{-z}$ is 
another radial matrix element that is also calculated in a manner similar to $J_0$. 
In addition, the notations $\tilde{X}^F = 3G_E^s \mp G_E^v$, $\tilde{Y}^F = G_M^s \pm G_M^v$, 
$\tilde{Y}^A = \beta_A^{(0)} G_A^s \pm \beta_A^{(1)} G_A^v$, with the upper and lower signs 
corresponding to $^{7}$Li and $^{7}$Be, respectively, are used. It should also be noted that the vector form factors are obtained from the electromagnetic form 
factors in Eqs. \eqref{eq46a}-\eqref{eq46d} by replacing $\tilde{X}^F \to \tilde{X}^V = 3\beta_V^{(0)} G_E^s \mp \beta_V^{(1)} G_E^v$ 
and $\tilde{Y}^F \to \tilde{Y}^V = \beta_V^{(0)} G_M^s \pm \beta_V^{(1)} G_M^v$. In general, 
the form factors contain both the isoscalar and isovector components, and the axial 
form factors are nonzero in all models of the unified electroweak interaction. Consequently, 
the asymmetries and the scattering cross section ratios still depend on the nuclear 
structure and are calculated using the general formulas in Eqs. \eqref{eq22}, \eqref{eq23} and \eqref{eq25}, 
since they are almost impossible to reduce to simpler forms, as was done for $^6$Li. Numerical calculations are now also performed within the Weinberg--Salam model. The harmonic oscillator parameter chosen for these two nuclei is $\beta = 1.3055$ \text{fm}$^{-2}$, for the same reasons as those stated in Ref. \cite{25}.
\begin{figure}[htbp]
    \centering
        % --- CỘT 1 (Bên trái) ---
    \begin{minipage}{0.48\textwidth}
        \centering
        \includegraphics[width=\textwidth]{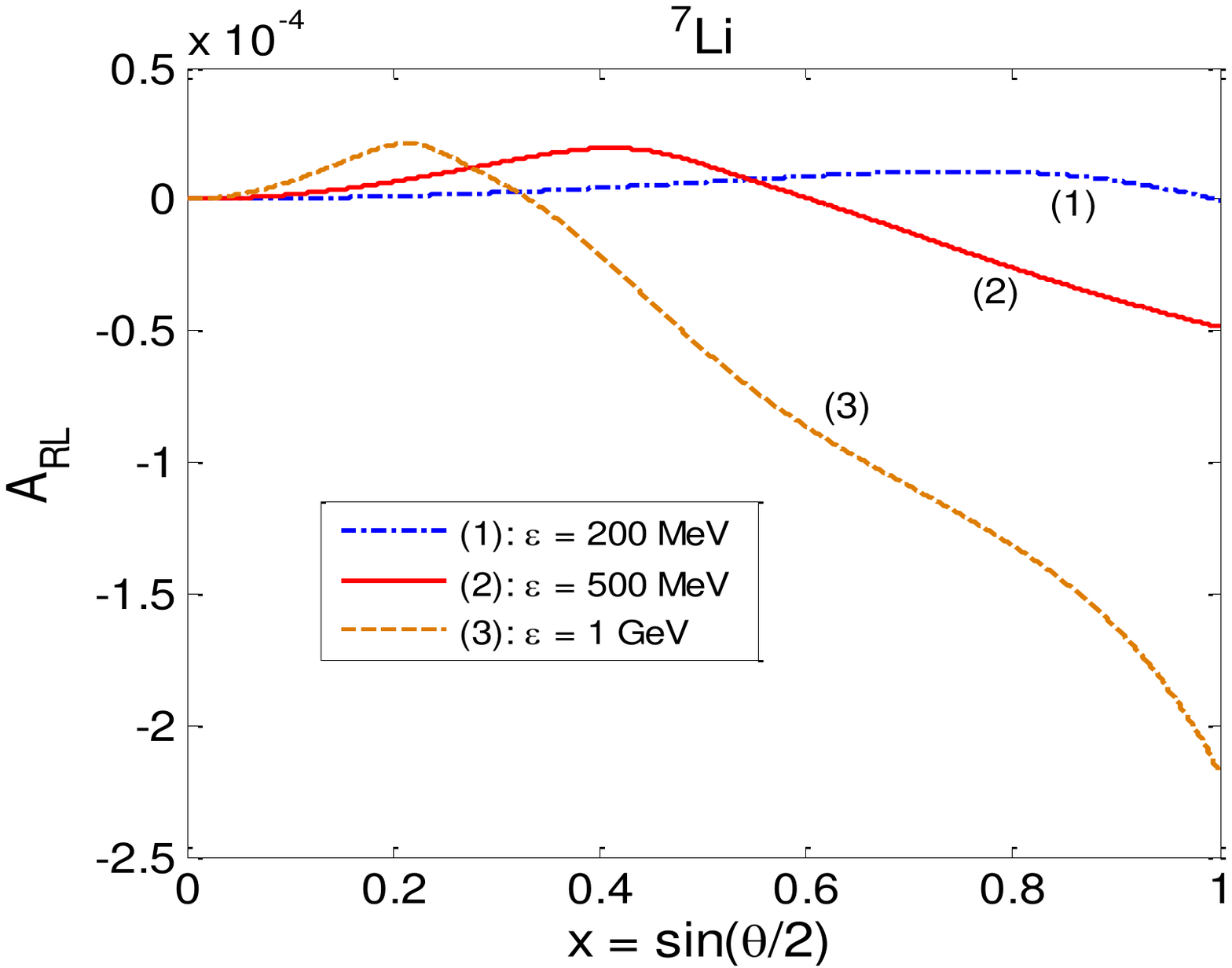} % Thay 'ten_hinh_1.png' bằng file của bạn
        \caption{The asymmetry in elastic electron scattering from $^7$Li at incident electron energies of 200 MeV, 500 MeV and 1 GeV.}
        \label{fig7}
    \end{minipage}
    \hfill % Lệnh này giúp đẩy 2 cột ra xa nhau và căn đều sang 2 bên lề
    % --- CỘT 2 (Bên phải) ---
    \begin{minipage}{0.48\textwidth}
        \centering
        \includegraphics[width=\textwidth]{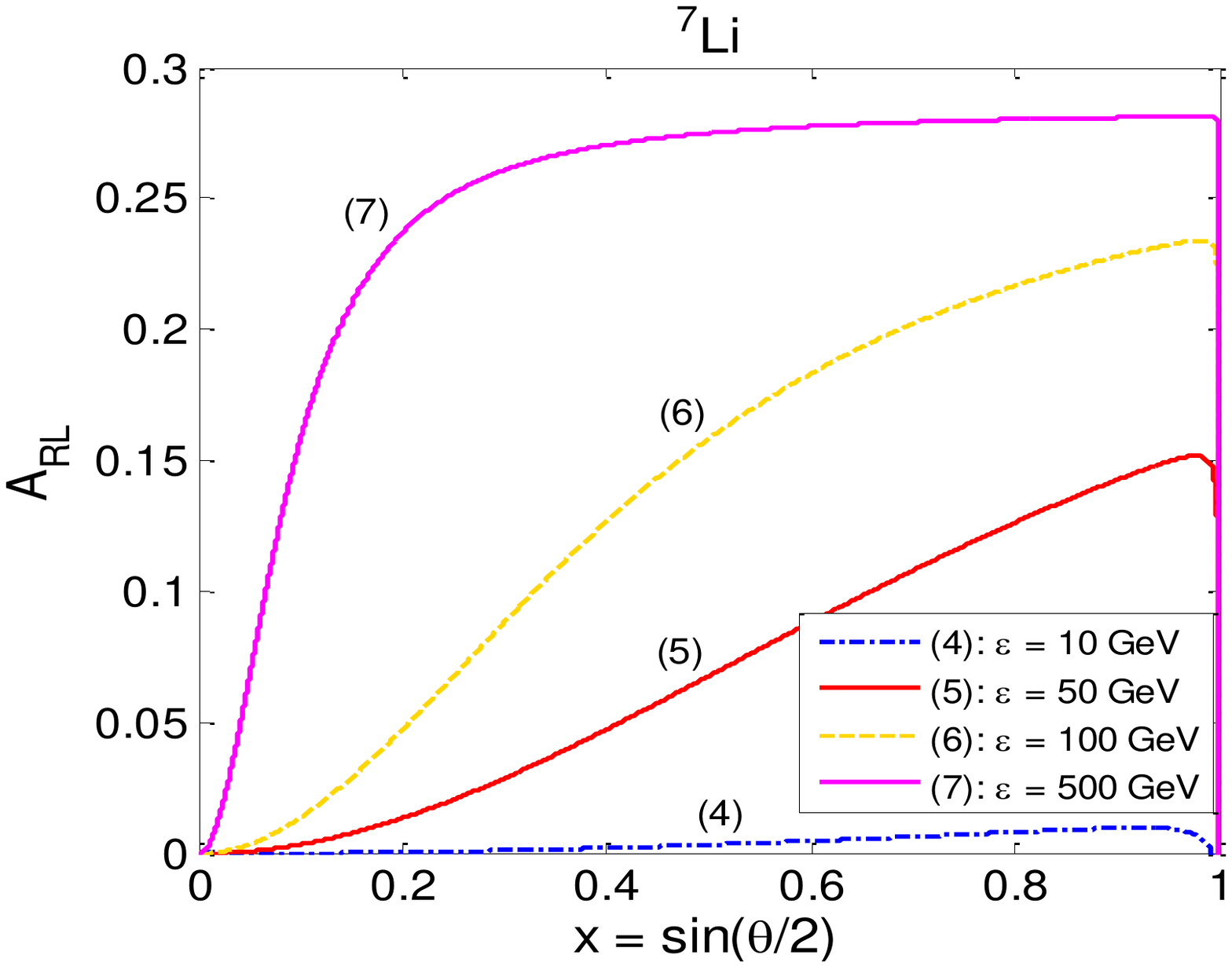} % Thay 'ten_hinh_2.png' bằng file của bạn
        \caption{The asymmetry in elastic electron scattering from $^7$Li at incident electron energies of 10 GeV, 50 GeV, 100 GeV and 500 GeV.}
        \label{fig8}
    \end{minipage}
\end{figure}

Figures \ref{fig7} and \ref{fig8} show the asymmetry for electron scattering from $^7$Li at the same incident electron energies as those considered for $^6$Li. In this case, 
$A_{RL}$ depends on the nuclear form factors and is calculated using Eq. \eqref{eq22}. This leads to significant differences in its behavior, although it remains of the same order of magnitude at incident electron energies not exceeding 1 GeV, as shown in Figure \ref{fig7}. Furthermore, curves (2) and (3) show that this quantity can even become negative at large scattering angles, particularly for backward scattering 
processes. However, when the incident electron energy reaches 10 GeV or higher, the relative magnitudes of the parity-violating and parity-conserving contributions 
vary with the energy and scattering angle in a manner very similar to that found for $^6$Li. One notable point is that, at the same incident electron energies and scattering angles, the asymmetry for $^6$Li is always larger than that for $^7$Li, as shown in Table \ref{tab2}. Another difference is the rapid decrease in 
$A_{RL}$ at a scattering angle of $180^\circ$, as shown in Figure \ref{fig8}. This behavior can be attributed to the strong dependence of the asymmetry on the nuclear form factors and their associated kinematic coefficients. Indeed, as pointed out in Refs. \cite{52,53}, the Coulomb component exhibits a sharp minimum at $180^\circ$, while the other components remain almost unchanged. This behavior is also reflected in our calculations. 
Specifically, the kinematic coefficient $u_C$ in Eq. \eqref{eq20a} vanishes at this angle, thereby eliminating the contribution of the form factors $F_L^C$, $V_L^C$ and $A_L^C$ appearing in Eqs. \eqref{eq19a}, \eqref{eq19c} and \eqref{eq19e}. The above-mentioned phenomenon does not occur in the case of $^{6}$Li because the asymmetry and scattering cross section ratios no longer depend on the nuclear form factors.
\begin{figure}[htbp]
    \centering
        % --- CỘT 1 (Bên trái) ---
    \begin{minipage}{0.48\textwidth}
        \centering
        \includegraphics[width=\textwidth]{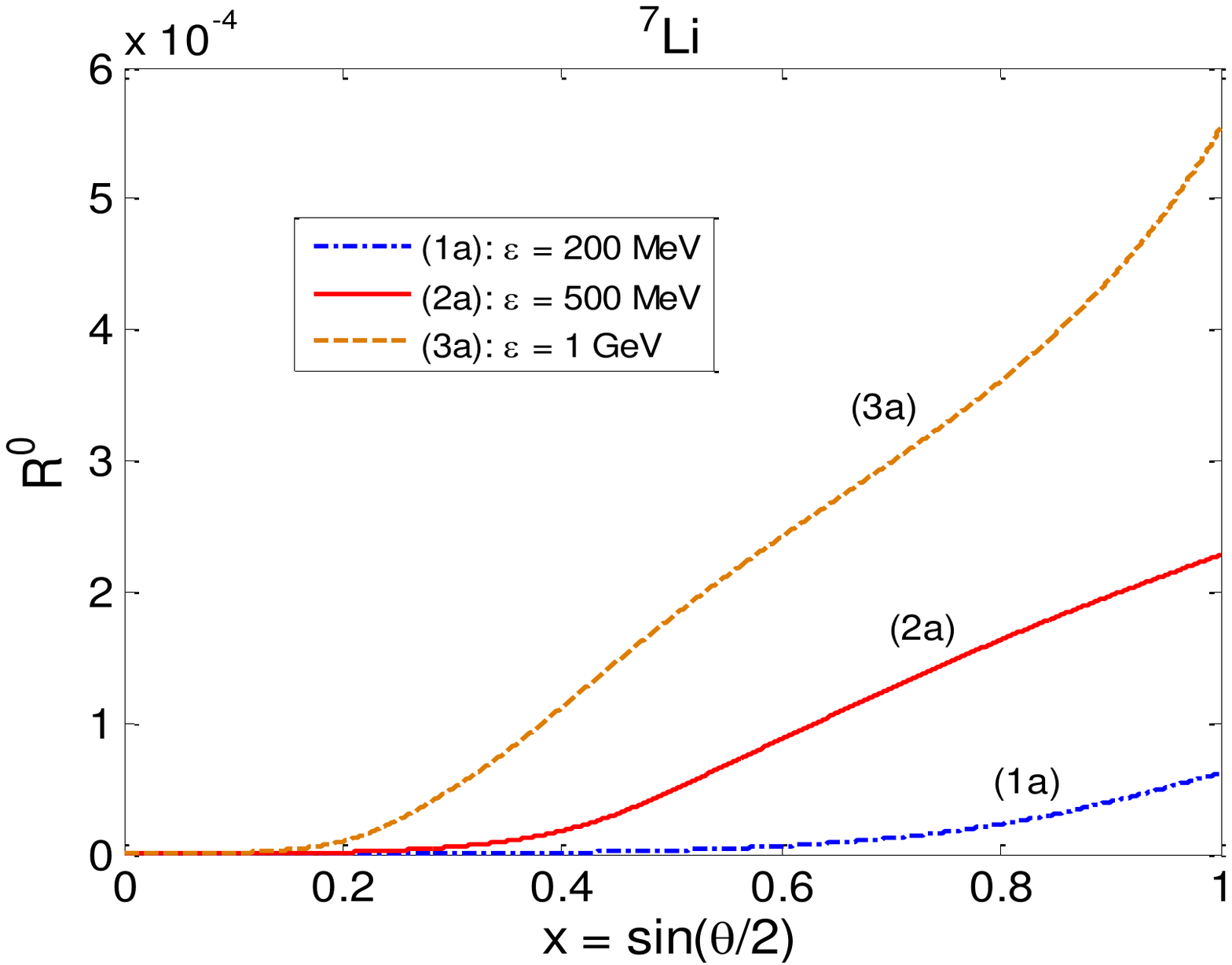} % Thay 'ten_hinh_1.png' bằng file của bạn
        \caption{The contribution of the weak interaction without electron polarization in elastic electron scattering from $^7$Li at incident electron energies of 200 MeV, 500 MeV and 1 GeV.}
        \label{fig9}
    \end{minipage}
    \hfill % Lệnh này giúp đẩy 2 cột ra xa nhau và căn đều sang 2 bên lề
    % --- CỘT 2 (Bên phải) ---
    \begin{minipage}{0.48\textwidth}
        \centering
        \includegraphics[width=\textwidth]{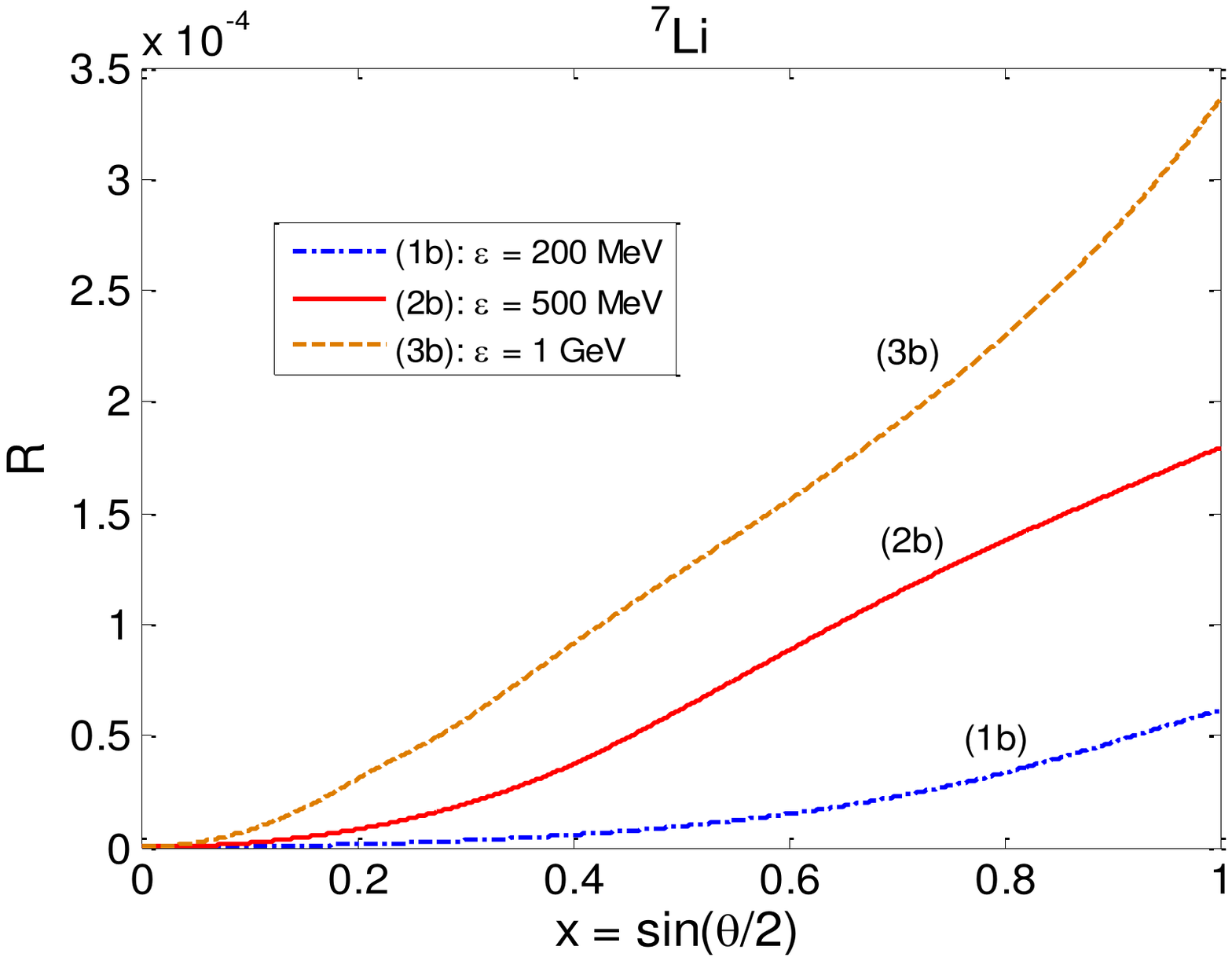} % Thay 'ten_hinh_2.png' bằng file của bạn
        \caption{The contribution of the weak interaction with electron polarization in elastic electron scattering from $^7$Li at incident electron energies of 200 MeV, 500 MeV and 1 GeV.}
        \label{fig10}
    \end{minipage}
\end{figure}

\begin{figure}[htbp]
    \centering
        % --- CỘT 1 (Bên trái) ---
    \begin{minipage}{0.48\textwidth}
        \centering
        \includegraphics[width=\textwidth]{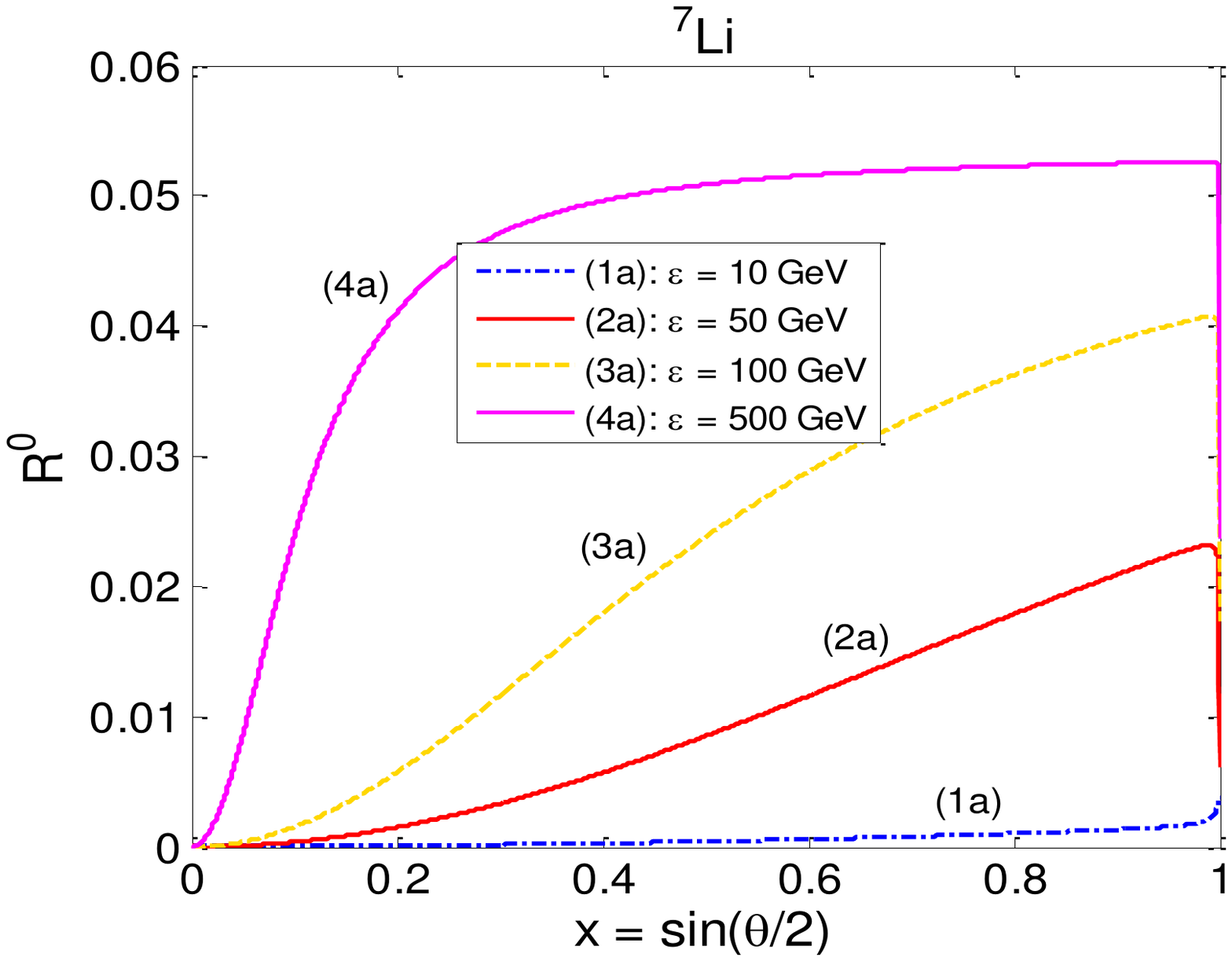} % Thay 'ten_hinh_1.png' bằng file của bạn
        \caption{The contribution of the weak interaction without electron polarization in elastic electron scattering from $^7$Li at incident electron energies of 10 GeV, 50 GeV, 100 GeV and 500 GeV.}
        \label{fig11}
    \end{minipage}
    \hfill % Lệnh này giúp đẩy 2 cột ra xa nhau và căn đều sang 2 bên lề
    % --- CỘT 2 (Bên phải) ---
    \begin{minipage}{0.48\textwidth}
        \centering
        \includegraphics[width=\textwidth]{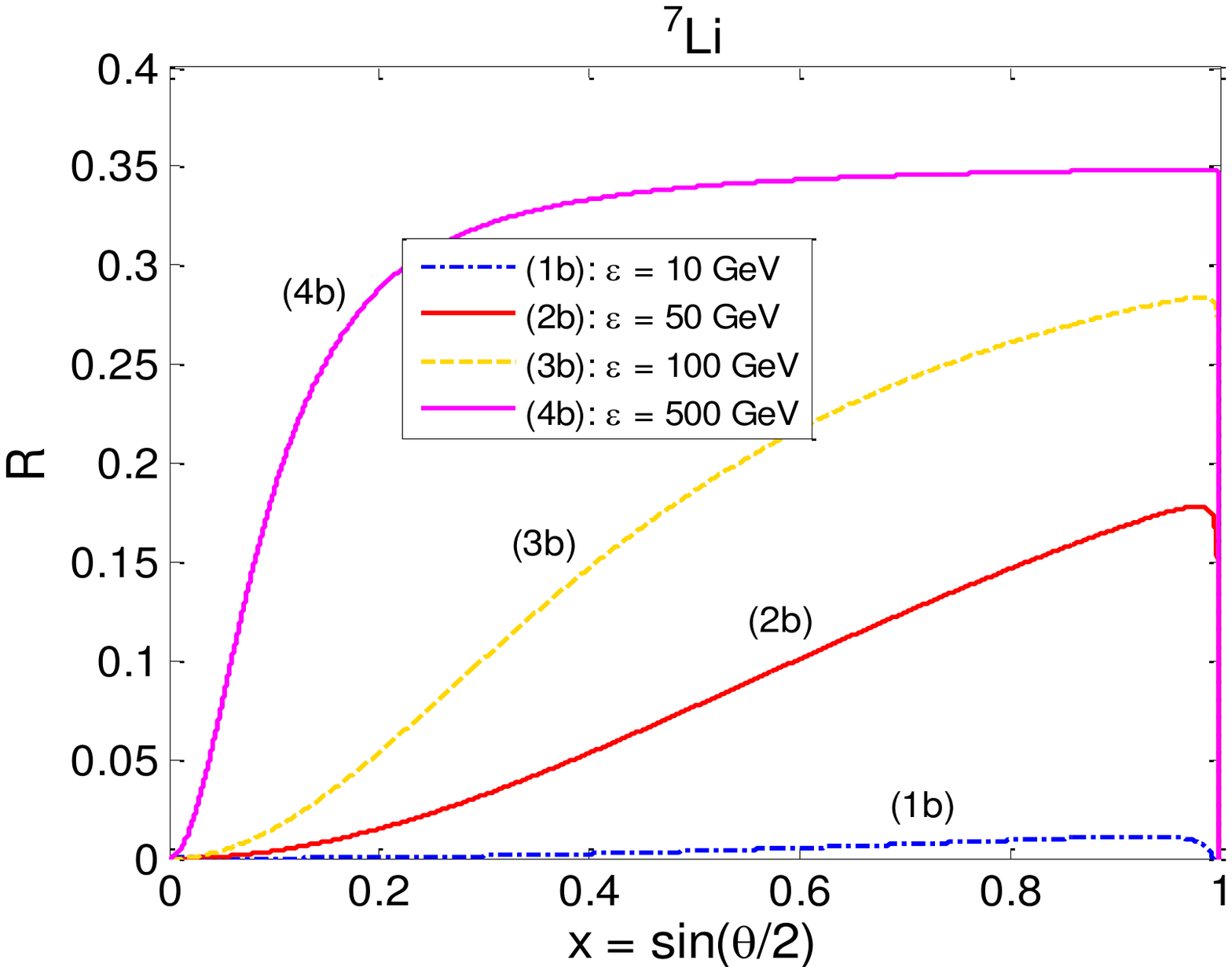} % Thay 'ten_hinh_2.png' bằng file của bạn
        \caption{The contribution of the weak interaction with electron polarization in elastic electron scattering from $^7$Li at incident electron energies of 10 GeV, 50 GeV, 100 GeV and 500 GeV.}
        \label{fig12}
    \end{minipage}
\end{figure}

Similarly, Figures \ref{fig9}-\ref{fig12} show the ratios of the weak interaction contribution to the electromagnetic contribution for electron scattering from $^7$Li at incident energies below and above 1 GeV, considering both unpolarized and polarized electrons. Figures \ref{fig9} and \ref{fig10}, together with the data in Table \ref{tab1}, show that in forward scattering processes, the weak interaction contribution for polarized electron scattering is larger than the corresponding contribution for unpolarized electron scattering, whereas the opposite is observed in backward scattering processes. It should be noted that, unlike in the case of $^6$Li, the scattering cross section ratios in this case also depend strongly on the nuclear form factors, as does the asymmetry. At incident energies below 10 GeV, the scattering cross section is dominated by the 
electromagnetic contribution. While the Coulomb component contributes significantly at small scattering angles, the transverse components dominate at larger angles. These features lead to differences between $R^0$ and $R$ in forward and backward scattering processes. However, at incident energies of 10 GeV or higher, the contribution of the weak interaction becomes significant, making $R$ approximately one order of 
magnitude larger than $R^0$ over most of the angular range. This is clearly illustrated by curves (2a)-(4a) and (2b)-(4b) in Figures \ref{fig11} and \ref{fig12}, respectively, as well as by the data in Table \ref{tab2} at several representative scattering angles. Remarkably, the behavior and magnitude of the curves in Figure \ref{fig11} remain similar to those obtained in Ref. \cite{24}, although a different harmonic oscillator parameter and axial form factors 
with opposite signs are used in the present calculations. It also appears that, at the energy scale considered, the dependence on the nuclear form factors and nuclear structure becomes weaker. As a result, the variations of the scattering cross section ratios and the asymmetry are similar to those observed for $^6$Li.
\begin{figure}[htbp]
    \centering
        % --- CỘT 1 (Bên trái) ---
    \begin{minipage}{0.48\textwidth}
        \centering
        \includegraphics[width=\textwidth]{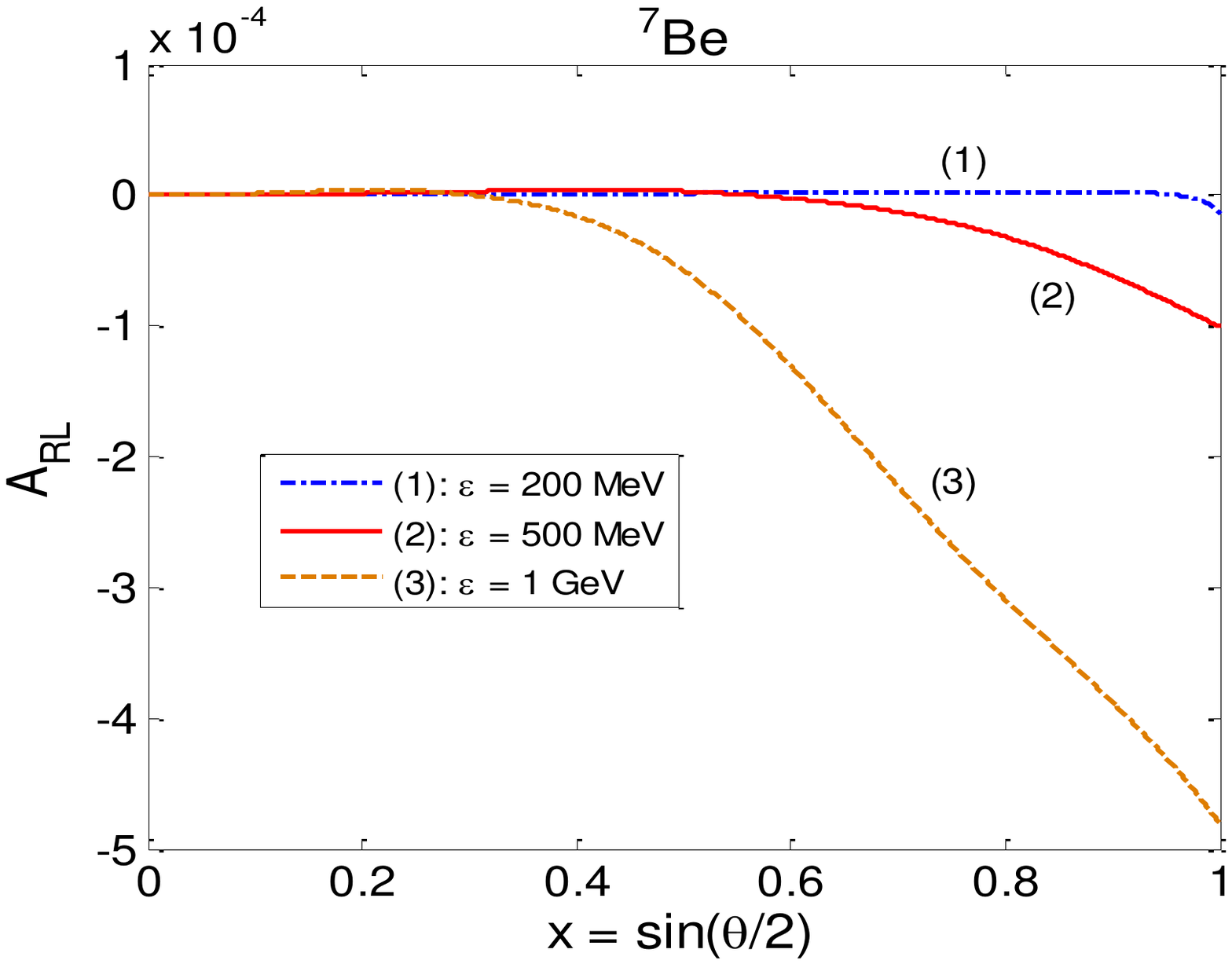} % Thay 'ten_hinh_1.png' bằng file của bạn
        \caption{The asymmetry in elastic electron scattering from $^7$Be at incident electron energies of 200 MeV, 500 MeV and 1 GeV.}
        \label{fig13}
    \end{minipage}
    \hfill % Lệnh này giúp đẩy 2 cột ra xa nhau và căn đều sang 2 bên lề
    % --- CỘT 2 (Bên phải) ---
    \begin{minipage}{0.48\textwidth}
        \centering
        \includegraphics[width=\textwidth]{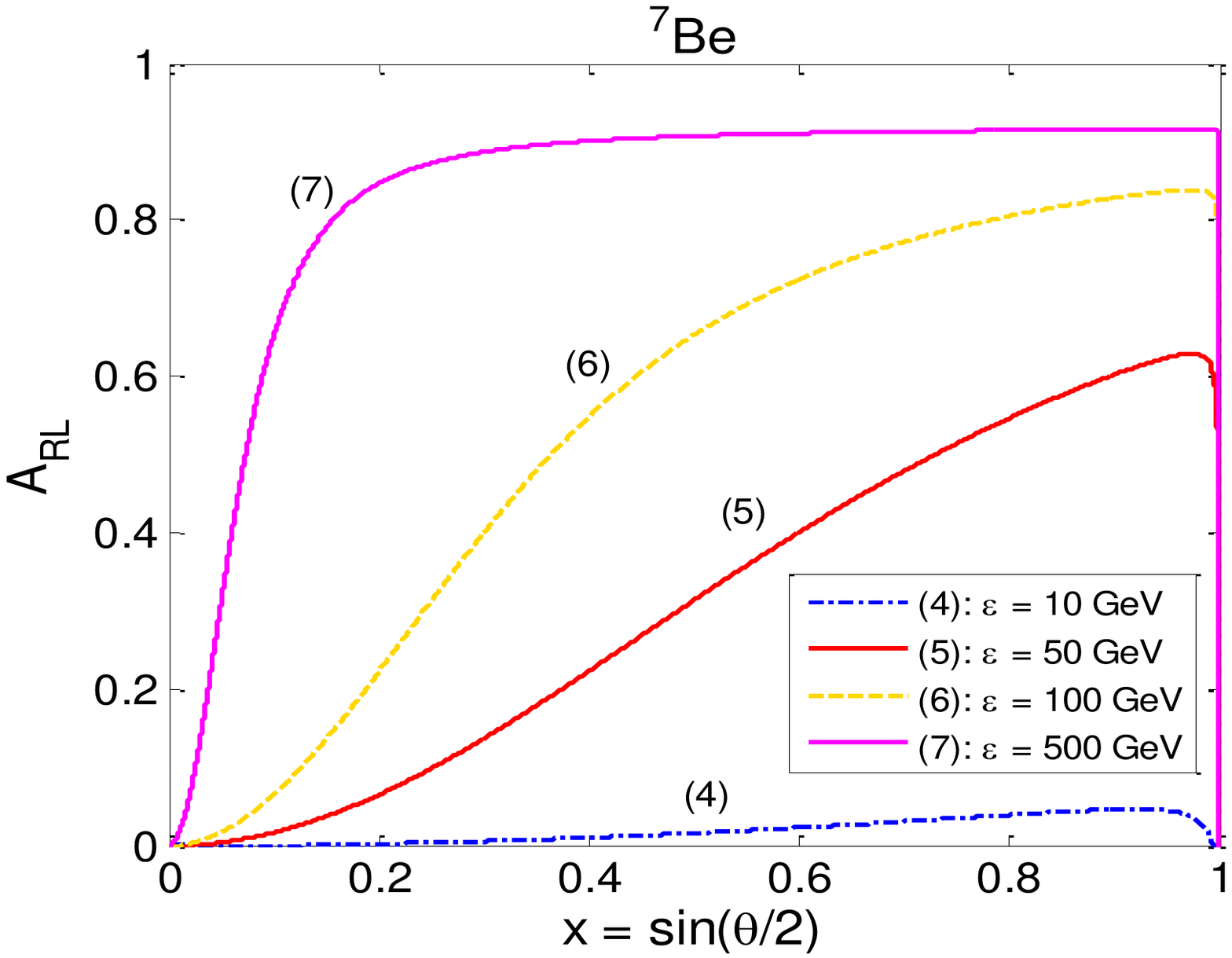} % Thay 'ten_hinh_2.png' bằng file của bạn
        \caption{The asymmetry in elastic electron scattering from $^7$Be at incident electron energies of 10 GeV, 50 GeV, 100 GeV and 500 GeV.}
        \label{fig14}
    \end{minipage}
\end{figure}

Figures \ref{fig13} and \ref{fig14} present the asymmetry for the unstable $^7$Be nucleus. As a mirror nucleus of $^7$Li, it has the same mass number, and both nuclei contain one additional nucleon compared with $^6$Li. These features lead to many similarities, together with slight differences, among the three nuclei when comparing their asymmetries and scattering cross section ratios. Because of its similar dependence on the nuclear form factors to that of $^7$Li, the asymmetry shown in Figures \ref{fig7} and \ref{fig13} varies in nearly the same manner. This also 
distinguishes these two cases from $^6$Li. In all three cases, the asymmetry has the same order of magnitude and is comparable to the asymmetries observed for other nuclei, such as $^{12}$C, $^{16}$O and $^{40}$Ca, over the energy range considered \cite{5,14}. Furthermore, at incident electron energies of 10 GeV and below, the asymmetries with and without the contribution of the pure weak interaction term are nearly identical, as shown in Table \ref{tab1}. Another noteworthy point is that, in the energy region not exceeding 1 GeV, the magnitude of the asymmetry for $^7$Be is generally smaller than that for $^6$Li and $^7$Li at most scattering angles, except at some very large angles. Nevertheless, Figures \ref{fig2}, \ref{fig8} and \ref{fig14} show that when the electron energy reaches 10 GeV or higher, the asymmetry for $^7$Be becomes much larger than that for $^6$Li or $^7$Li. There is also a 
difference in the relative magnitudes of the parity-violating and parity-conserving contributions of the unified electroweak interaction, depending on whether $\sigma_Z$ is included. Similar to the case of $^6$Li, accounting for the contribution of $\sigma_Z$ is necessary because it can either decrease or increase the asymmetries for $^7$Li or $^7$Be compared with the case in which this term is neglected.

\begin{figure}[htbp]
    \centering
        % --- CỘT 1 (Bên trái) ---
    \begin{minipage}{0.48\textwidth}
        \centering
        \includegraphics[width=\textwidth]{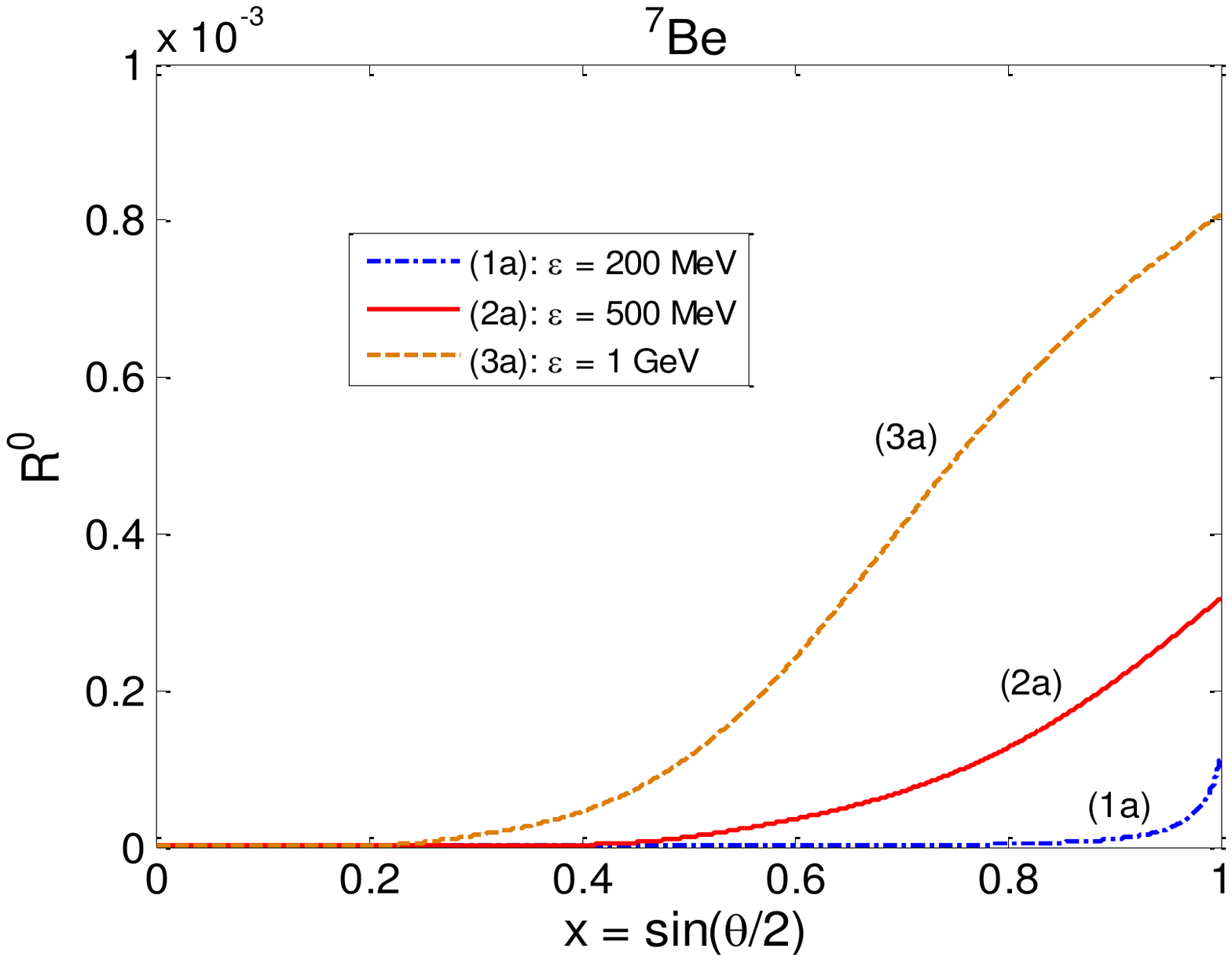} % Thay 'ten_hinh_1.png' bằng file của bạn
        \caption{The contribution of the weak interaction without electron polarization in elastic electron scattering from $^7$Be at incident electron energies of 200 MeV, 500 MeV and 1 GeV.}
        \label{fig15}
    \end{minipage}
    \hfill % Lệnh này giúp đẩy 2 cột ra xa nhau và căn đều sang 2 bên lề
    % --- CỘT 2 (Bên phải) ---
    \begin{minipage}{0.48\textwidth}
        \centering
        \includegraphics[width=\textwidth]{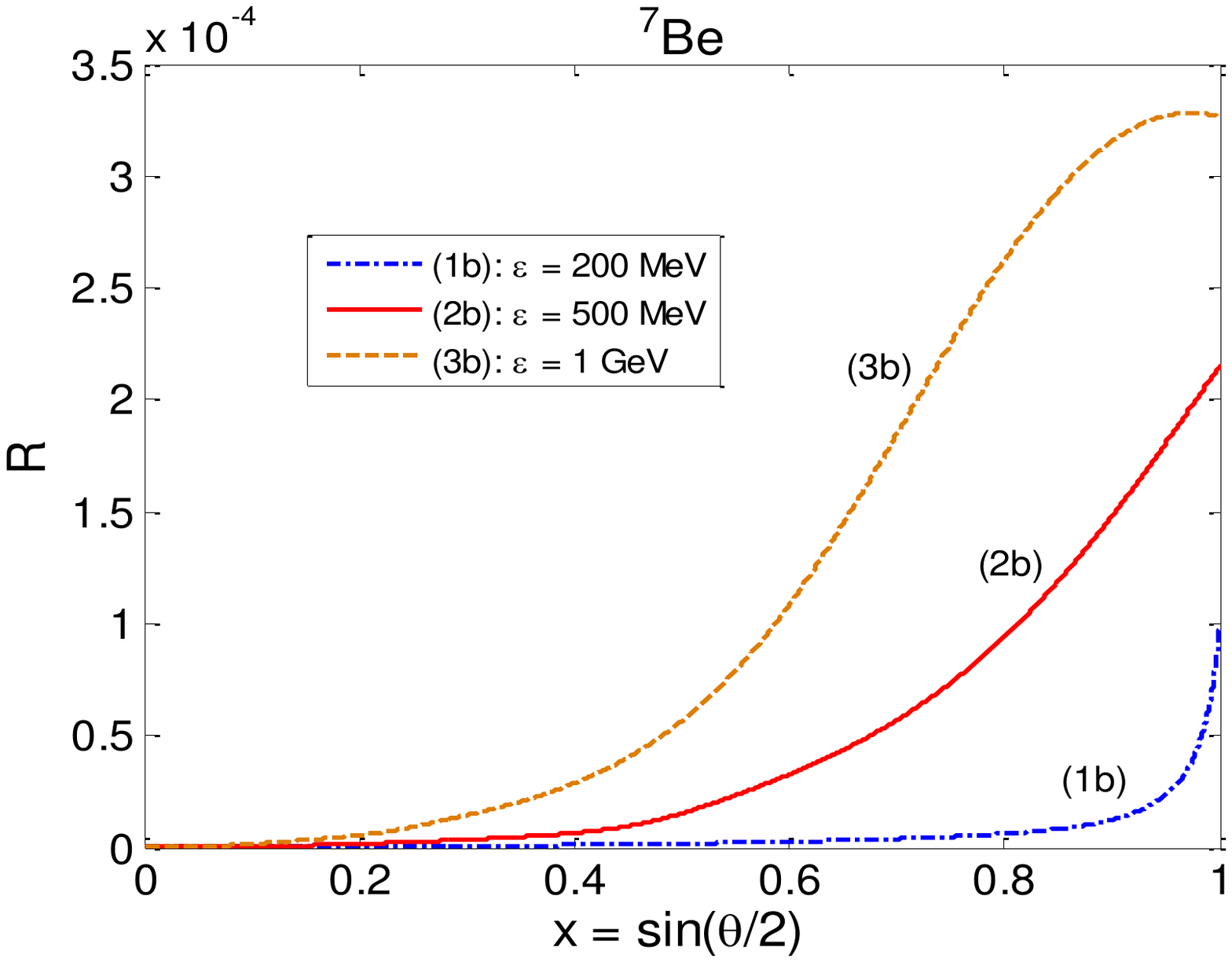} % Thay 'ten_hinh_2.png' bằng file của bạn
        \caption{The contribution of the weak interaction with electron polarization in elastic electron scattering from $^7$Be at incident electron energies of 200 MeV, 500 MeV and 1 GeV.}
        \label{fig16}
    \end{minipage}
\end{figure}

\begin{figure}[htbp]
    \centering
        % --- CỘT 1 (Bên trái) ---
    \begin{minipage}{0.48\textwidth}
        \centering
        \includegraphics[width=\textwidth]{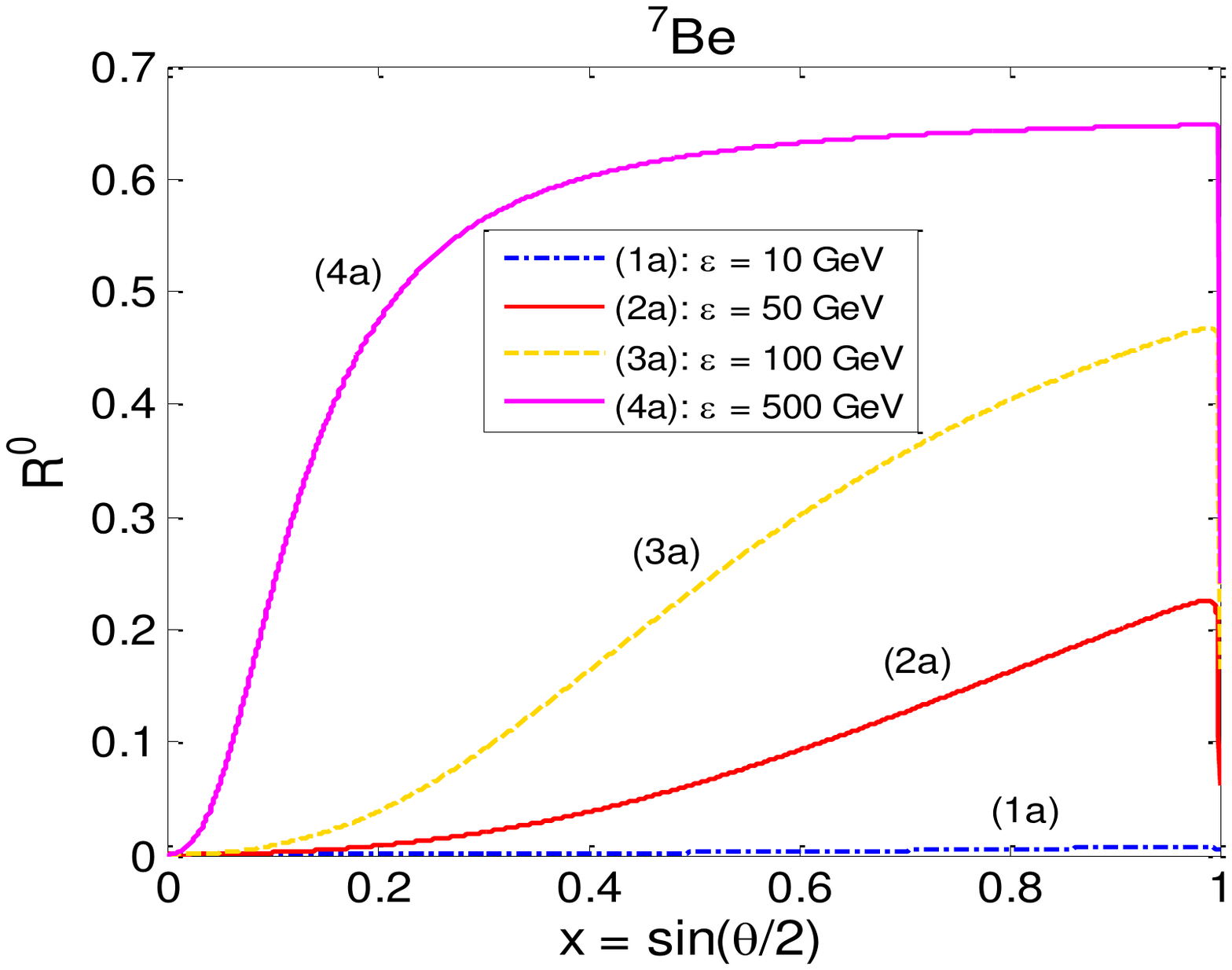} % Thay 'ten_hinh_1.png' bằng file của bạn
        \caption{The contribution of the weak interaction without electron polarization in elastic electron scattering from $^7$Be at incident electron energies of 10 GeV, 50 GeV, 100 GeV and 500 GeV.}
        \label{fig17}
    \end{minipage}
    \hfill % Lệnh này giúp đẩy 2 cột ra xa nhau và căn đều sang 2 bên lề
    % --- CỘT 2 (Bên phải) ---
    \begin{minipage}{0.48\textwidth}
        \centering
        \includegraphics[width=\textwidth]{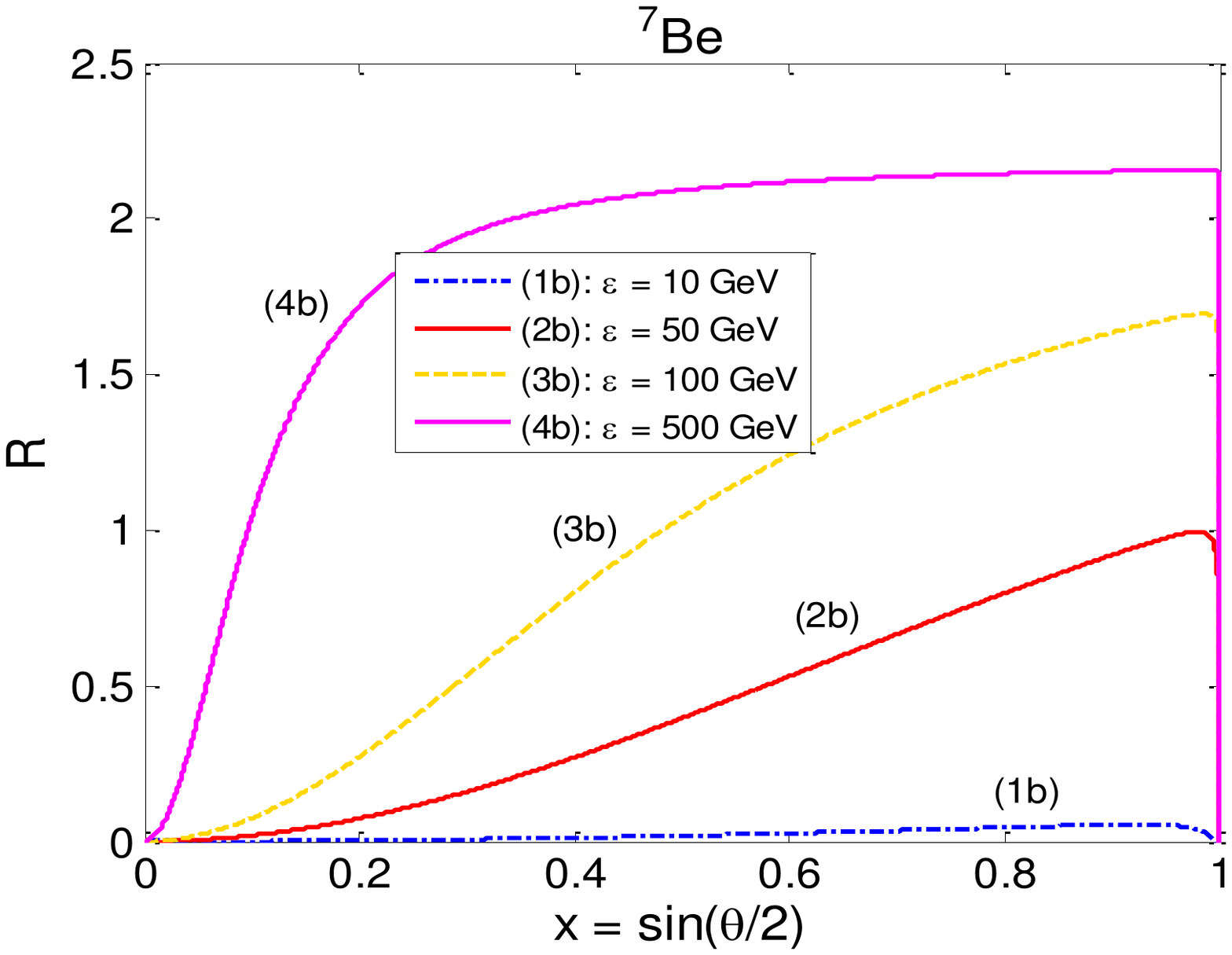} % Thay 'ten_hinh_2.png' bằng file của bạn
        \caption{The contribution of the weak interaction with electron polarization in elastic electron scattering from $^7$Be at incident electron energies of 10 GeV, 50 GeV, 100 GeV and 500 GeV.}
        \label{fig18}
    \end{minipage}
\end{figure}

Figures \ref{fig15}-\ref{fig18} show the ratios $R^0$ and $R$ as functions of the scattering angle and the incident electron energy. It can be seen that, at electron energies around 
1 GeV and below, the two scattering ratios for $^7$Be vary in a manner very similar to those for $^7$Li. Specifically, $R$ is generally larger than $R^0$ at small scattering angles, whereas the opposite is observed at larger angles. In addition, at incident energies below 10 GeV, the numerical values obtained at certain scattering angles are generally smaller than those for $^6$Li and $^7$Li, as shown in Table \ref{tab1}. Conversely, at higher energies, these two ratios for $^7$Be generally become significantly larger than those for the two aforementioned nuclei, as shown in Table \ref{tab2}. In particular, electron polarization significantly enhances the weak interaction contribution, making the 
ratio $R$ shown in Figure \ref{fig18} much larger than $R^0$ shown in Figure \ref{fig17}. Along with the asymmetry, the ratios under consideration for $^7$Be also exhibit an 
anomalous behavior at a scattering angle of $180^\circ$, which is attributed to the vanishing of the kinematic coefficient $u_C$, as explained for $^7$Li.

Overall, when comparing the asymmetry and scattering cross section ratios for the three nuclei in elastic scattering processes at incident electron energies of 10 GeV and above, i.e., in the energy region where the weak interaction significantly affects the scattering process, these quantities generally increase in the order $^7$Li, $^6$Li and $^7$Be, except at very small scattering angles (e.g., $3^\circ$ at 50 GeV, see Table \ref{tab2}). The most stable of the three nuclei, $^{7}$Li, has the lowest values of $R^0$, $R$ and $A_{RL}$ at the same scattering angle and incident electron energy. Meanwhile, the least stable nucleus, $^7$Be, has the highest corresponding values among the three nuclei. These results suggest a possible relationship between nuclear stability and the degree to which the weak interaction influences the scattering processes involving both unpolarized and polarized electrons. However, this observation needs to be further examined and confirmed, either directly through experimental data or indirectly through additional theoretical calculations involving a wider range 
of nuclear state transitions or a larger number of nuclei.

\subsection{Inelastic scattering on $^7$Li}

We now consider inelastic electron scattering from the $^7$Li nucleus corresponding to the transition from the ground state with spin $\frac{3}{2}$ to the nearest excited state with spin $\frac{1}{2}$. The numerical results will be analyzed and compared with 
those obtained for the elastic scattering case discussed above for this nucleus. According to the selection rule, the allowed multipoles in the scattering process under consideration satisfy the condition $1 \le L \le 2$, and no multipoles are forbidden. In addition to the 
multipoles introduced in Section 3.1, namely, $\hat F_{2m}^C$, $\hat F_{1m}^M$, $\hat V_{2m}^C$, 
$\hat V_{1m}^M$, $\hat A_{1m}^C$ and $\hat A_{1m}^E$, three new multipole operators are given by the following expressions
\begin{align}
    &\hat F_{2m}^E(q) = - \frac{q}{2m_N} \sum_a \Big\{ \frac{1}{\sqrt{6}} X_a^F [ j_2(qr_a) r_a d_a + d_a r_a j_2(qr_a)] Y_{2m}(\underline{\mathbf{r}}_a) \nonumber \\  & \hspace{8cm} + Y_a^F j_2(qr_a) \mathbf{Y}_{2m}^2(\underline{\mathbf{r}}_a) \cdot \boldsymbol{\sigma}_a \Big\}, \tag{3.6a} \label{eq47a} \\ 
    &\hat V_{2m}^E(q) = - \frac{q}{2m_N} \sum_a \Big\{ \frac{1}{\sqrt{6}} X_a^V [j_2(qr_a) r_a d_a + d_a r_a j_2(qr_a)] Y_{2m}(\underline{\mathbf{r}}_a) \nonumber \\  &\hspace{8cm} + Y_a^V j_2(qr_a) \mathbf{Y}_{2m}^2(\underline{\mathbf{r}}_a) \cdot \boldsymbol{\sigma}_a \Big\}, \tag{3.6b} \label{eq47b} \\
    &\hat A_{2m}^M(q) = \sum_a Y_a^A j_2(qr_a) \mathbf{Y}_{2m}^2(\underline{\mathbf{r}}_a) \cdot \boldsymbol{\sigma}_a. \tag{3.6c} \label{eq47c}
\end{align}

Next, the matrix elements of the multipole operators are calculated using Eqs. \eqref{eq40a}-\eqref{eq40d}, 
where the initial and final state indices differ from those in the elastic scattering 
case only by $J_i = \frac{3}{2}$ and $J_f = \frac{1}{2}$. The one-particle fractional 
parentage coefficients, parent states and harmonic oscillator parameter are the same 
as those in the previous case. After performing the analytical calculations, we obtain 
the nuclear form factors as follows \cite{25}
\begin{align}
F_2^C(q) &= - \frac{3}{5\sqrt{\pi}} \tilde{X}^F J_2, \tag{3.7a}\label{eq48a} \\
F_2^E(q) &= \frac{3\sqrt{3} q}{10\sqrt{2\pi} m_N} \tilde{Y}^F J_2, \tag{3.7b}\label{eq48b} \\
F_1^M(q) &= \frac{q}{9\sqrt{2\pi} m_N} \Big[ \tilde{X}^F (J_0 + J_2) - 6\tilde{Y}^F \big( J_0 + \frac{3}{20} J_2 \big) \Big], \tag{3.7c}\label{eq48c} \\
A_1^C(q) &= - \frac{2q}{3\sqrt{\pi} m_N} \tilde{Y}^A \big( J_0 - \frac{3}{10} J_2 \big), \tag{3.7d} \label{eq48d} \\
A_1^E(q) &= \frac{2\sqrt{2}}{3\sqrt{\pi}} \tilde{Y}^A \big( J_0 + \frac{3}{20} J_2 \big), \tag{3.7e}\label{eq48e} \\
A_2^M(q) &= - \frac{3\sqrt{3}}{5\sqrt{2\pi}} \tilde{Y}^A J_2. \tag{3.7f}\label{eq48f}
\end{align}
The vector form factors are also implicitly understood and can be readily derived from Eqs. \eqref{eq48a}-\eqref{eq48c}, following the same procedure as in the previous cases. The parameters used in the numerical calculations for this case are identical to those employed in the previous section on elastic scattering from this nucleus.
\begin{figure}[htbp]
    \centering
        % --- CỘT 1 (Bên trái) ---
    \begin{minipage}{0.48\textwidth}
        \centering
        \includegraphics[width=\textwidth]{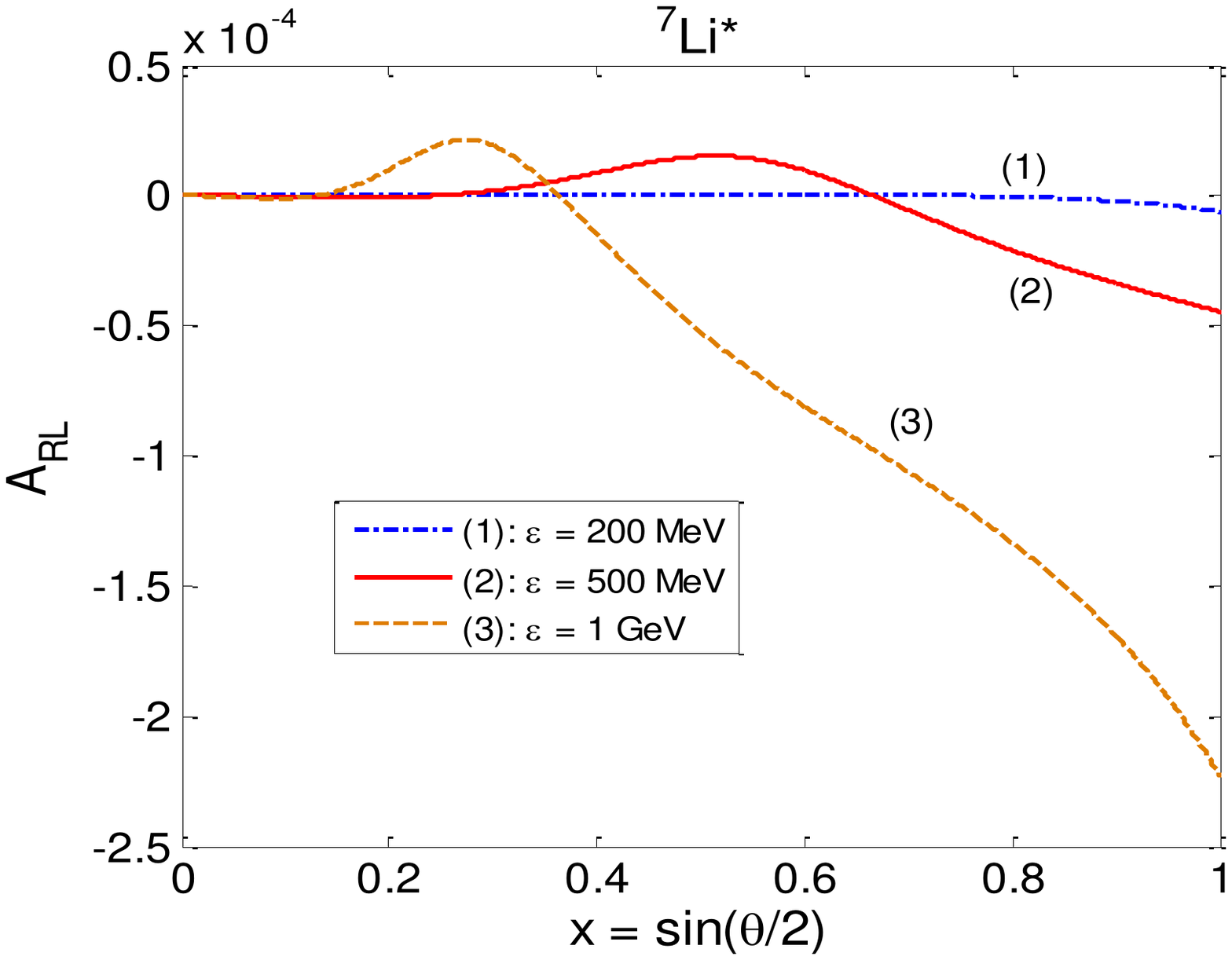} % Thay 'ten_hinh_1.png' bằng file của bạn
        \caption{The asymmetry in inelastic electron scattering from $^7$Li at incident electron energies of 200 MeV, 500 MeV and 1 GeV.}
        \label{fig19}
    \end{minipage}
    \hfill % Lệnh này giúp đẩy 2 cột ra xa nhau và căn đều sang 2 bên lề
    % --- CỘT 2 (Bên phải) ---
    \begin{minipage}{0.48\textwidth}
        \centering
        \includegraphics[width=\textwidth]{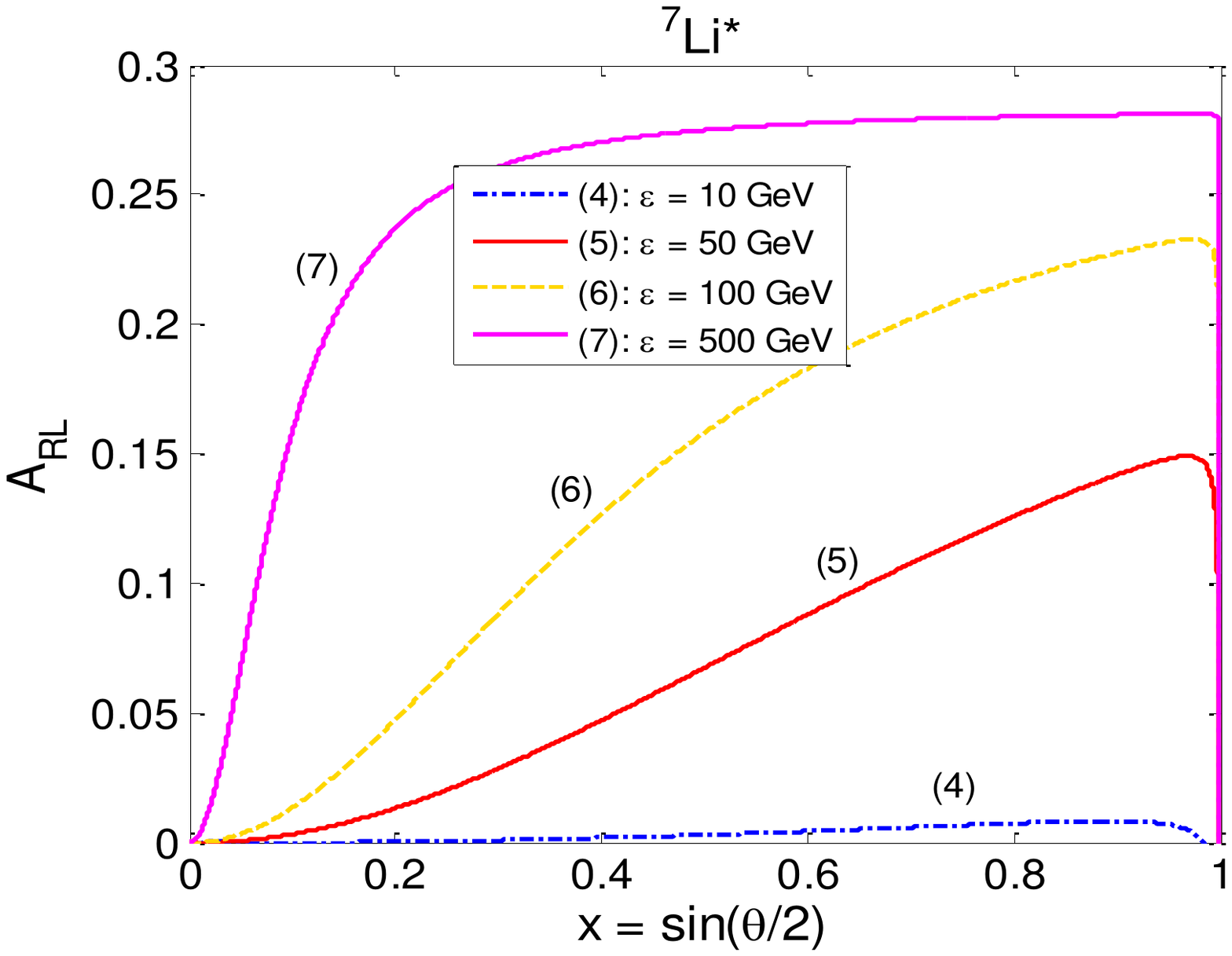} % Thay 'ten_hinh_2.png' bằng file của bạn
        \caption{The asymmetry in inelastic electron scattering from $^7$Li at incident electron energies of 10 GeV, 50 GeV, 100 GeV and 500 GeV.}
        \label{fig20}
    \end{minipage}
\end{figure}

Figures \ref{fig19} and \ref{fig20} show the asymmetry as a function of the scattering angle at incident electron energies below and above 1 GeV, respectively. The curves (1)-(7) 
in these two figures are almost indistinguishable from those for the elastic scattering case, both in their angular dependence and in their order of magnitude, as shown in Figures \ref{fig7} and \ref{fig8}. Although previous calculations in Refs. \cite{24,25} for unpolarized electron scattering show that the inelastic cross section is always smaller than the elastic cross section when evaluated at the same scattering angle and incident electron energy, this is clearly no longer the case for the asymmetry when analogous comparisons are made. Indeed, the data presented in Tables \ref{tab1} and \ref{tab2} reveal that the asymmetry 
associated with the inelastic scattering process is, in some cases, even larger than that for elastic scattering. For example, at an incident electron energy of 500 MeV and a scattering angle of $60^\circ$, the respective asymmetries for the two scattering processes are $1.5006 \times 10^{-5}$ and $1.3415 \times 10^{-5}$. 
At 1 GeV and $30^\circ$, their respective values are $2.0647 \times 10^{-5}$ and $1.5703 \times 10^{-5}$. In contrast, at 500 GeV and $15^\circ$, the two asymmetries are almost equal, with a value of about $0.1936$. Therefore, it is reasonable to conduct separate investigations of these two processes for $^7$Li, because experimental scattering cross sections (and possibly asymmetries, if available) are usually reported as combined data \cite{11,12}. Furthermore, the contribution of the pure weak interaction term $\sigma_Z$ should also be considered in the inelastic scattering process, since it modifies the asymmetry at high energies (see Table \ref{tab2}), as observed for the elastic scattering of this nucleus or for $^6$Li and $^7$Be.

\begin{figure}[htbp]
    \centering
        % --- CỘT 1 (Bên trái) ---
    \begin{minipage}{0.48\textwidth}
        \centering
        \includegraphics[width=\textwidth]{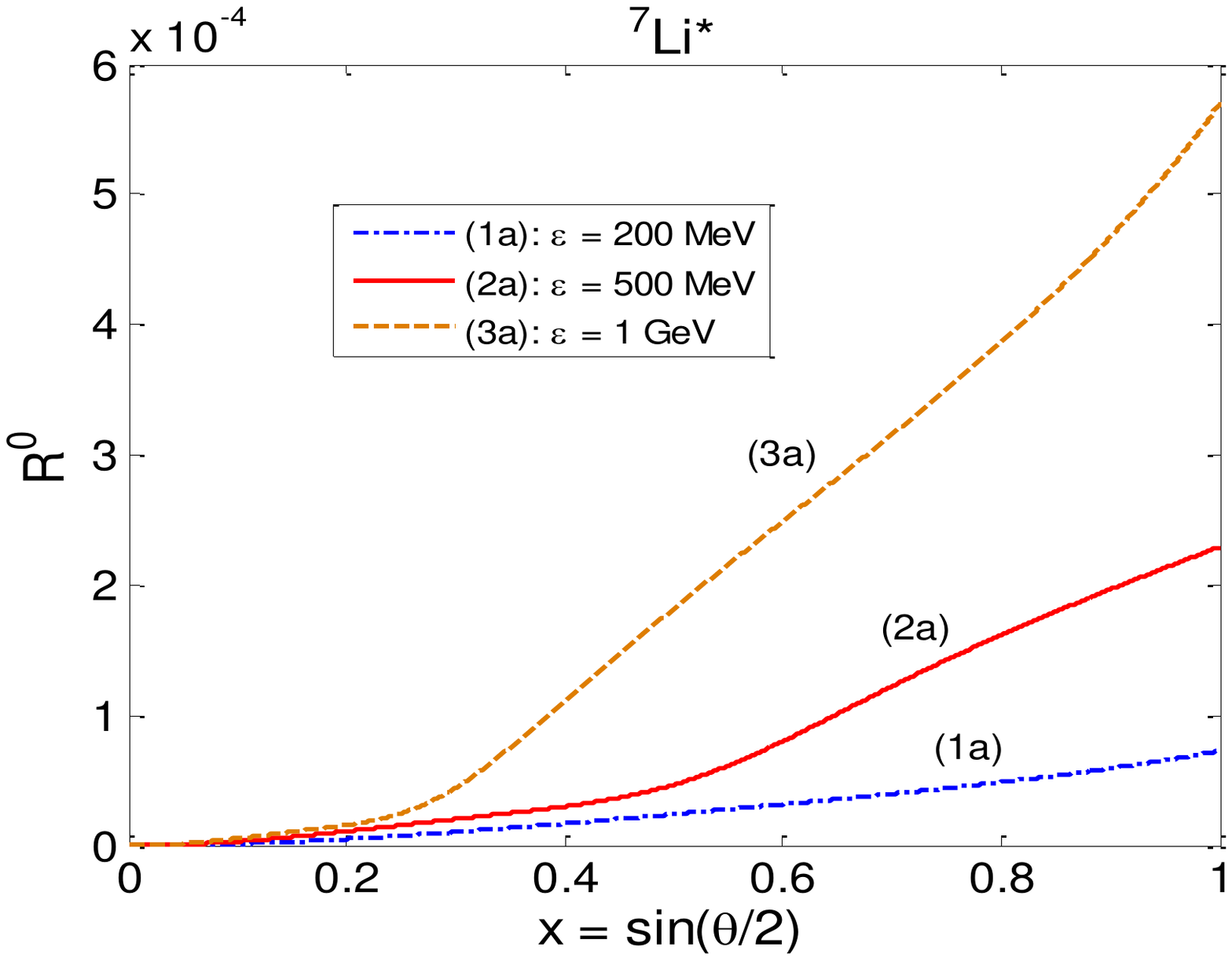} % Thay 'ten_hinh_1.png' bằng file của bạn
        \caption{The contribution of the weak interaction without electron polarization in inelastic electron scattering from $^7$Li at incident electron energies of 200 MeV, 500 MeV and 1 GeV.}
        \label{fig21}
    \end{minipage}
    \hfill % Lệnh này giúp đẩy 2 cột ra xa nhau và căn đều sang 2 bên lề
    % --- CỘT 2 (Bên phải) ---
    \begin{minipage}{0.48\textwidth}
        \centering
        \includegraphics[width=\textwidth]{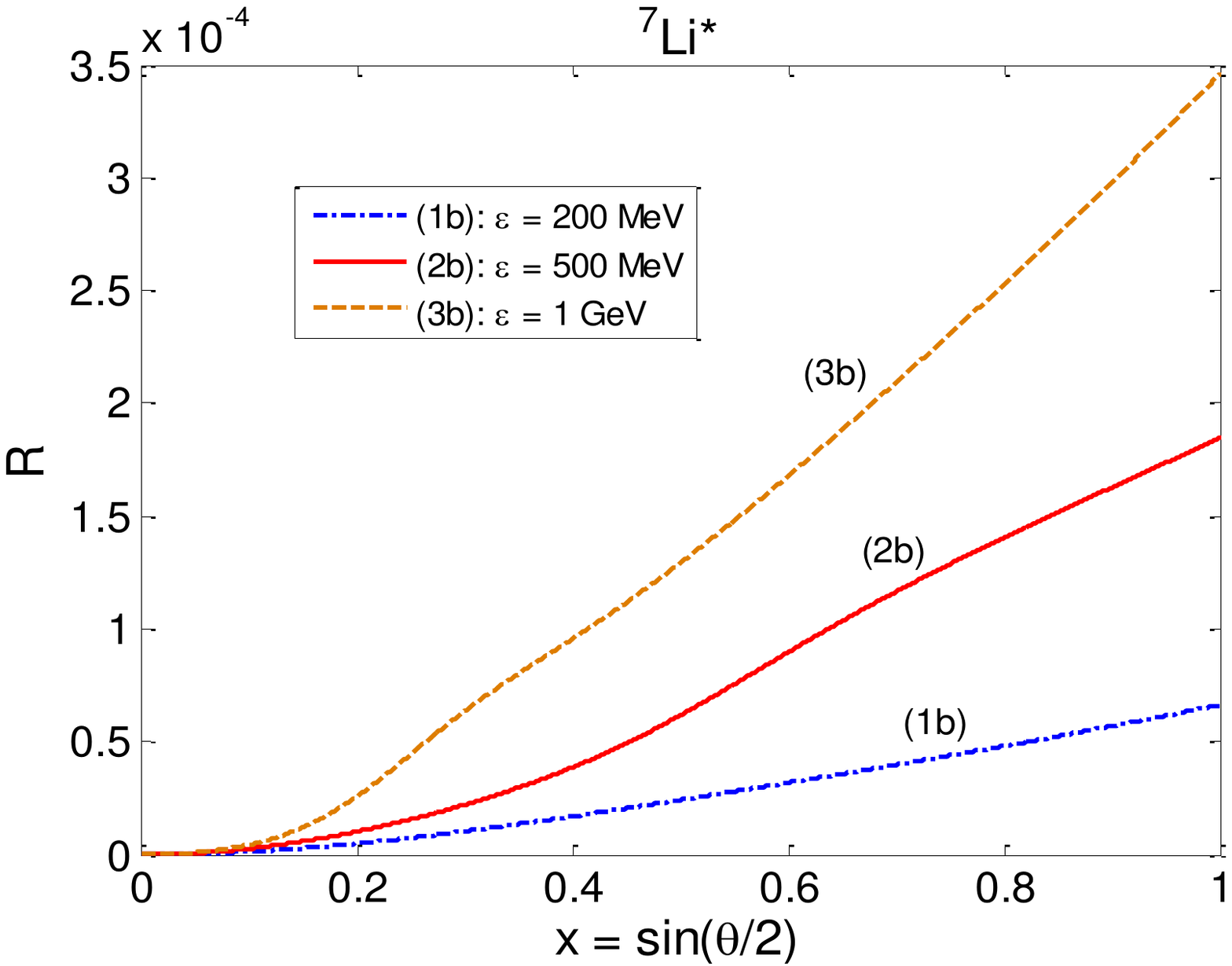} % Thay 'ten_hinh_2.png' bằng file của bạn
        \caption{The contribution of the weak interaction with electron polarization in inelastic electron scattering from $^7$Li at incident electron energies of 200 MeV, 500 MeV and 1 GeV.}
        \label{fig22}
    \end{minipage}
\end{figure}

\begin{figure}[htbp]
    \centering
        % --- CỘT 1 (Bên trái) ---
    \begin{minipage}{0.48\textwidth}
        \centering
        \includegraphics[width=\textwidth]{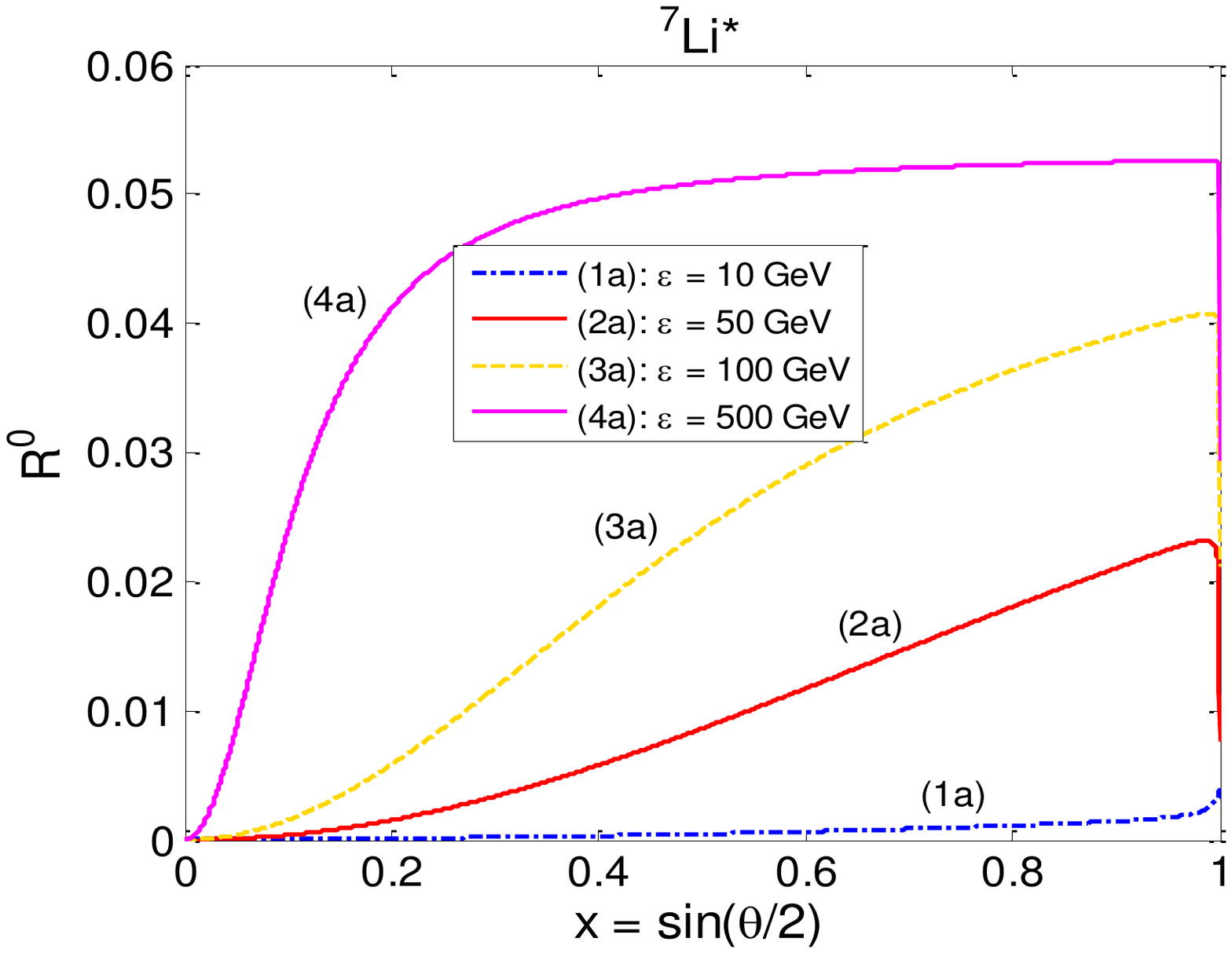} % Thay 'ten_hinh_1.png' bằng file của bạn
        \caption{The contribution of the weak interaction without electron polarization in inelastic electron scattering from $^7$Li at incident electron energies of 10 GeV, 50 GeV, 100 GeV and 500 GeV.}
        \label{fig23}
    \end{minipage}
    \hfill % Lệnh này giúp đẩy 2 cột ra xa nhau và căn đều sang 2 bên lề
    % --- CỘT 2 (Bên phải) ---
    \begin{minipage}{0.48\textwidth}
        \centering
        \includegraphics[width=\textwidth]{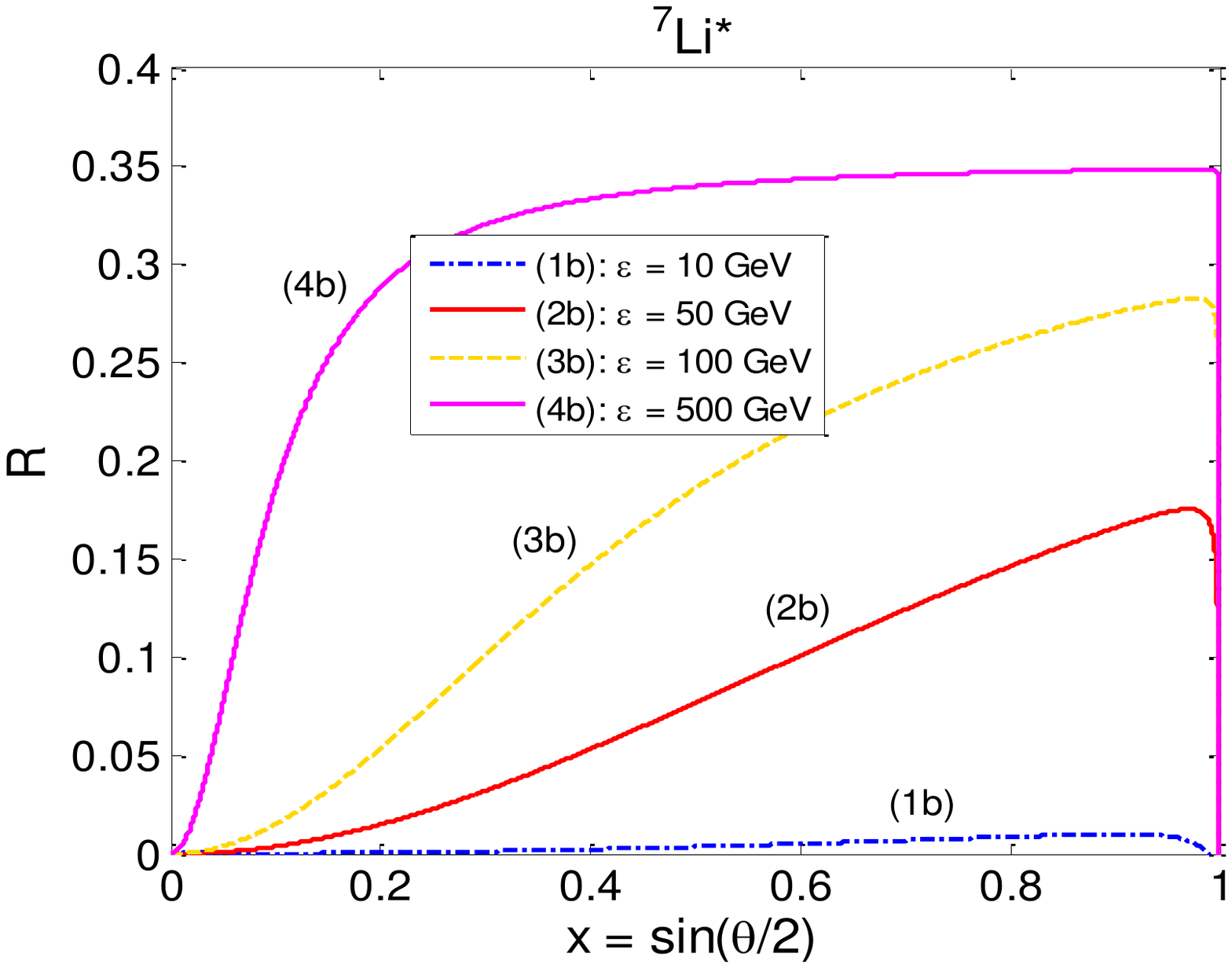} % Thay 'ten_hinh_2.png' bằng file của bạn
        \caption{The contribution of the weak interaction with electron polarization in inelastic electron scattering from $^7$Li at incident electron energies of 10 GeV, 50 GeV, 100 GeV and 500 GeV.}
        \label{fig24}
    \end{minipage}
\end{figure}

Figures \ref{fig21}-\ref{fig24} show the contribution of the weak interaction relative to the pure electromagnetic interaction as a function of the scattering angle for both unpolarized and polarized electrons, covering a broad range of incident electron energies from 200 MeV to 500 GeV. At incident energies up to 1 GeV, the curves (1a)-(3a) and (1b)-(3b) in Figures \ref{fig21} and \ref{fig22}, respectively, show that $R^0$ and $R$ 
exhibit variations similar to those in elastic scattering and are of the same order of magnitude (see Figures \ref{fig9} and \ref{fig10}). Table \ref{tab1} also indicates that their values can be slightly smaller or larger than the corresponding values obtained for elastic scattering, 
depending on the specific scattering angle and electron energy. In addition, $R^0$ is generally larger than $R$ at small and intermediate scattering angles, whereas the opposite is generally observed at larger scattering angles, particularly at angles of $90^\circ$ or greater.

At incident electron energies of 10 GeV and above, Figures \ref{fig23} and \ref{fig24} indicate that electron polarization enhances the contribution of the weak interaction by 
approximately one order of magnitude compared with the unpolarized case. Nevertheless, the role and influence of the weak interaction in inelastic scattering are essentially similar to those in elastic scattering when the unpolarized and polarized cases are considered separately. At a given scattering angle and incident electron energy, $R^0$ may be larger for elastic scattering than for inelastic scattering, whereas $R$ 
may exhibit the opposite trend, as indicated in Tables \ref{tab1} and \ref{tab2}. More specifically, at an incident electron energy of 1 GeV and a scattering angle of $30^\circ$, the values of $R^0$ for elastic and inelastic scattering are $0.2936 \times 10^{-4}$ and $0.2682 \times 10^{-4}$, respectively, whereas the corresponding values of $R$ 
are $0.4506 \times 10^{-4}$ and $0.4747 \times 10^{-4}$. Moreover, strong fluctuations are also observed near a scattering angle of $180^\circ$ (see Figures \ref{fig23} and \ref{fig24}) for both $R^0$ and $R$, similar to those observed in the asymmetry and in the elastic scattering case. This behavior was already noted in the previous section when comparing our results with those of Ref. \cite{24} for elastic scattering of unpolarized electrons, although the harmonic oscillator parameter and axial form factors used in that work differ from those adopted in the present study.

A comparison of the asymmetries among the four cases considered reveals only one notable difference. In the energy region below 1 GeV, the asymmetry for $^6$Li 
exhibits a different behavior from that observed in the other three cases. At higher energies, however, the asymmetry exhibits similar behavior in all four cases. This indicates that the asymmetry depends strongly on the nuclear form factors at energies below 1 GeV, whereas this dependence gradually decreases with increasing incident electron energy. Meanwhile, the scattering cross section ratios $R^0$ and $R$ 
exhibit consistent behavior across both energy regions discussed above. This suggests that the contribution of the weak interaction is less sensitive to the nuclear form factors and depends more strongly on whether the incident electrons are unpolarized or polarized, as well as on the unified electroweak interaction model employed.

\section{Conclusion}

Studying the asymmetries along with the scattering cross section ratios $R^0$ and $R$ using the multipole expansion method provides further insight into the effects of the electroweak interaction in electron scattering from light nuclei. The present approach clarifies the dynamic structure of the electromagnetic and weak interactions in each scattering process, as reflected in the number and types of specific nuclear form factors entering the corresponding expressions. It also provides a clear picture of the parity-preserving 
and parity-violating components of the unified electroweak interaction. Numerical calculations within the Weinberg--Salam model show that the effects of the weak interaction become significant in both unpolarized and polarized electron scattering when 
the incident electron energy reaches the order of tens of GeV. In addition, rather than being restricted to the electromagnetic-weak interference term, as is commonly done, the asymmetry should also include the contribution from the pure weak interaction term when scattering processes are studied at these energy scales or higher.

Calculating nuclear form factors, scattering cross sections, asymmetries, and other related observables for electron-nucleus scattering processes at high energies 
over a broader range of light nuclei is also necessary. Such calculations can help test theoretical models and allow the relevant parameters to be selected or adjusted for better applicability to different nuclei. New physical signatures may also emerge 
from the calculated results for high-energy electron scattering from light nuclei. The 
formalism presented in this paper, when applied to other light nuclei or extended to 
include the spin polarization orientation of the nucleus, could provide a useful tool 
for probing the properties of the electroweak interaction and nuclear structure. In 
particular, avoiding additional approximations and fitting only a single harmonic 
oscillator parameter in the numerical calculations may help minimize unwanted deviations.

\begin{acknowledgements}
This research is funded by the Vietnam National Foundation for Science and Technology Development (NAFOSTED) under grant number NAFOSTED-TT-NCB-DL-2026-071. M. T. Vo also gratefully acknowledges the Directorate of the Bogoliubov Laboratory of Theoretical Physics (BLTP) and the Joint Institute for Nuclear Research (JINR), as well as the Plenipotentiary Representative of the Government of the Socialist Republic of Vietnam to JINR, for their warm hospitality and financial support during his working visits (4 months in 2025 and 6 months in 2026), where part of this work was performed. Additionally, M. T. Vo thanks Dr. Sc. Luong Zuyen Phu for valuable discussions regarding the analytical calculations presented herein.
\end{acknowledgements}
%\begin{acknowledgements}
%\end{acknowledgements}



\end{document}